\documentclass{aa}
\usepackage{placeins}

\usepackage{graphicx}
\usepackage[flushleft]{threeparttable}
\usepackage{comment}
\usepackage{txfonts}
\usepackage[colorlinks=True,citecolor=blue, linkcolor=blue]{hyperref}
\newcommand{\lime}{\texttt{LiMe}}
\newcommand{\sersic}{\texttt{Pysersic}}

\newcommand{\Msun}{M$_{\odot}$}
\newcommand{\Mstar}{M$_{\star}$}
\newcommand{\muv}{M$_{\rm UV}$}
\newcommand{\betauv}{$\beta_{\rm UV}$}

\newcommand{\halpha}{H${\alpha}$}
\newcommand{\hbeta}{H${\beta}$}

\newcommand{\flyc}{f$_{\rm esc}^{\rm{LyC}}$}
\newcommand{\oiii}{[O~III]}
\newcommand{\oii}{[O~II]}

\newcommand{\oiiihb}{[O~III]+\hbeta}
\newcommand{\oc}{OCEANS}
\newcommand{\gs}{GOODS-South}
\newcommand{\gn}{GOODS-North}
\newcommand{\gb}{G235H/F170LP}
\newcommand{\gr}{G395H/F290LP}

\newcommand{\nsffellowmark}{\ensuremath{{\star\star}}}

\begin{document} 

\title{OCEANS of feedback: the incidence and properties of ionized-gas outflows in Extreme Emission-Line galaxies at $z=4-9$
}
 
\author{Llerena, M.\inst{1}\fnmsep\thanks{\email{mario.llerenaona@inaf.it}}
\and Pentericci, L.\inst{1}
\and Simons, R. C.\inst{2}
\and Davis, K. \inst{3,4}\fnmsep\thanks{{NSF Graduate Research Fellow}}
\and Acharyya, A. \inst{5}
\and Amor\'in, R. \inst{6}
\and Arevalo-Gonzalez, F. \inst{1,7}
\and Arroyo-Polonio, A.\inst{1}
\and Brooks, M. \inst{3,\nsffellowmark}
\and Calabr{\`o}, A.\inst{1}
\and Dottorini, D.\inst{1,8}
\and Ferrara, A. \inst{9}
\and Kocevski, D. \inst{10}
\and Lucas, R. A. \inst{11}
\and Napolitano, L. \inst{1}
\and Starrs, A. \inst{2}
\and Tripodi, R. \inst{1}
\and Wang, S. \inst{12,13}
\and Wang, X. \inst{12,13,14}
\and Wuyts, S. \inst{15}
          }

   \institute{INAF - Osservatorio Astronomico di Roma, Via di Frascati 33, 00078, Monte Porzio Catone, Italy%1
   \and
   Department of Engineering and Physics, Providence College, 1 Cunningham Sq, Providence, RI 02918 USA%2
   \and
   Department of Physics, 196A Auditorium Road, Unit 3046, University of Connecticut, Storrs, CT 06269, USA%3
   \and Los Alamos National Laboratory, Los Alamos, NM 87545, USA%4
   \and INAF, Osservatorio Astronomico di Padova, Vicolo dell’Osservatorio 5, 35122 Padova, Italy%5
   \and Instituto de Astrofísica de Andalucía (CSIC), Apartado 3004, 18080 Granada, Spain%6
   \and Dipartimento di Fisica, Università di Roma Sapienza, Città Universitaria di Roma - Sapienza, Piazzale Aldo Moro, 2, 00185, Roma, Italy%7
   \and Dipartimento di Fisica, Università di Roma Tor Vergata, Via della Ricerca Scientifica 1, 00133 Roma, Italy%8
   \and Scuola Normale Superiore, Piazza dei Cavalieri 7, 50126 Pisa, Italy%9
   \and Department of Physics and Astronomy, Colby College, Waterville, ME 04901, USA%10
   \and Space Telescope Science Institute, 3700 San Martin Drive, Baltimore, MD 21218, USA%11
   \and School of Astronomy and Space Science, University of Chinese Academy of Sciences (UCAS), Beijing 100049, China%12
   \and National Astronomical Observatories, Chinese Academy of Sciences, Beijing 100101, China%13
   \and Institute for Frontiers in Astronomy and Astrophysics, Beijing Normal University, Beijing 102206, China%14
   \and Department of Physics, University of Bath, Claverton Down, Bath BA2 7AY, UK%15
    }

   \date{Received ; accepted }

  \abstract
  % context heading (optional)
   { 
   We investigate the incidence and properties of ionized-gas outflows in a sample of 228 Extreme Emission-Line galaxies (EELGs) at $z\sim4-9$, using high-resolution (R$\sim2700$) JWST/NIRSpec spectroscopy in the EGS, GOODS-North, and GOODS-South fields from the OCEANS survey and public spectroscopy from the DAWN JWST Archive. We find outflow incidences of 18.5\% in \oiii~and 19.2\% in \halpha, while broad \hbeta~is detected in only one galaxy. The observed incidence increases with spectral signal-to-noise (S/N), and simulations show that the detection completeness depends strongly on the relative amplitude and width of the broad component. The outflow incidence tends to increase with several host-galaxy properties, being higher in more massive, actively star-forming, UV-brighter, and dustier EELGs. Some of these trends persist in the high-S/N \oiii~subsample (S/N~$>40$), suggesting that they are not solely driven by spectral sensitivity. Emission-line diagnostics and kinematics favor stellar feedback as the dominant origin of the broad components, although a contribution from faint AGNs cannot be completely excluded. The outflow velocities have median values of 279 and 229 km s$^{-1}$ for \halpha~and \oiii, respectively. The inferred mass-loading factors are generally lower than predictions from cosmological simulations, and most outflows appear gravitationally bound to their host galaxies. Finally, galaxies hosting outflows tend to exhibit higher specific star formation rates and dust attenuation, consistent with a dusty onset of feedback. Interestingly, outflow hosts show higher O32 ratios but redder UV slopes, suggesting that Lyman-continuum escape may be anisotropic, with low-column-density channels allowing photon escape in some directions while dust attenuation persists along our line of sight.}

\titlerunning{OCEANS of feedback in Extreme Emission-Line galaxies at $z=4-9$}
\authorrunning{Llerena, M. et al.}

\maketitle
%
%-------------------------------------------------------------------

\section{Introduction} \label{sec:intro}
Galactic outflows are a fundamental component of the baryon cycle in galaxies, regulating their evolution by removing gas from the interstellar medium (ISM), redistributing metals, and enriching the circumgalactic medium (CGM) \citep[e.g.][]{Veilleux2005,Tumlinson2017}. These large-scale gas flows are primarily driven by stellar feedback, through the combined effects of stellar winds, supernova explosions, and radiation pressure, although active galactic nuclei (AGNs) can also contribute \citep[e.g.][]{Fabian2012, Heckman2015}. The efficiency and physical properties of outflows are expected to depend strongly on the conditions of their host galaxies, including their star formation activity, gravitational potential, and ISM structure \citep[e.g.][]{Somerville2015,Forster2019}. Understanding how these processes operate across cosmic time is therefore essential to constrain the role of feedback in galaxy formation and evolution.

Extreme Emission-Line galaxies (EELGs) provide a valuable population for studying feedback-driven outflows. These systems exhibit exceptionally strong nebular emission lines relative to their stellar continuum, resulting in large rest-frame equivalent widths (EWs), often reaching hundreds or even thousands of Angstroms \citep[e.g.][]{vanderWel2011,Maseda2014,Amorin2015,Forrest2017,EPM2021,Bonatto2026,GimenezAlcazar2026EELG}. Prominent examples include the rest-frame optical $\rm{[O~III]}\lambda5007$Å (hereafter \oiii) and \halpha~emission lines. Such intense nebular emission is primarily powered by ionizing photons produced by massive, short-lived O- and B-type stars, although AGNs may also contribute. In contrast, the underlying rest-frame optical continuum is largely dominated by longer-lived, lower-mass stellar populations \citep[e.g.][]{Eldridge2022}. Consequently, EWs trace the relative contribution of young and evolved stellar populations, providing a sensitive probe of recent variations in the star formation history (SFH). Galaxies with extreme EWs are therefore frequently associated with intense starburst episodes, elevated specific star-formation rates (sSFRs), and compact morphologies \citep[e.g.][]{Tang2022,Endsley2023,Llerena2026}. These extreme conditions are expected to enhance the impact of stellar feedback and may favor the launching of galactic outflows.

The enhanced efficiency of stellar feedback in driving outflows in low-mass galaxies is broadly expected from theoretical models and cosmological simulations. Because of their shallower gravitational potential wells, low-mass systems are more susceptible to stellar feedback, allowing gas to be more easily accelerated and expelled from the ISM \citep[e.g.][]{Muratov2015,Angles2017,Pandya2021}. Recent theoretical work suggests that the extreme conditions found in EELGs can naturally trigger strong feedback episodes. In the Attenuation-Free Model \citep[AFM;][]{Ferrara2024}, galaxies with elevated sSFRs ($\gtrsim$25 Gyr$^{-1}$) can enter a super-Eddington (SE) phase, during which radiation pressure drives large-scale outflows and efficiently clears dust from the ISM.  Within this framework, outflows are expected to play a key role in shaping the evolution of the central star-forming regions, potentially producing a transition from an initially dust-obscured phase \citep[e.g.][]{Rodighiero2026} to a more UV-bright phase as feedback clears the central regions \citep[][]{Ferrara2026}. More generally, these models highlight the importance of investigating the conditions under which outflows are launched, how their properties depend on the host galaxy, and how efficiently they can remove material from the ISM.

Observational evidence increasingly links EELGs to outflow activity. Signatures of outflows have been detected in samples of strong \oiii\ and \halpha~emitters across a wide range of redshifts \citep[e.g.][]{Llerena2023,Saldana-Lopez2025,Cooper2025,Zamora2025,Xu2025,Leon-Contreras2025,Liou2026,Jensangjun2026}, with approximately $\sim20$\% of {EELGs} at $z<6$ showing spectroscopic evidence of outflowing gas \citep[e.g.][]{Calabro2024sigmasfr,Carniani2024}. These observations indicate that outflows are present in a fraction of extreme star-forming systems, but their incidence, relative intensity and relation with other galactic properties are not clear. Establishing how outflow incidence and kinematics relate to galaxy properties is therefore essential to understand the mechanisms driving these outflows. Furthermore, measurements of outflow velocities and mass-loading factors can help determine whether the expelled gas is likely to escape the gravitational potential of the host galaxy or remain bound and eventually recycle back into the ISM.

Despite this growing observational evidence, a detailed characterization of outflows in high-redshift EELGs remains challenging. Their detection and physical interpretation require sufficiently high-quality spectra to separate the narrow emission associated with the systemic ionized gas from broader components tracing non-virialized motions. JWST \citep{Gardner2006,Gardner2023} and its NIRSpec instrument \citep{Jakobsen2022} has opened a new window for investigating these processes at high redshift. NIRSpec enables direct observations of rest-frame optical emission lines over a broad redshift range, including \halpha\ up to $z\lesssim7$ and \oiii\ up to $z\lesssim9.5$. These observations provide access to multiple emission-line diagnostics and allow the identification of broad components, offering the opportunity to investigate the incidence, kinematics, and physical properties of outflows in EELGs during the Epoch of Reionization (EoR).

Beyond their role in regulating galaxy evolution, outflows may also have important implications for the escape of Lyman-continuum (LyC; $\lambda_{\rm rest}<912$\r{A}) radiation. By redistributing gas and dust in the ISM, feedback-driven outflows may create regions with lower neutral-gas column densities, potentially facilitating the escape of LyC radiation \citep[e.g.][]{Hogarth2020,Amorin2024,Flury2025,Carr2025,Komarova2025}. This connection is particularly relevant in the context of cosmic reionization, during which star-forming galaxies are widely regarded as the primary candidates responsible for supplying the ionizing radiation required to reionize the intergalactic medium (IGM) \citep[e.g.][]{Robertson2015,Finkelstein2019}. 

EELGs often exhibit physical properties that have also been associated with LyC leakage. The Low-redshift Lyman Continuum Survey (LzLCS) has provided extensive insight into the nebular properties of low-redshift LyC-leaking galaxies \citep[][]{Flury2022I,Flury2022,Saldana-Lopez2022lzlcs,Jaskot2025review}. In particular, strong [O III]$\lambda\lambda4959,5007$\r{A}+\hbeta\ emission (hereafter \oiiihb) and elevated O32 =~(\oiii/$\rm{[O~II]}\lambda\lambda3727,3729$\r{A}) ratios have been proposed as key indicators of density-bounded HII regions and potential LyC escape, as these conditions are commonly observed among confirmed LyC-leaking galaxies \citep[e.g.][]{Vanzella2016,Izotov2021,Jaskot2025review}. However, a high O32 ratio does not necessarily imply a high LyC escape fraction (\flyc), as the correlation between these two quantities exhibits considerable scatter \citep[e.g.][]{Bassett2019,Flury2022}. While O32 primarily traces the ionization state of HII regions, the escape of ionizing photons also depends on the distribution and covering fraction of neutral hydrogen, as well as dust attenuation, along individual lines of sight. Consequently, galaxies with similarly high O32 ratios may exhibit very different \flyc \citep[e.g.][]{Katz2020}. Other indirect indicators, such as the UV continuum slope (\betauv), provide complementary information on the conditions that govern LyC escape. In particular, LzLCS observations reveal a significant anticorrelation between the observed \betauv~and \flyc, with galaxies exhibiting bluer UV slopes tending to have higher \flyc~\citep{Chisholm2022}. Investigating the connection between outflow properties and observables such as O32 and \betauv~can therefore provide complementary insight into the potential impact of feedback on the ISM conditions that regulate LyC escape \citep[e.g.][]{Ferrara2025}.

{In this paper, we analyze high-resolution (HR) JWST/NIRSpec spectra ($\rm R\sim2700$, $\rm FWHM\sim111$~km s$^{-1}$) available for a subset of photometric EELG candidates at $z\sim4-9$} to investigate the prevalence of outflows in this population. In particular, we focus on the ionized phase of the outflows traced by \oiii~and \halpha. As shown by \citet{Llerena2026}, no unambiguous outflow signatures were identified in EELGs observed with NIRSpec PRISM ($\rm R\sim100$) and medium-resolution ($\rm R\sim1000$) spectra. Building on these results, we exploit the higher spectral resolution of our dataset to show EELGs do have broad emission-line components associated with outflowing gas. We aim to provide a comprehensive view of feedback-driven outflows in high-redshift EELGs and their connection to the physical properties of their host galaxies.

This paper is organized as follows. Sections \ref{sec:photo-sample} and \ref{sec:spectra_sample} describe the parent photometric and analyzed HR spectroscopic samples, respectively, while Section \ref{sec:data_analysis} presents the data analysis, including Spectral Energy Distribution (SED) fitting, \betauv, \muv, effective rest-optical radii, and broad-component modelling. Sections \ref{sec:inc_sn} and \ref{sec:complete} examine the dependence of broad-component incidence on signal-to-noise (S/N) and EW, and the completeness of their detection. Sections \ref{sec:bpt} and \ref{sec:maybeagn} investigate the origin of the feedback and the possible contribution of faint AGNs. We then explore the dependence of outflow incidence on host-galaxy properties (Section \ref{sec:inc_properties}), the outflow properties and mass-loading factors (Sections \ref{sec:out_prop} and \ref{sec:mass_loading}), and the implications of a dusty onset of outflows and their ability to escape the host galaxies (Sections \ref{sec:dusty_onset} and \ref{sec:escape}). Finally, Section \ref{sec:lyc} discusses the implications for LyC escape, and Section \ref{sec:conclusions} summarizes our findings and conclusions. Throughout this paper, we adopt a $\Lambda$-dominated flat universe with $\Omega_\Lambda = 0.7$, $\Omega_M = 0.3,$ and H$_0= 70$ km s$^{-1}$ Mpc$^{-1}$. All magnitudes are quoted in the AB system \citep{Oke1983}. EWs are quoted in the rest-frame and are positive for emission lines. We adopt log(O/H)$_{\odot}=8.69$ \citep{Asplund2009}.

\section{Data and sample selection}\label{sec:sample}
\subsection{Photometric parent sample}\label{sec:photo-sample}
We used the ASTRODEEP-JWST\footnote{\url{http://www.astrodeep.eu/astrodeep-jwst-catalogs/}} catalogs \citep{Merlin2024} in the EGS, \gn~and \gs~fields to select EELG candidates at $z=4-9$. We chose these fields due to the available NIRSpec R~$\sim2700$ spectra from JWST programs as described in Sec. \ref{sec:spectra_sample}. In the redshift range of interest,
\gb~covers \oiii~for galaxies at $z\lesssim4.5$, while \gr~covers both \oiii~and \halpha~for galaxies at $4.5\lesssim z\lesssim7$, and only \oiii~for galaxies at $z\gtrsim7$. We followed the selection criteria based on the color cuts proposed in \cite{Llerena2024EELG} to select our parent sample. These color cuts, based on a combination of the NIRCam F277W, F356W, F444W, and F410M, aim to select galaxies with EW(\oiiihb)$>500$\r{A} at $z=4-9$. First, we select the galaxies that meet the selection criteria \citep[Eq. 1 and Eq. 2 in][]{Llerena2024EELG} in order to include galaxies with high-EWs. For this selected photometric sample, we estimate the fluxes and EWs of \oiiihb~based on the
observed photometry by assuming {that the stellar continuum follows} a powerlaw f$_{\lambda}\propto\lambda^\beta$. We fit a linear model in log-log space to estimate the $\beta$ slope using \texttt{LMFIT} \citep[][]{NewvilleLMFIT}, excluding the
bands where \oiiihb~and \halpha~fall. We extrapolate the resulting model at the pivot wavelength of
the filter to estimate the continuum of the line. The difference
between the observed flux density and the estimated continuum
is the flux of the line as $\rm F(line) = (f_\lambda-C_\lambda)\Delta_\lambda$, where $\Delta_\lambda$ is the
filter width and C$_\lambda$ is the continuum level. Based on the line fluxes, we estimate the rest-frame
${\rm EW(line)} =\dfrac{{\rm F(line)}}{{\rm C_\lambda}(1 + z)}$. 

We further refine the photometric selection by requiring that galaxies meeting the selection criteria satisfy the condition EW(\oiiihb)~$>500$\r{A}. In the EGS field, this selection yields a photometric sample of 1575 EELG candidates. Similarly, in the \gn~(\gs) field, this leads to a sample of 1608 (2262) EELG candidates. From this parent sample of photometric candidates, we selected a sample of 228 galaxies with available HR NIRSpec \gb~and \gr~spectra. The details of the spectroscopic selection are described as follows. 

\subsection{Spectroscopic sample of EELGs}\label{sec:spectra_sample}

To build the sample, we consider JWST programs with available \gb~and/or \gr~spectra. For the EGS field, we considered the {Cycle 4 Observing Cosmic Evolution Among Nascent Systems (\oc) survey \citep[GO 8410,][]{oceans2025}. For both \gn~and \gs~field we considered the public
NIRSpec datasets (v4.4) published on the DAWN JWST Archive \citep[DJA\footnote{\url{https://dawn-cph.github.io/dja/spectroscopy/nirspec/}},][]{Heintz2024dja,deGraaff2025}, which includes the GO 1871 \citep[][]{Chisholm2024}, GTO 1211, GTO 1212 \citep[][]{Maseda2024HR}, GTO 1181, GTO 1210, GTO 1286, GTO 1287  \citep[][]{DEugenio2024} programs. 

To complement the HR data, we also retrieved PRISM (R$\sim$100) spectra from the DJA catalog for the same galaxies included in our final HR spectroscopic sample. We considered only spectra with PRISM-CLEAR, and grade 3 in redshift inspection. This includes the programs ERS 1345 \citep[][]{Finkelstein2023}, GO 4233 \citep[][]{deGraaff2025}, GO 6368 \citep[][]{Dickinson2024}, DD 2750 \citep[][]{ArrabalHaro2023Nature}, GO 4106 \citep[][]{Nelson2023jwst.prop.4106N},  and GTO 1213 \citep[][]{Maseda2024HR} for EGS, while the additional program GTO 1180 \citep[][]{DEugenio2024} for \gs. We incorporated these PRISM spectra to extend the measurement of the ${\rm [O~II]}\lambda\lambda3727,3729$ doublet (hereafter \oii) to a larger fraction of our sample, since this feature is not covered by the HR spectra for all sources (see Sec. \ref{sec:out_prop}).

\subsubsection{Selection in the EGS field}
The \oc~survey consists of six NIRSpec MSA pointings in EGS, targeting regions with
existing NIRCam imaging from the CEERS survey \citep[][]{Finkelstein2025} and optical-to-near-IR HST
imaging from the CANDELS survey \citep[][]{Grogin2011,Koekemoer2011}. The primary targets were selected to enable spatially-resolved
kinematic and outflow measurements at high redshift
($2\lesssim z \lesssim 7$; Simons et al. \textit{in prep}). The survey includes spectra for a total sample of $\sim470$ galaxies. 
A subsample of the targets were selected as confirmed EELGs from CAPERS spectra with $z>3$ and as high-confidence EELG candidates from the \citet{Davis2023} catalog of extreme \oiii~emitters, with high priority to luminous \oiiihb~emitters with L(\oiiihb)$>10^{47}$erg~s$^{-1}$, avoiding {probable} AGN systems with extreme \halpha, but faint \oiii. Each \oc~MSA pointing was observed with both
the \gb~and \gr~grating-filter combinations, providing continuous spectral coverage
from $1.7-5.1\mu$m. Science exposures consist of a total exposure time of $\sim$4.1 h per grating per pointing. The 1D spectra have an integrated line flux sensitivity of $1-4\times10^{-19}$~erg~s$^{-1}$~cm$^{-2}$, depending on grating and wavelength.

We cross-matched our parent sample of photometrically selected EELGs to the \oc~targets using a matching radius of 0.2". This yields a sample of 40 EELG candidates with HR spectroscopy. In this paper, we use the reduced spectra v0.2 of both gratings \gb~and \gr~from the \oc~team, where the details of the reduction are found in \citet[][]{Davis2026} and  \citet[][]{Brooks2026}. We used the 1D spectra, adopting a custom master background subtraction except in one case, where we used the nodding background subtraction because the source falls on the edge of the detector, and the master background subtraction fails for these sources. 

We visually inspect the HR spectra, and in all galaxies \oiii~and/or \halpha~are covered by one of the gratings. Additionally, one galaxy was excluded from the sample because of very broad \halpha~(FWHM~$\gtrsim1000~$km s$^{-1}$) that is consistent with AGN. After all these considerations, we ended up with a final sample of 39 galaxies with \oc~spectra. In four galaxies with overlapping \oiii~in both gratings, we chose the \gr~spectra for a better S/N in those specific cases. We then cross-matched this sample with the DJA v4.4 PRISM/CLEAR spectra, requiring grade 3 in the redshift inspection. A total of 24 galaxies have PRISM spectra.

\subsubsection{Selection in the \gn~and \gs~fields}
In the \gn~field, we cross-matched our sample of photometrically selected candidates to the public DJA catalog using a matching radius of 0.2". For cross-matching, we considered only galaxies with HR spectroscopy (\gb~or \gr) and with a grade 3 in the redshift inspection grade. In case of duplicate spectra, we considered the spectrum with the deepest exposures, or closest to the photometric source, or with better coverage of emission lines. This yields a total of 87 galaxies in \gn. All of them have \gr~spectra, while only 7 have \gb~spectra. 

We also visually inspected the spectra. We discarded two galaxies because \oiiihb\ and \halpha\ are not in the spectral coverage of the HR spectra. We discarded three additional galaxies because of the lack of strong emission lines and faint imaging. Additionally, we discarded one galaxy with very broad \halpha~consistent with an AGN source. This yields a sample of 81 galaxies in the \gn~field. The median exposure time of the HR spectra is $\sim$2.5 hours. We then cross-matched this sample with the DJA v4.4 PRISM/CLEAR spectra, again requiring grade 3. A total of 78 in the sample have PRISM spectra.

For the \gs~field, we follow the same procedure as above and find 124 galaxies with HR spectra. Of these galaxies, all of them have \gr~spectra, while only three have \gb~spectra. From these galaxies, we discard 16 galaxies in the visual inspection step. The median exposure is 2.4 h. Of these 108 galaxies with HR spectra in \gs, 104 have PRISM spectra, following the same process as above.

In summary, the HR spectroscopy sample that is analyzed in this paper comprises a total 228 galaxies in the EGS, \gn~and \gs~fields. Due to the spectral coverage and gaps of the HR spectra, and since not all galaxies in the sample have both \gb~and \gr~spectra, we do not have a homogeneous coverage of \hbeta, \oiii, and \halpha~in the entire sample (see Section \ref{sec:inc_sn}).

\subsection{Spectroscopic redshift and EW(\oiiihb)}\label{sec:photo-ew}

\begin{figure}[t!]
    \centering
\includegraphics[width=0.9\linewidth]{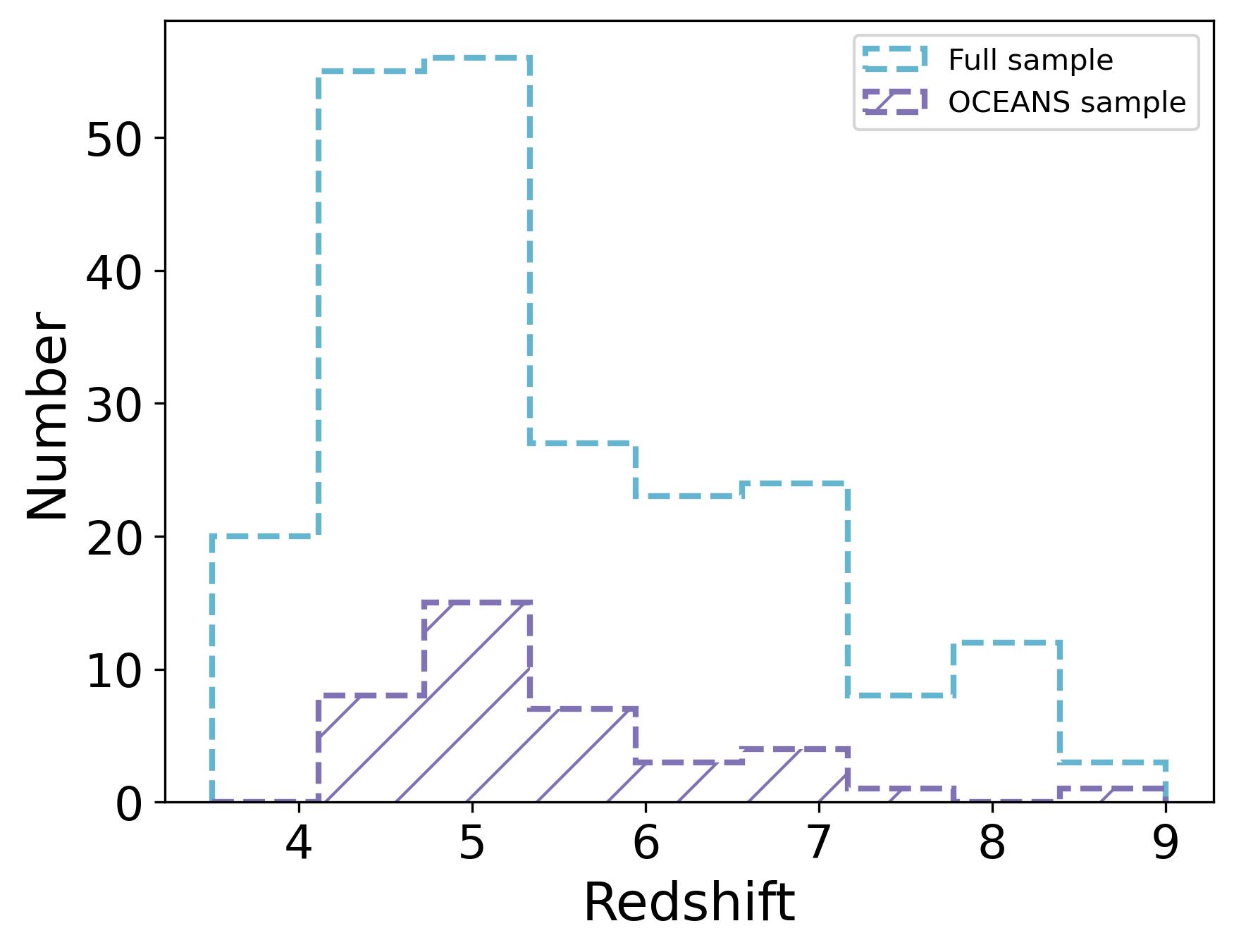}
    \caption{Distribution of the spectroscopic redshifts of the sample. In purple, the sample in EGS from the \oc~program and in blue the full sample.}
\label{fig:redshift_sample}
\end{figure}

As a first step, we assessed the accuracy of the photometric redshifts ($z_{phot}$). To this aim, we used \lime\footnote{\url{https://lime-stable.readthedocs.io/en/latest/}} \citep{Fernandez2024Lime}, a library that provides a set of tools to fit lines in astronomical spectra, to estimate the spectroscopic redshifts ($z_{spec}$) in HR spectra. We assumed a single Gaussian for each line {and a local linear continuum}, with [O III]$\lambda\lambda4959,5007$\r{A} modelled simultaneously as two  Gaussians. Similarly, \halpha~and [N II]$\lambda\lambda$6548,6583\r{A} were fitted simultaneously with single Gaussians. The flux ratios of the ${\rm [O~III]}\lambda5007/\lambda4959$ and ${\rm [N~II]}\lambda6584/\lambda6548$ doublets were fixed to their theoretical values of 2.98 and 2.94, respectively \citep[e.g.][]{Osterbrock2006,Rodriguez2020nebular}. We adopted $z_{phot}$ as an initial estimate of the redshift. We determined the observed central wavelength of the Gaussian fits of \oiii~to calculate $z_{spec}$. When \oiii~is not covered by the spectral range, the observed central peak of \halpha~is used to determine $z_{spec}$. The distribution of $z_{spec}$ of the sample is displayed in Fig. \ref{fig:redshift_sample}. The sample covers redshifts from $z=3.58$ to $z=8.83$ with a median $z=5.12$ ($\sigma=1.20$). {We find a good agreement between $z_{phot}$ and $z_{spec}$, with a median absolute redshift difference of 0.002 and a normalized median absolute deviation $\sigma_{\rm NMAD}=0.0005$.}

\begin{figure}[t!]
    \centering
\includegraphics[width=\linewidth]{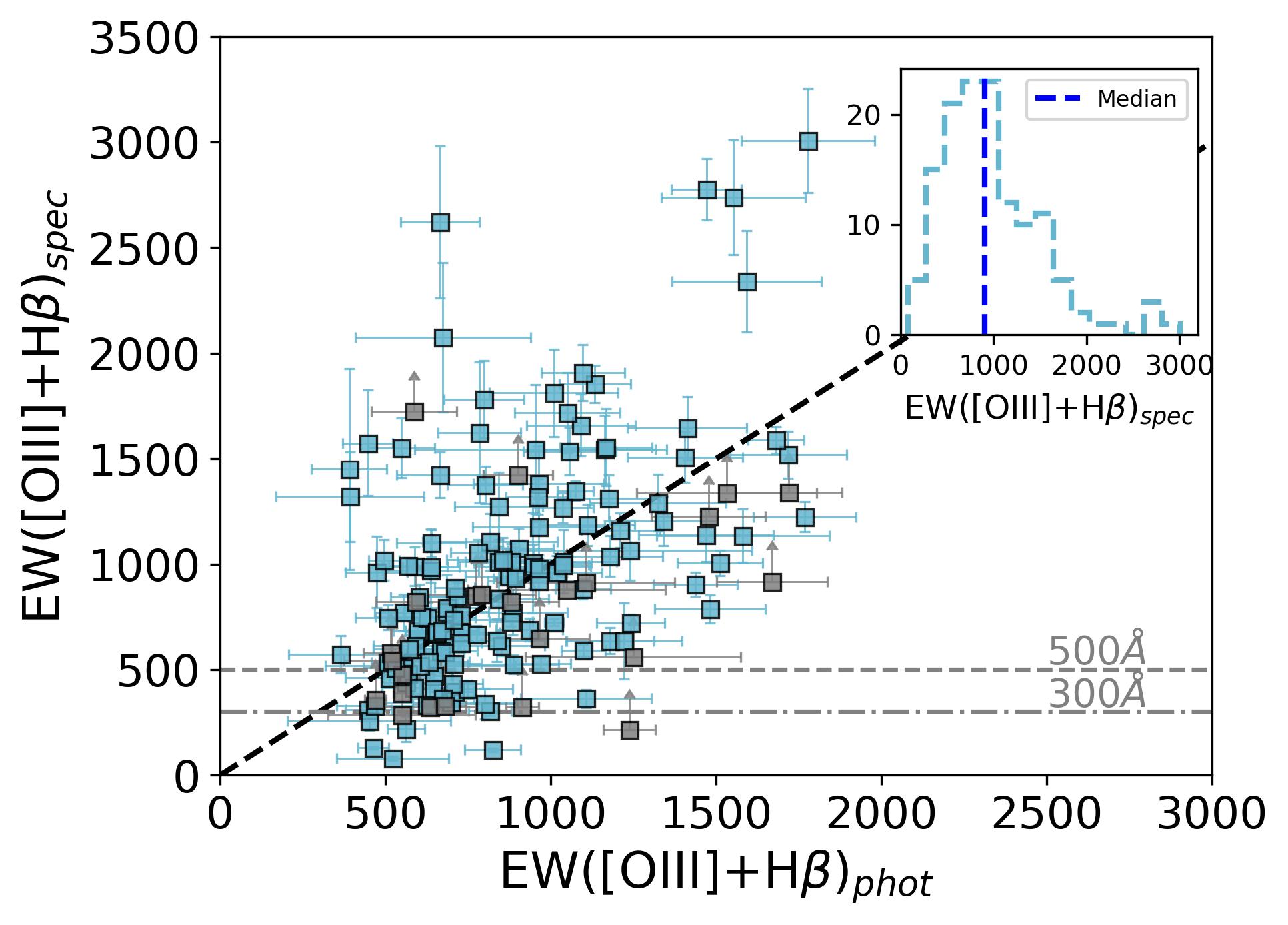}
    \caption{Comparison between the predicted photometric EW(\oiiihb) and the confirmed EW(\oiiihb) from spectroscopy. Blue squares denote galaxies where both \oiii~and \hbeta~were detected, whereas grey squares denote lower limits due to \hbeta~not being covered. The black dashed line is the 1:1 relation. The horizontal dashed and dotted-dashed lines represent EW(\oiiihb)=500\r{A} and 300\r{A}, respectively. In the inset, the distribution of the spectroscopic EW. The vertical blue dashed line represents the median value.}
\label{fig:ew_sample}
\end{figure}

We used the results from the single Gaussian modelling used to {measure} $z_{spec}$ to {quantify} the EWs of \oiiihb~and validate the selection method. To estimate the continuum which is not detected in the spectra in most of the sources, we use the photometry and we considered the continuum level as described in Sec. \ref{sec:photo-sample}. In Fig. \ref{fig:ew_sample} we show the comparison between the predicted EWs from photometry and the spectro-EWs. The median EW(\oiiihb) is 904\r{A} ($\sigma$=544\r{A}), with 83\% (96\%) of the sample showing EW(\oiiihb)$>500~(300)$\r{A} (see horizontal lines in Fig. \ref{fig:ew_sample}). Additionally, in the galaxies where \hbeta~is not covered, the lower limits of EW(\oiiihb) are $>500~(300)$\r{A} in 66\% (92\%) of those cases.   We follow the same procedure to estimate the EW(\halpha) and we find that the median EW(\halpha) in the sample is 404\r{A} ($\sigma=$343\r{A}).

\section{Data analysis}\label{sec:data_analysis}

\subsection{SED fitting}\label{sec:sed}

\begin{figure}
    \centering
    \includegraphics[width=\linewidth]{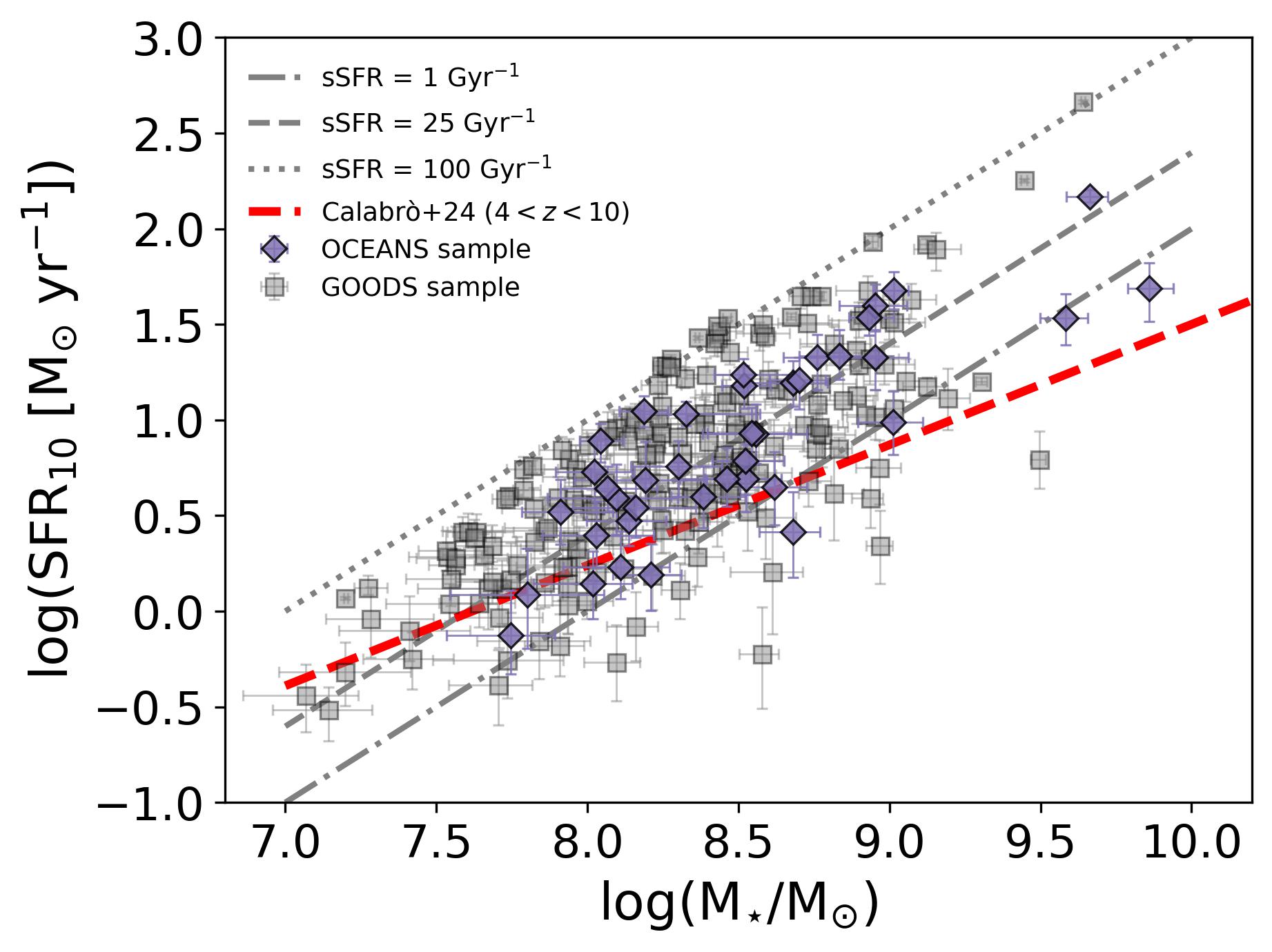}
    \caption{Distribution of the sample in the stellar mass-SFR plane. The purple symbols represent the galaxies in the \oc~subsample, while the gray symbols {show} the subsample in \gn~and \gs. The red dashed line is the MS from \cite{Calabro2024sigmasfr} at $z=4-10$. The gray lines represent lines of constant sSFR at different values according to the legend.}
    \label{fig:ms}
\end{figure}

To estimate the physical properties of the galaxies in our sample, namely stellar mass (\Mstar), star-formation rate (SFR), and dust attenuation (A$_V$), we performed SED fitting. We used \texttt{BAGPIPES} version 1.2.0 \citep{Carnall2018} with the \cite{Bruzual_2003} stellar population models and photometry from the ASTRODEEP-JWST catalogs \citep{Merlin2024}. We fixed the redshift to $z_{spec}$. We adopted a non-parametric SFH from \cite{Leja2019},  using eight time bins where SFR is fit with a constant value in each
bin. The first four bins are set to lookback times of 0--3,
3--10, 10--30, and 30--100 Myr, while the last four
bins are logarithmically spaced between 100 Myr and
$t_{max} = t_{universe} (z=z_{spec}) - t_{universe} (z=20)$. We allow the metallicity to freely vary up to 0.5~Z$_\odot$. The upper limit in metallicity is based on the stellar mass-metallicity relation observed at $z=3.5$ for a stellar mass of 10$^{11}$\Msun \,\citep{Llerena2022,Stanton2024}, which is in agreement with the range of stellar masses of the sample \citep{Llerena2024EELG}. For the dust component, we consider the \cite{Calzetti2000} attenuation curve and let A$_V$ vary between $0-2$ mag. We also include a nebular component in the model, and we let the ionization parameter $\log{\rm U}$ freely vary between $-4$ and $0$.

In Fig. \ref{fig:ms} we show the position of the selected sample in the stellar mass-SFR plane. We highlight the galaxies from the \oc~survey in purple symbols. The full sample covers a wide range of stellar mass ($\sim$3 dex) and averaged SFR in the last 10 Myr ($\sim$3 dex). They show a median stellar mass of log(\Mstar/\Msun)=8.32 and a median SFR averaged in the last 10Myr of log(SFR$_{10}$ [\Msun~yr$^{-1}$])=0.76. This leads to a high median sSFR of log(sSFR$_{10}$ [Gyr$^{-1}$])=1.5 (sSFR$_{10}\sim31~$Gyr$^{-1}$). As shown in Fig. \ref{fig:ms}, the sample has a mean offset of $\Delta_{\rm MS} = 0.33$ dex above the star-forming main sequence (MS), indicating that, on average, our galaxies have SFRs approximately 2.16 times higher than those predicted by the relation of \citet{Calabro2024sigmasfr} at similar redshifts, consistent with a starburst-like population. Regarding the dust {reddening}, the sample shows a median E(B-V)=0.11, assuming A$_V$/E(B-V)=4.05 \citep{Calzetti2000}.

\subsection{\betauv~and \muv~estimates}

\begin{figure}[t!]
    \centering
    \includegraphics[width=\linewidth]{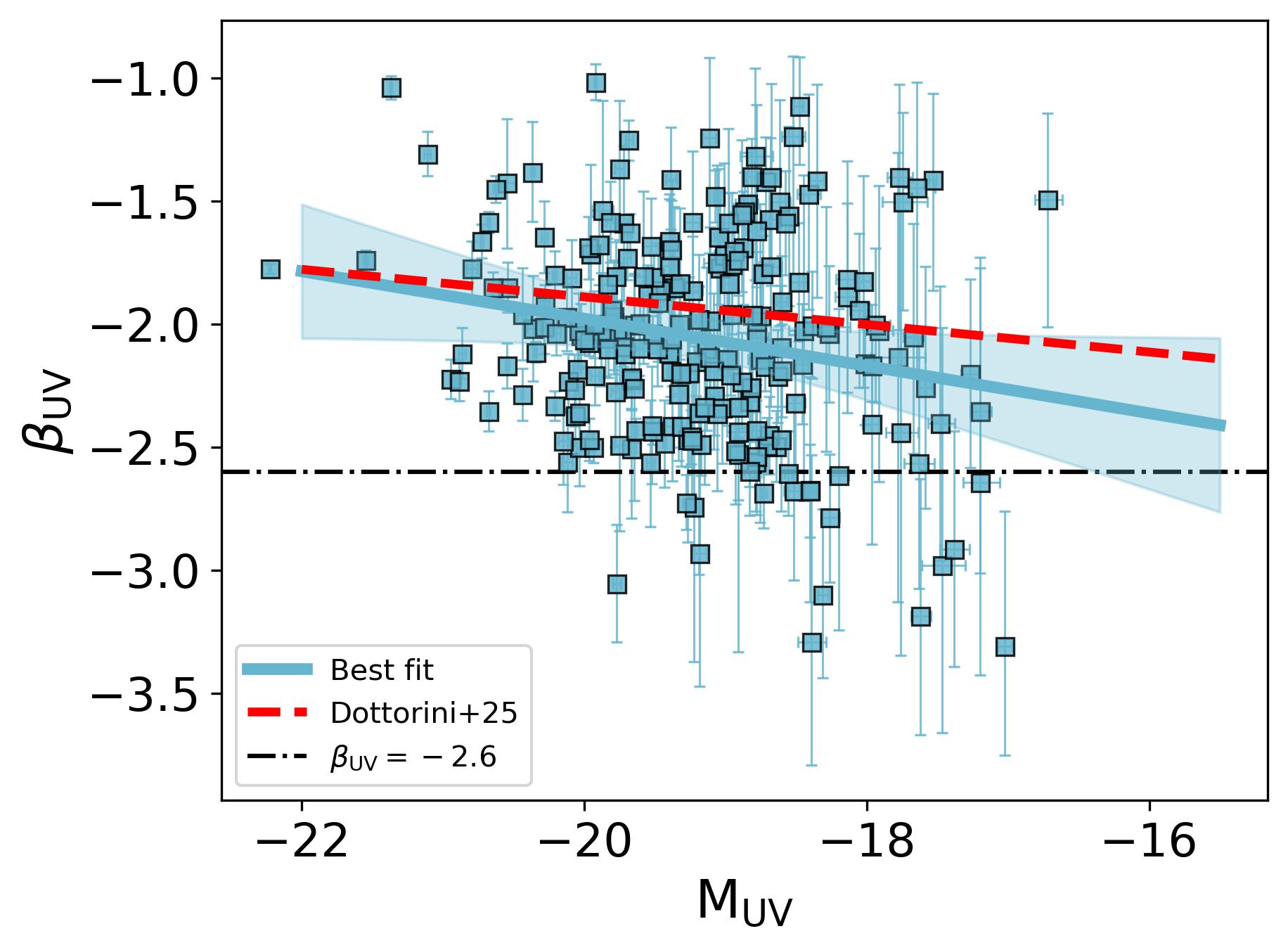}
    \caption{Relation between \betauv~and \muv~for the sample. The blue line is the best fit to our sample, with the shaded region representing the 3$\sigma$ uncertainty of the fit. The red dashed line is the relation from \citet{Dottorini2024} at similar redshifts. The dashed-dotted line is the blue limit of \betauv$=-2.6$ of dust-free stellar populations \citep[][]{Cullen2024}.}
    \label{fig:buv_muv}
\end{figure}

We estimate the UV continuum slope, \betauv, from the NIRCam photometry by fitting a power-law model, $f_\lambda \propto \lambda^{\beta_{\rm UV}}$, to the photometric flux densities sampling the rest-frame 1270-3000\r{A} range. The lower wavelength limit is consistent with the choice adopted by \citet{Dottorini2024}, while the upper limit is slightly extended to include a larger number of photometric bands. This approach is similar to that followed by \citet{Mascia2024ceers} to estimate \betauv~from photometric measurements. For galaxies at $z<4$, we further extend the upper wavelength limit to 3200\r{A} to maximize the number of available photometric bands. The fit is performed in log-log space using an MCMC approach implemented with \texttt{emcee} \citep{Foreman-Mackey2013}, adopting uniform priors of $-4 < \beta_{\rm UV} < 0$. We report the median of the posterior distribution as the best estimate of \betauv, with the 16th and 84th percentiles defining the lower and upper uncertainties, respectively. We obtained a median value of \betauv$=-2.04$ ($\sigma=0.42$), with values ranging from $-3.31$ and $-1.01$.

The rest-frame UV absolute magnitude at 1500\r{A}, \muv, was derived from the posterior model spectra obtained with \texttt{BAGPIPES}. For each posterior realization, we measured the mean flux density over a 100\r{A}-wide rest-frame wavelength interval centred at 1500\r{A}, corresponding to 1450-1550\r{A}. The flux density was converted to an AB magnitude and subsequently to the corresponding rest-frame absolute magnitude using the luminosity distance at $z_{spec}$. We adopt the median of the resulting posterior distribution as the fiducial \muv~value. The uncertainties are given by the 16th and 84th percentiles of the posterior distribution, corresponding to the lower and upper $1\sigma$ uncertainties, respectively. We find a median \muv=$-19.21$ ($\sigma=0.88$), with values ranging from $-22.22$ to $-16.71$. In Fig. \ref{fig:buv_muv}, we show the \betauv-\muv~relation for our sample. Our best-fit relation (blue line) is in good agreement, within $3\sigma$, with the relation reported by \citet{Dottorini2024} at similar redshifts. We note that the \betauv~measurements presented by \citet{Dottorini2024} are based on spectroscopy, whereas our estimates rely on photometric measurements. The agreement between the two relations therefore provides a consistency check for our photometric approach to estimating \betauv.

\subsection{Estimation of effective radius}\label{sec:radius}

To estimate the effective radius of the galaxies in the EGS field, we used the NIRCam imaging v1.0 of the CEERS survey with a pixel scale of 0.03'' \citep[][]{Bagley2022}. For galaxies in the \gn~and \gs~fields we used the NIRCam imaging DR5 from the JADES survey \citep[][]{Johnson2026}. We made a cutout of 3''$\times$3'' centered on the EELG. We applied a similar procedure to the RMS images.

The effective radii were estimated using \sersic\footnote{\url{https://github.com/pysersic/pysersic}}~\citep{Pasha2023} by fitting a single-component Sérsic model to the galaxy images in each of the F277W, F356W, and F444W filters. The fit used the observed RMS image as the uncertainty map and the corresponding JWST PSF obtained from each field.  First, sources were identified using a 2.5$\sigma$ detection threshold and a minimum of 10 connected pixels, followed by source deblending. The source closest to the image center was selected as the target galaxy, while the remaining detected sources were masked during the fit. The initial structural parameters for the Sérsic fits were estimated directly from the observed galaxy images using the \texttt{autoprior} functionality implemented in \sersic~using \texttt{photutils} \citep[][]{bradley_2026_19636730} to construct physically motivated prior distributions for the Sérsic parameters. The initial effective radius was allowed to vary within a broad uniform prior ranging from 0.3 to 2 times the initial estimate. The final effective radius was then obtained from the posterior distribution of the Sérsic model fitted. We adopt the median of the posterior distribution as the effective radius, and the 16th and 84th percentiles to quantify the lower and upper uncertainties, respectively.

We compute the effective radii in the NIRCam F277W, F356W, and F444W for all galaxies in the sample. To estimate the rest-frame optical effective radius, we considered the F277W filter for galaxies at $z<6$, F356W for galaxies at $6<z<8$ and F444W for galaxies at $z>8$. We obtained a median value of 667 pc in the sample, with values ranging from 217 pc to 4.7 kpc.

\subsection{Broad-component modeling}\label{sec:doublegau}

{We used \lime~to model the emission-line profiles of \halpha, \oiii, and \hbeta~in our EELG sample. For each emission line, we adopted a two-component Gaussian model consisting of a narrow component, tracing the systemic emission from the ionized gas, and a broad component, tracing the kinematic contribution of the outflowing gas. The model is expressed as}
\begin{equation}
    f_{\lambda}=A_N \exp\left(-\dfrac{(\lambda-\lambda_N)^2}{2\sigma_N^2}\right)+A_B \exp\left(-\dfrac{(\lambda-\lambda_B)^2}{2\sigma_B^2}\right)+C_{\lambda}.
\end{equation}

For modeling the broad component, we adopted that $A_B<0.5A_N$, and $\sigma_B>1.2\sigma_N$, consistent with other works \citep[e.g.][]{Carniani2024, Saldana-Lopez2025}. For the narrow component, we adopted a minimum $\sigma_N$ as the instrumental $\sigma_{instrumental}$ which is around 50-54 km s$^{-1}$ depending on redshift and the line. We set $\lambda_N$ and $\lambda_B$ as free parameters to allow velocity shifts between the narrow and the broad components. The ${\rm [O~III]}\lambda\lambda4959,5007$\r{A} doublet was modelled simultaneously, with the two components of the doublet sharing the same kinematics and their flux ratio fixed to 2.98. Similarly, \halpha~was fitted simultaneously with the ${\rm [N~II]}\lambda\lambda6548,6583$\r{A} doublet, whose components were assumed to share the kinematics of the narrow \halpha~component, with their flux ratio fixed to 2.94.

\begin{figure}[t!]
    \centering
    \includegraphics[width=0.85\linewidth]{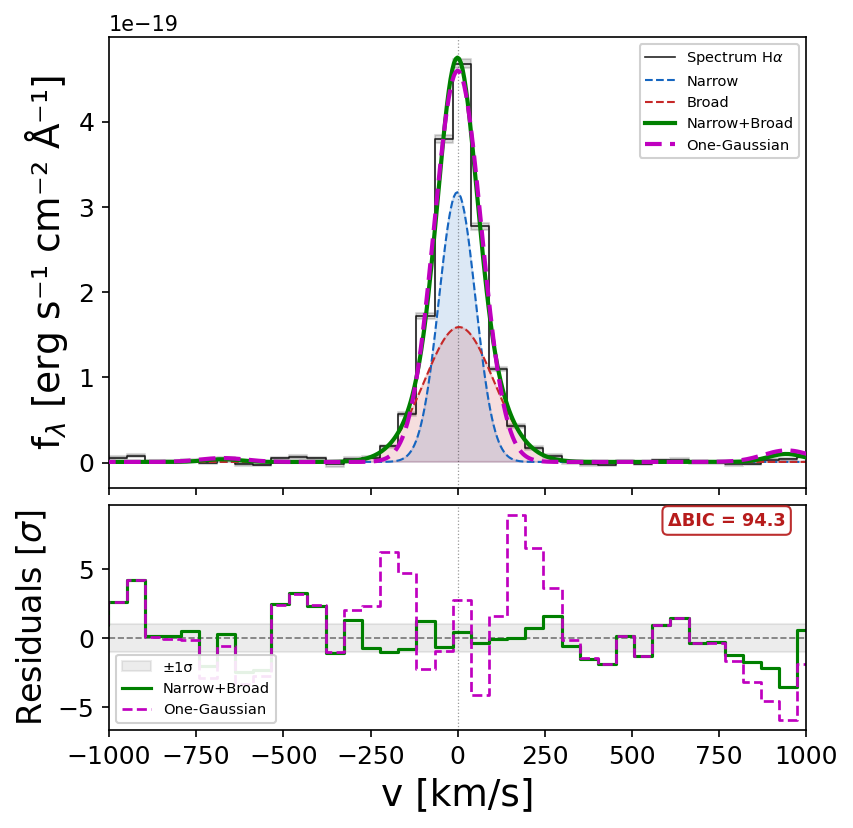}
    \caption{Example of the broad-component modeling in the \halpha~profile in OCEANS-149819. Top panel: The best narrow+broad (in green) and narrow-only (in magenta) fits to the observed line (in black). The narrow (broad) component of the narrow+broad model is shaded in blue (red). Bottom panel: Residuals of the models normalized by $\sigma$. Colors correspond to each model as in the top panel. The $\Delta$BIC value is displayed, which indicates strong evidence of the broad component. }
    \label{fig:example_fit}
\end{figure}

Each emission line was fitted using the same procedure, assuming a single Gaussian component as the null model. We then compared the Bayesian Information Criterion (BIC) values of the single- and two-component fits to assess whether the addition of a second Gaussian component was statistically justified. In Fig. \ref{fig:example_fit}, we show an example of an \oc~galaxy in the sample modeled following this procedure. The  residuals, shown in the bottom panel, are reduced by the narrow+broad Gaussian model (in green), which is reflected also in the large $\Delta$BIC value. 

In Fig. \ref{fig:delta_bic}, we show the distribution of $\Delta$BIC for the different modeled lines. Around 23-24\% of the observed \oiii\ and \halpha\ lines show $\Delta$BIC=BIC$_{\rm narrow}$-BIC$_{\rm narrow+broad}>6$, corresponding to strong evidence in favor of the two-component model \citep[e.g.][]{Kass1995,Fabozzi2014}. A lower fraction $\sim3\%$ of \hbeta\ lines are above this value, which is expected due to the lower S/N of the observed \hbeta~line compared to \halpha~and \oiii \citep{Xu2025}.  We investigate the impact of S/N on the detection of broad components in Sec. \ref{sec:inc_sn}.

\begin{figure}[t!]
    \centering
    \includegraphics[width=0.95\linewidth]{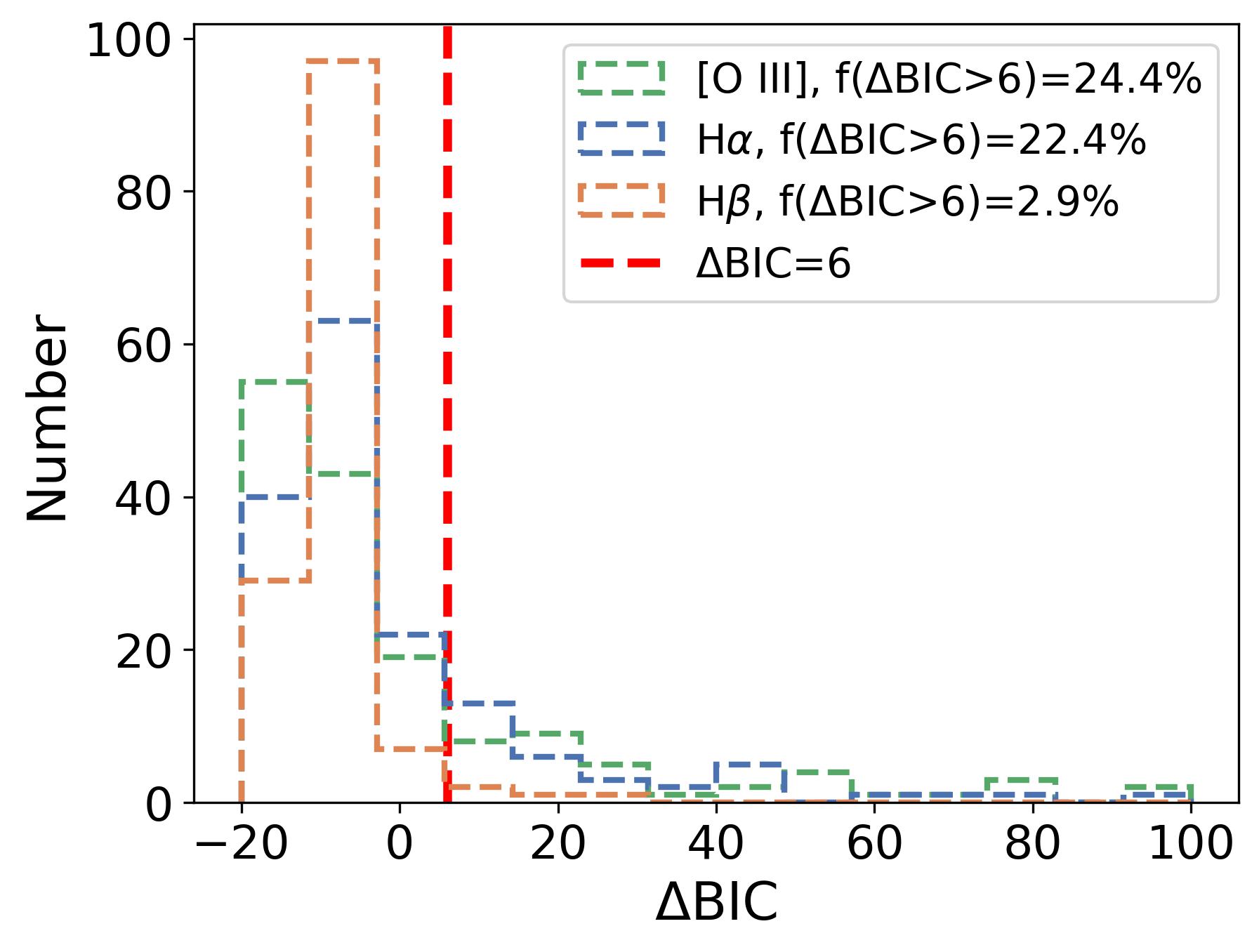}
    \caption{Distribution of $\Delta$BIC for the different lines. In green, \oiii. In blue, \halpha. In orange, \hbeta. The fraction of lines with $\Delta{\rm BIC}>6$ is shown in the legend.}
    \label{fig:delta_bic}
\end{figure}

\section{Results}

\subsection{Dependence of broad component incidence on S/N and EW}\label{sec:inc_sn}

To identify a broad component, we require both $\Delta{\rm BIC}>6$ and a conservative S/N~$>1$ of the integrated flux of the broad component. The $\Delta$BIC criterion is already highly restrictive; therefore, we adopt a relatively relaxed S/N threshold to avoid unnecessarily excluding potential broad component detections. Under this assumption, we find that 29 \oiii~lines show a broad component (18.5\%). For the \halpha~lines, we find that 31 profiles show evidence of a broad component (19.2\%). For \hbeta, we find evidence of a broad component only in one galaxy ($<1\%$). In particular, in galaxies in EGS with \oc~spectra, we find that 38\% (33\%) of \oiii~ (\halpha)~profiles show a broad component. Both fractions are higher than the corresponding incidences in the full sample. This difference may be partly driven by the longer integration times of the EGS observations, which provide greater sensitivity to faint broad components. 

In Fig. \ref{fig:o3_outflows} and Fig. \ref{fig:ha_outflows}, {we display} the resulting fits and the NIRCam imaging of the galaxies hosting an \oiii~and \halpha~broad component, respectively. {We note that we excluded four galaxies from our sample of broad components because, although a broad component was identified in their emission-line profiles, the NIRCam imaging suggests that this component may be associated with a merger rather than an ionized-gas outflow. The resulting fits of such systems, identified in \oiii, are shown in Fig.~\ref{fig:o3_merger}.}

{In Fig. \ref{fig:cum_outflows}, we summarize the emission-line coverage of our galaxy sample and the cumulative number of detected broad components as a function of redshift. The top panel shows the cumulative number of galaxies ($N_{\rm galaxies}$) with \halpha, \oiii, and \hbeta~coverage, as well as those with simultaneous coverage of \halpha~and \hbeta, and \halpha\ and \oiii. The line coverage depends on the wavelength coverage of the gratings, including gaps between grating bands, and on the S/N ratio of the emission lines.} In the sample, \hbeta~is covered in 137 galaxies, \oiii~in 156 galaxies, and \halpha~in 161 galaxies. Only in 89 galaxies, \oiii~and \halpha~are covered simultaneously.

In the bottom panel, we show the cumulative number of broad components detected in each emission line as a function of redshift ($N_{\rm broad}$). The redshift distributions show that broad \halpha~components are mostly detected at $z\lesssim6.3$, whereas broad \oiii~components are found over a wider redshift range, extending up to $z\sim8.8$. We identify 24 galaxies with a broad component detected only in \halpha, and 21 with a broad component detected only in \oiii. No galaxies show simultaneous detections of broad components in \halpha~and \hbeta. Among the galaxies with both \oiii~and \halpha~covered by the analyzed HR spectra, seven show broad components in both lines, six show broad \oiii~emission without a detected broad component in \halpha, and 11 show broad \halpha~emission with a narrow \oiii~component. In addition, 13 galaxies with detected broad \halpha~emission lack spectral coverage of \oiii.

\begin{figure}[t!]
    \centering
    \includegraphics[width=\linewidth]{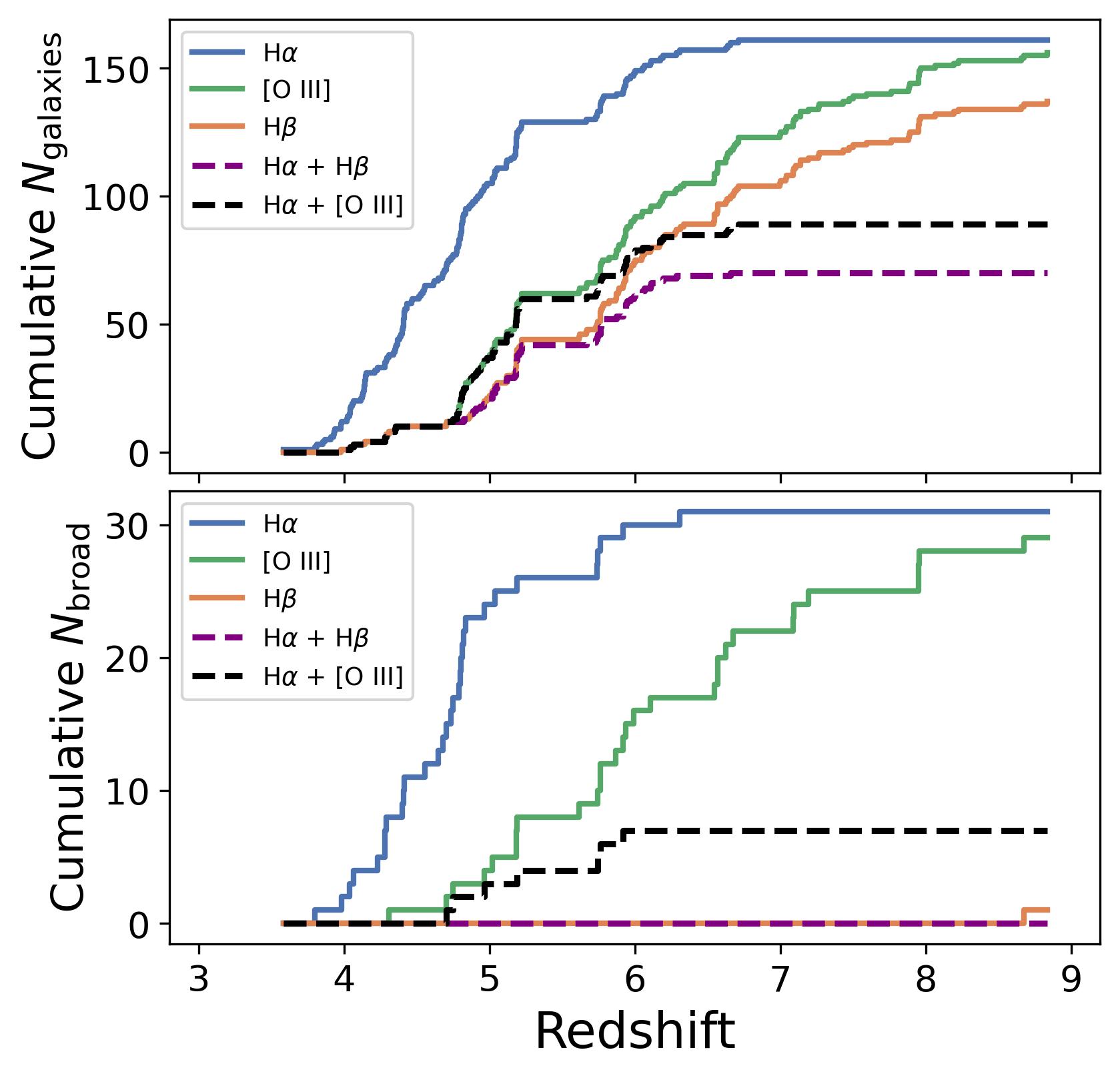}
    \caption{{Redshift distribution of the galaxy sample and cumulative number of galaxies with spectroscopic coverage (top panel) and detected broad components (bottom panel). In both panels, solid curves represent individual emission lines (\halpha, \oiii, and \hbeta), while dashed curves indicate the \halpha+\hbeta~and \halpha+\oiii~combinations. Colours identify the corresponding lines and line combinations.}}
    \label{fig:cum_outflows}
\end{figure}
\begin{figure}[t!]
    \centering
    \includegraphics[width=0.9\linewidth]{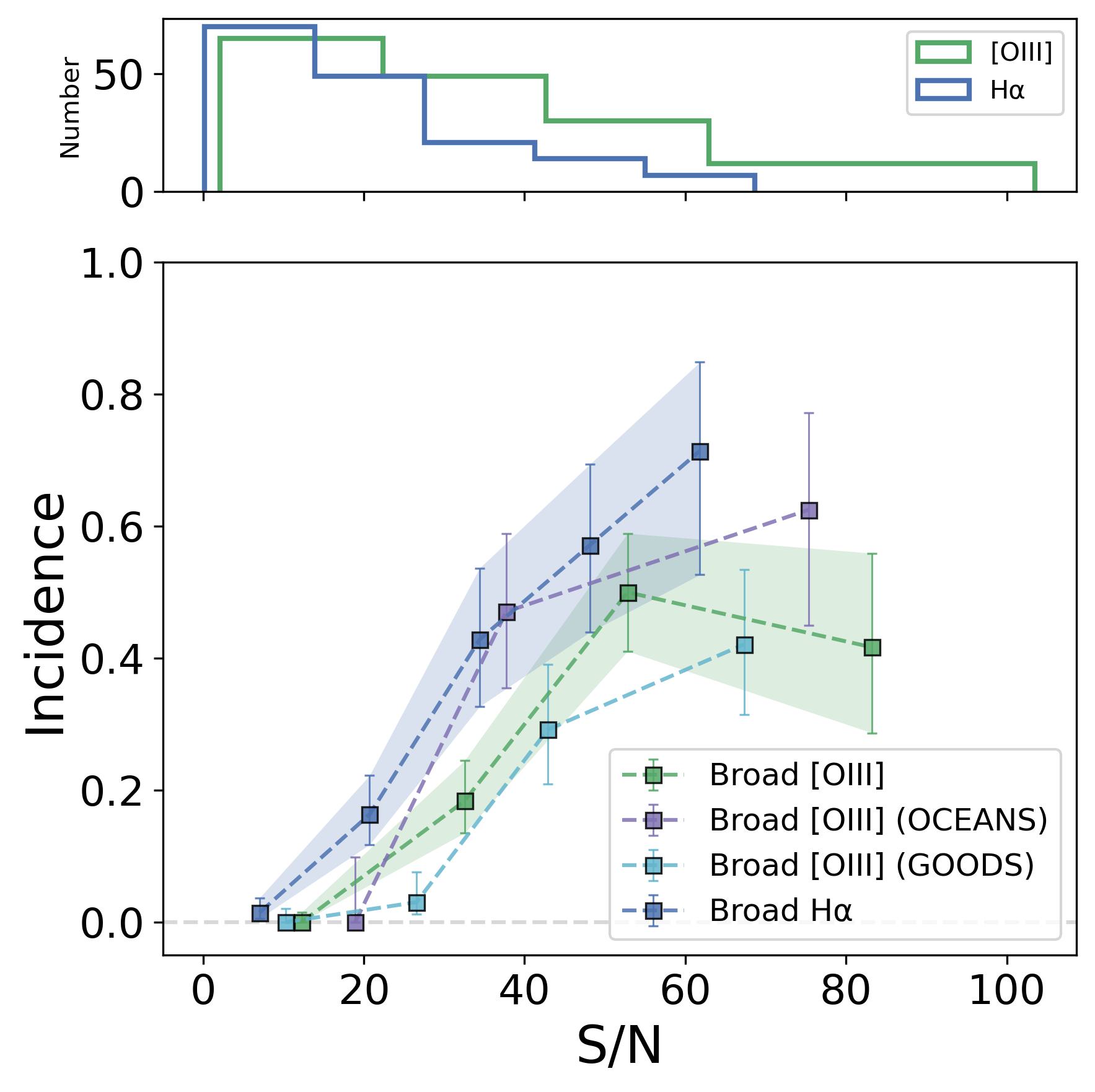}\\
    \includegraphics[width=0.9\linewidth]{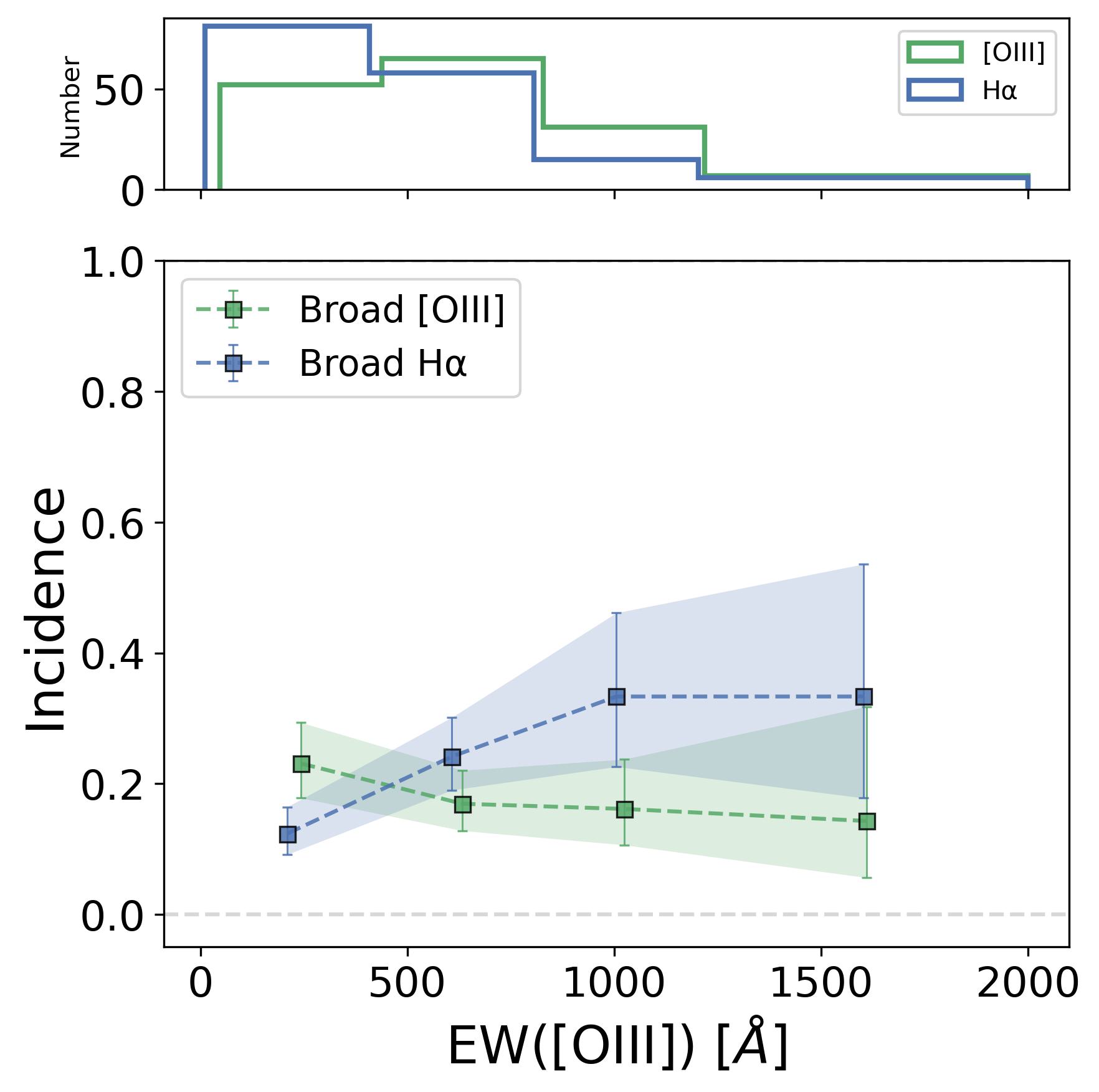}
    \caption{Broad component incidence as a function of emission-line S/N (top) and EW (bottom) for the \halpha~(blue) and \oiii~(green) emission lines. In each panel, the upper subpanel shows the distribution of the sample, while the lower subpanel shows the fraction of galaxies hosting a broad component in each bin. Error bars indicate the 68\% confidence intervals on the incidence, computed using the Wilson score interval for binomial statistics.}
    \label{fig:incidence}
\end{figure}

In Fig. \ref{fig:incidence}, we explore how the broad component incidence, defined as the ratio of galaxies hosting a broad component over the total number of galaxies, changes with S/N and EW. The incidence was computed in adaptive bins containing at least 5 galaxies. In the top panel, we show that the fraction of galaxies with a broad component increases with S/N for both \oiii~and \halpha. In particular, the incidence is below 20\% for emission lines with S/N $\lesssim 20$, suggesting that the detection of weak broad components becomes increasingly incomplete at low spectral quality. Above this threshold, the incidence rises steadily, suggesting that the observed trend is largely driven by detection sensitivity. \halpha~broad components show a slightly higher incidence for a given S/N compared to \oiii~broad components. A similar increasing trend is found separately in the subsample of \oc~and GOODS galaxies, with higher incidence in the \oc~galaxies for a given S/N. This suggests that not only S/N plays a role in detecting broad components, but also their intrinsic properties, which can lead to incomplete broad component samples (see Sec. \ref{sec:complete}).

In contrast, the bottom panel shows that the broad component incidence remains approximately constant with EW, with typical values of $\sim20-30$\%. A slight decrease is observed on average in galaxies with the highest EW(\oiii). This suggests that, once the emission lines are detected with sufficient S/N, the likelihood of identifying a broad component is largely independent of the line equivalent width for the range covered by our sample. We note, however, that the continuum is not directly detected in our spectra, and the EWs are therefore estimated using photometric continuum measurements (Sec. \ref{sec:photo-ew}). Consequently, the high EWs primarily reflect the strong contrast between the nebular emission lines and the photometrically inferred continuum, but do not necessarily imply sufficient spectroscopic sensitivity to detect faint broad components. Indeed, while the strong narrow nebular emission may be readily identified, weaker and more extended broad components may remain below our detection threshold.

An additional caveat when assessing the incidence of broad components is the inclination of the host galaxies, which may affect the detectability depending on their geometry and orientation with respect to the line of sight \citep[e.g.][]{Kostyuk2026}. To investigate this effect, we use the projected axis ratio $q=b/a$, where $a$ and $b$ are the semi-major and semi-minor axes measured from the morphological fits (see Sec. \ref{sec:radius}), respectively, as a proxy for galaxy inclination. However, reliably determining galaxy inclinations is particularly challenging for EELGs, given their compact sizes and often irregular morphologies (see Fig. \ref{fig:o3_outflows} and Fig. \ref{fig:ha_outflows}). Values of $q\approx1$ correspond to nearly circular projected morphologies, which may be consistent with face-on orientations for disc-like systems, whereas lower values indicate more elongated projected morphologies, potentially associated with more edge-on orientations. In our sample, we find a wide range of $q$ values, ranging from 0.16 to 0.99, with a median value of 0.53. We find that the incidence of broad components remains nearly constant ($\sim13-14\%$) across the range of $q$ ratios spanned by our sample, suggesting no strong dependence of broad component detectability on galaxy inclination in our data. Due to the clear increase in the incidence of broad components with increasing S/N, this indicates that spectral sensitivity has a stronger impact on their detectability than the projected axis ratio.

\subsection{Detection completeness of broad components}\label{sec:complete}

To investigate whether the observed incidence of broad components reflects a genuine fraction of galaxies that do not host broad components or is instead driven by limitations in their detectability, even at high S/N, we performed Monte Carlo simulations of synthetic spectra hosting broad \oiii~components. These simulations allow us to quantify the detection completeness across a range of spectral S/N values and broad-component properties. The simulations assumed a narrow \oiii~component with an observed velocity dispersion of $\sigma_N=60$~km s$^{-1}$ at $z=5$, into which we injected a broad component spanning a range of properties, including relative amplitude, velocity dispersion, and centroid shift. 

For the broad-to-narrow peak amplitude ratios ($A_B/A_N$), we use the discrete values of 0.10, 0.30, and 0.50, in agreement with the modeling in Sec. \ref{sec:doublegau}. Similarly, for the broad-to-narrow width ratios ($\sigma_B/\sigma_N$), we adopted the discrete values of 1.25, 1.5, and 1.75. We fix the outflow velocity (see Eq. \ref{eq:outvel}) to 220 km s$^{-1}$ (see Fig. \ref{fig:v_z}). The broad component centroid offset was then derived from the outflow velocity and the intrinsic velocity dispersion, with its sign randomly assigned to represent either a blueshift or a redshift. We ran the simulations over a grid of S/N with 14 discrete values ranging from 5 to 100, with 1000 realizations per grid point. Instrumental broadening was included in the synthetic spectra, and Gaussian noise was added with an amplitude set by the corresponding S/N value.

Each synthetic spectrum was fitted with narrow-only and narrow+broad Gaussian models, following the approach as in Sec. \ref{sec:doublegau}. We classified a broad component as detected when both $\Delta$BIC$>6$ and the integrated S/N of the broad component was $>1$, following the same criteria adopted for the observed spectra (see Section \ref{sec:inc_sn}). Completeness was calculated as the fraction of injected broad components recovered at each grid point. In the top panel of Fig. \ref{fig:completness} we show the smooth maps of completeness obtained by the simulations. For visualization purposes, the completeness maps were linearly interpolated onto a finer grid to produce smoother representations.

\begin{figure}[t!]
    \centering
    \includegraphics[width=\linewidth]{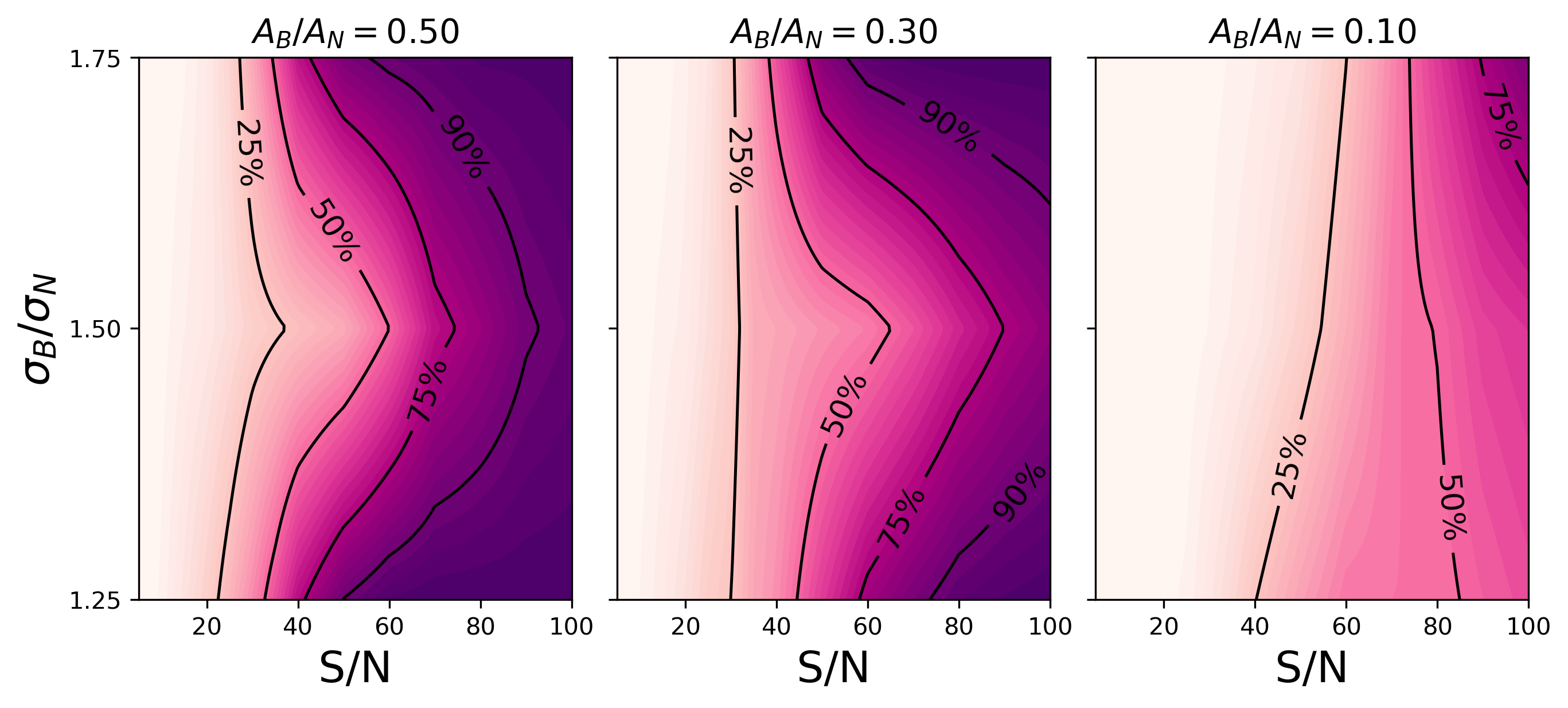}\\
    \includegraphics[width=\linewidth]{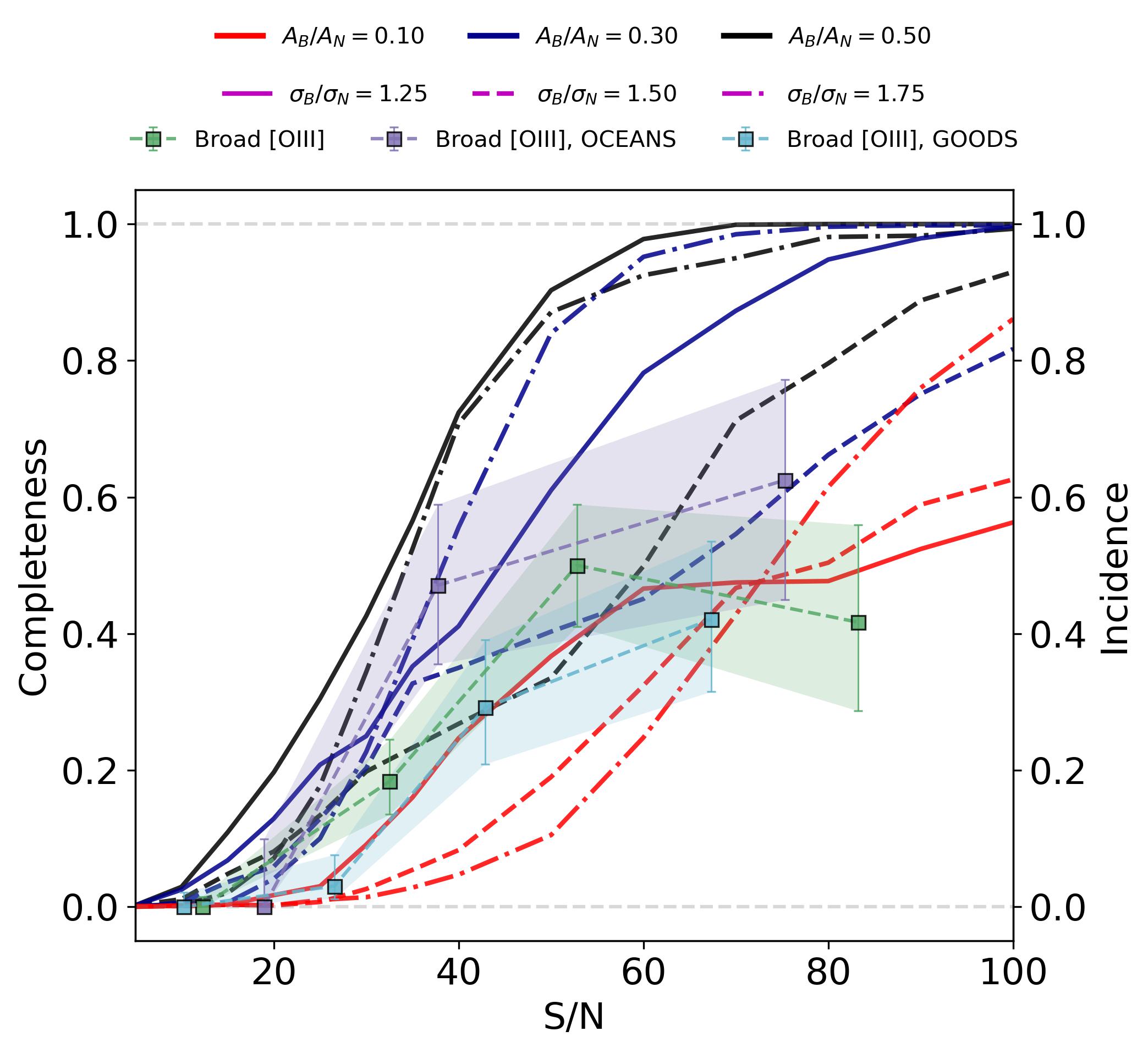}
    \caption{{Detection completeness of broad \oiii~as a function of S/N. Top panels: Completeness maps for the three $A_B/A_N$ ratios, as a function of S/N and $\sigma_B/\sigma_N$ ratio. Black contours indicate completeness levels of 25\%, 50\%, 75\%, and 90\% where available. Bottom panel: Completeness curves (left y-axis) for different fixed $A_B/A_N$ ratios (according to the color in the legend) and fixed $\sigma_B/\sigma_N$ ratios (according to the line style in the legend). Overplotted data points show the observed incidence (right y-axis) of broad \oiii~in the full sample (in green) and in the \oc~(in purple) and \gn~and \gs~subsamples (in blue), equivalent to Fig. \ref{fig:incidence}.}}
    \label{fig:completness}
\end{figure}

The simulations show that the detectability of broad \oiii~components depends strongly on their relative amplitude, velocity dispersion, and the spectral S/N. As expected, completeness increases with S/N and is generally higher for broader components with larger amplitudes. The effect of amplitude is particularly clear in the top panels, where components with $A_B/A_N=0.50$ reach completeness levels of 50\% for S/N$\gtrsim$40. A similar completeness is obtained in broad components with $A_B/A_N=0.30$  for S/N$\gtrsim60$.  Components with $A_B/A_N=0.10$ remain difficult to recover, with completeness generally below 25\% across most of the explored parameter space. 

{The bottom panel of Fig. \ref{fig:completness} compares the simulated completeness curves with the observed incidence of broad \oiii~in the full sample and in the \oc~and GOODS subsamples. Even if the intrinsic fraction of galaxies hosting broad components were constant across the S/N range, the observed incidence could still increase with S/N because the probability of detecting a broad component improves as the spectral quality increases. In this case, the observed incidence trend would be expected to broadly follow the S/N dependence of the detection completeness. For $A_{\rm B}/A_{\rm N}=0.3$, we find that the observed incidence trends broadly follow the completeness curves (blue lines), although some differences remain. We highlight that the median $A_{\rm B}/A_{\rm N}$ in our sample of broad components is 0.33. These results suggest that the observed increase in the incidence with S/N is  partly driven by variations in detection completeness, rather than solely reflecting an intrinsic increase in the broad component fraction. 

Broad components span a range of properties, including amplitude ratios, velocity dispersions, and centroid shifts, which affect their detectability. Consequently, our simulations, based on specific combinations of these properties, may not fully represent the diversity of the population. Moreover, as shown by the S/N distribution in Fig. \ref{fig:incidence}, a substantial fraction of our sample lies in regimes of low detection completeness. Some broad components may therefore remain undetected, particularly those with low amplitudes, even in spectra with relatively high S/N. The observed incidence should thus be regarded as a lower limit to the intrinsic fraction of galaxies hosting broad components.

\subsection{Origin of the broad emission-line components}\label{sec:bpt}

The broad emission-line components identified in our sample may have different physical origins. In particular, they could trace outflowing ionized gas driven by stellar feedback, or, alternatively, originate from the broad-line region (BLR) of AGNs. Distinguishing between these scenarios is particularly challenging for broad Balmer emission, which is a classical spectroscopic signature of type 1 AGNs. In this case, the broad Balmer lines originate in the compact, high-density BLR, while \oiii~is predominantly produced in the more extended narrow-line region (NLR) \citep[e.g.][]{Ho2008,Hickox2018}. However, broad \oiii~emission can also be present in AGNs, where it may trace ionized outflows driven by nuclear activity \citep[e.g.][]{Rakshit2018,Rojas2020}. Thus, the presence of broad components alone does not uniquely establish their origin. We therefore combine emission-line diagnostics and kinematic properties to assess whether stellar feedback or AGN activity is more likely to drive the observed broad emission.

To investigate the nature of the ionizing sources associated with the broad components, we use the BPT diagram \citep{BPT1981}, which distinguishes between emission predominantly powered by star formation (SF) and harder ionizing sources, such as AGNs. In particular, we examine whether galaxies hosting broad components occupy a preferential region of the BPT diagram compared to the overall sample. Figure~\ref{fig:bpt} shows the BPT diagram for our sample, using the narrow \oiii/\hbeta~and [N II]/\halpha~line ratios. The analysis is restricted to galaxies with both \halpha~and \oiii~covered and detected in the HR spectra, allowing a consistent classification of their dominant ionization mechanism. This includes 59 galaxies, of which 34 (52\%) have only an upper limit on [N II]. Galaxies are classified as hosting a broad component if it is detected in at least one of the analyzed emission lines (\oiii, \halpha, or \hbeta).

The distribution of galaxies with and without detected broad components shows substantial overlap across the BPT diagram. Notably, all galaxies hosting broad components lie within the SF region, according to the demarcation curve at $z\sim3$ from \citet{Kewley2013}. This suggests that ionized broad components are primarily found in EELGs dominated by stellar photoionization. Furthermore, the median positions of the two populations agree within the uncertainties. This indicates that the dominant ionization conditions traced by the narrow-line emission do not strongly distinguish EELGs with and without detected broad components. Nevertheless, their location in the SF region is consistent with stellar photoionization dominating the host-galaxy emission and supports a scenario in which stellar feedback contributes to driving the observed ionized gas outflows.

\begin{figure}[t!]
    \centering
\includegraphics[width=\linewidth]{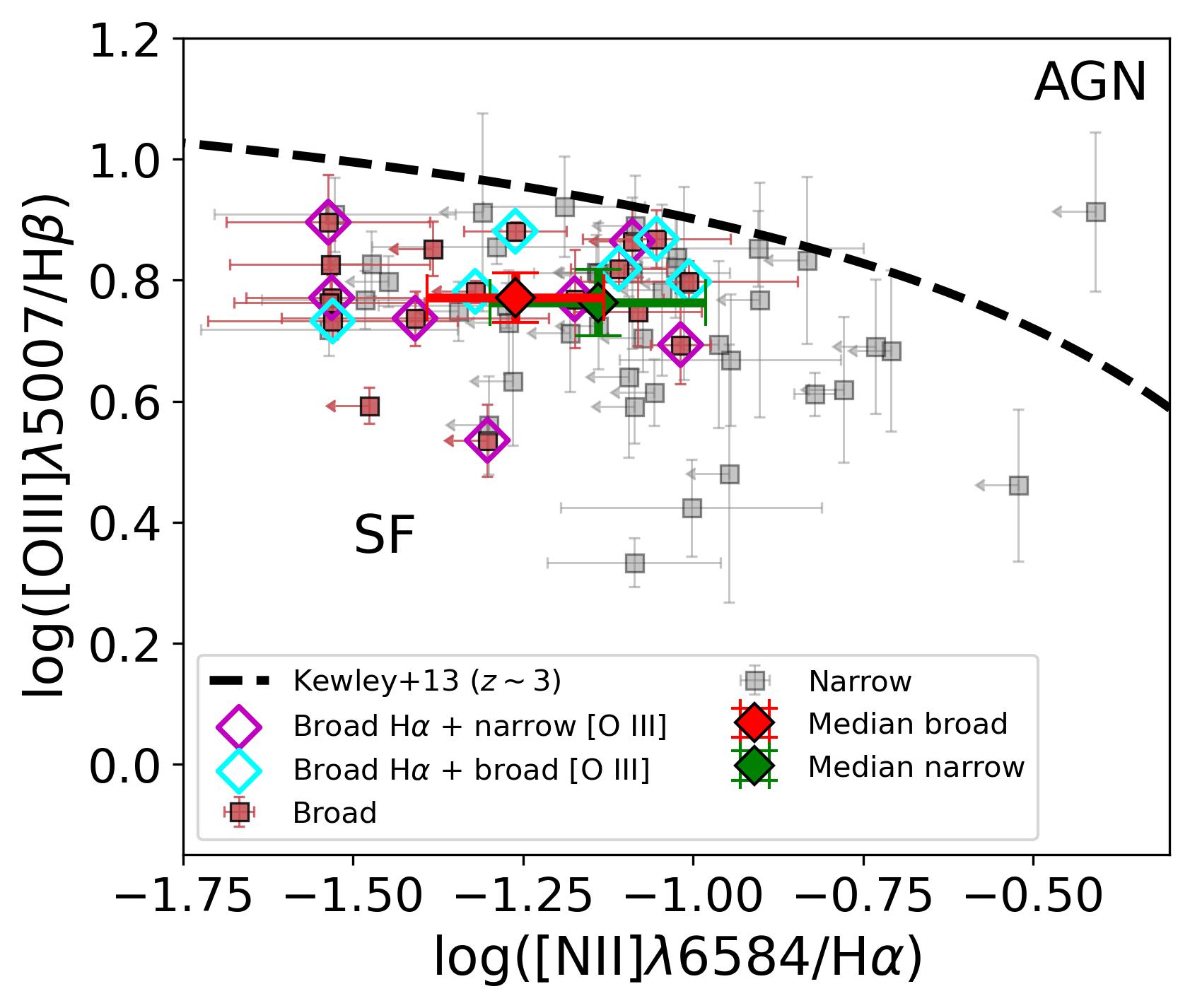}
    \caption{BPT diagram for galaxies with both \halpha~and \oiii~detected in the HR spectra. The \oiii/\hbeta~and [NII]/\halpha~ratios are referred to the narrow components of the fits. Galaxies with a broad component in at least one emission line are shown in red squares, and galaxies with narrow emission lines are shown in grey. The median values are shown with the red and green diamonds, respectively, and the error bars represent the median uncertainties. Galaxies with broad \halpha~and \oiii~are marked by a cyan open diamond, while galaxies showing a broad \halpha~but narrow \oiii~are marked with an open magenta diamond. The dashed black curve indicates the redshift-dependent classification boundary at $z\sim3$ from \citet{Kewley2013}. }
    \label{fig:bpt}
\end{figure}

The kinematic properties of the broad components provide an additional way to distinguish between outflowing gas and emission originating in the BLR. As shown in Fig.~\ref{fig:fwhm}, the FWHM values of the broad components are well below the threshold of 700 km s$^{-1}$ commonly adopted in AGN studies to identify broad-line AGNs (BLAGNs) \citep[e.g.][]{Brooks2026stack}. The median FWHM of our broad components is 257 km s$^{-1}$. We also examine the absolute velocity shifts, $|\Delta v|=|v_{\rm B}-v_{\rm N}|$, between the broad and narrow components, which have a median value of 32 km s$^{-1}$. In particular, galaxies with broad \halpha~but narrow \oiii~emission have a median $\mathrm{FWHM}_{\rm B}$ of 244 km s$^{-1}$ and similarly small velocity shifts. These relatively narrow widths and small velocity offsets are more consistent with outflowing ionized gas than with emission from a classical BLR, supporting a stellar-feedback origin for the broad components.

Overall, the location of galaxies hosting broad components in the SF region is consistent with a scenario in which stellar feedback plays a major role in driving ionized gas outflows, rather than AGN activity. In particular, the detection of broad components in both \oiii~and \halpha~supports an interpretation in terms of outflowing ionized gas (see cyan open diamonds in Fig. \ref{fig:bpt}). In our sample, we also identify galaxies with broad \halpha~but narrow \oiii~emission (see magenta open diamonds in Fig. \ref{fig:bpt}), a combination that may instead be associated with the broad \halpha~emission originates in the BLR. However, we note that these galaxies also lie within the SF region of the BPT diagram, indicating a stellar-feedback origin. We investigate the possibility that these broad \halpha~components are associated with BLAGN and discuss the implications for our broad component sample in Sec. \ref{sec:maybeagn}.

\subsection{Assessing a possible faint AGN contribution}\label{sec:maybeagn}

Although the BPT and kinematic diagnostics favor a stellar-feedback origin for the broad components, a contribution from faint AGNs cannot be completely ruled out, particularly in galaxies exhibiting broad Balmer emission. As discussed in Section~\ref{sec:inc_sn}, the comparison between broad \oiii~and \halpha~emission reveals different combinations of line profiles, with broad components detected in both lines in some galaxies and in only one line in others. This ambiguity is particularly relevant for galaxies exhibiting broad \halpha~emission together with narrow \oiii~emission. For galaxies with broad \halpha~emission but no \oiii~spectral coverage, we cannot determine whether a broad \oiii~component is also present. Thus, incomplete spectral coverage limits our ability to assess the relative contribution of AGN activity and stellar feedback to the broad emission across the full sample.

To further explore the AGN scenario, we estimate black hole masses (M$_{\rm BH}$) for galaxies with broad H$\alpha$ emission, following \citet[][Eq. 2]{Kocevski2023}, using the broad H$\alpha$ luminosity, $\rm L(H\alpha)_{\rm B}$, and the $\mathrm{FWHM}_{\rm B}$ of the broad component. Figure~\ref{fig:faintagn} compares these estimates with the stellar masses of the host galaxies. For galaxies with broad \halpha~but narrow \oiii~(green squares), the median estimated black hole mass is $\rm\log(M_{\rm BH}/M_\odot)=4.9$. For galaxies with broad components in both \oiii~and the Balmer lines (cyan squares), the median is slightly higher, at $\rm \log(M_{\rm BH}/M_\odot)=5.5$. The corresponding median for galaxies with broad \halpha~but no \oiii~spectral coverage (blue squares) is also $\rm\log(M_{\rm BH}/M_\odot)=4.9$. These broadly similar estimates indicate that the inferred M$_{\rm BH}$ do not differ substantially among the three categories. They also tend to follow the local relation for AGN host galaxies \citep[][]{Reines2015}. However, these estimates alone do not establish an AGN origin for the broad components, and the inferred median M$_{\rm BH}$ are lower than those typically reported for AGNs at similar redshifts \citep[e.g.][]{Harikane2023,Kocevski2023,Kokorev2023,Larson2023BH,Maiolino2024Nature,Wang2024,Ubler2024,Bogdan2024,Akins2025,Taylor2025,Arevalo-Gonzalez2026,Juodvbalis2026,Gupta2026}.

We also compare our estimates with those obtained from stacked spectra of weak AGNs at $z\sim1.5-6.7$, which show no evidence for a broad \oiii~component \citep{Brooks2026stack}. As shown in Fig.~\ref{fig:faintagn}, our estimates lie below the ranges of median black hole mass reported for those stacks at similar stellar masses. If the broad Balmer components in our galaxies are indeed associated with AGN activity, this would suggest that they host relatively low-mass black holes compared to those typically found in weak AGNs at similar stellar masses.

\begin{figure}[t!]
    \centering
\includegraphics[width=\linewidth]{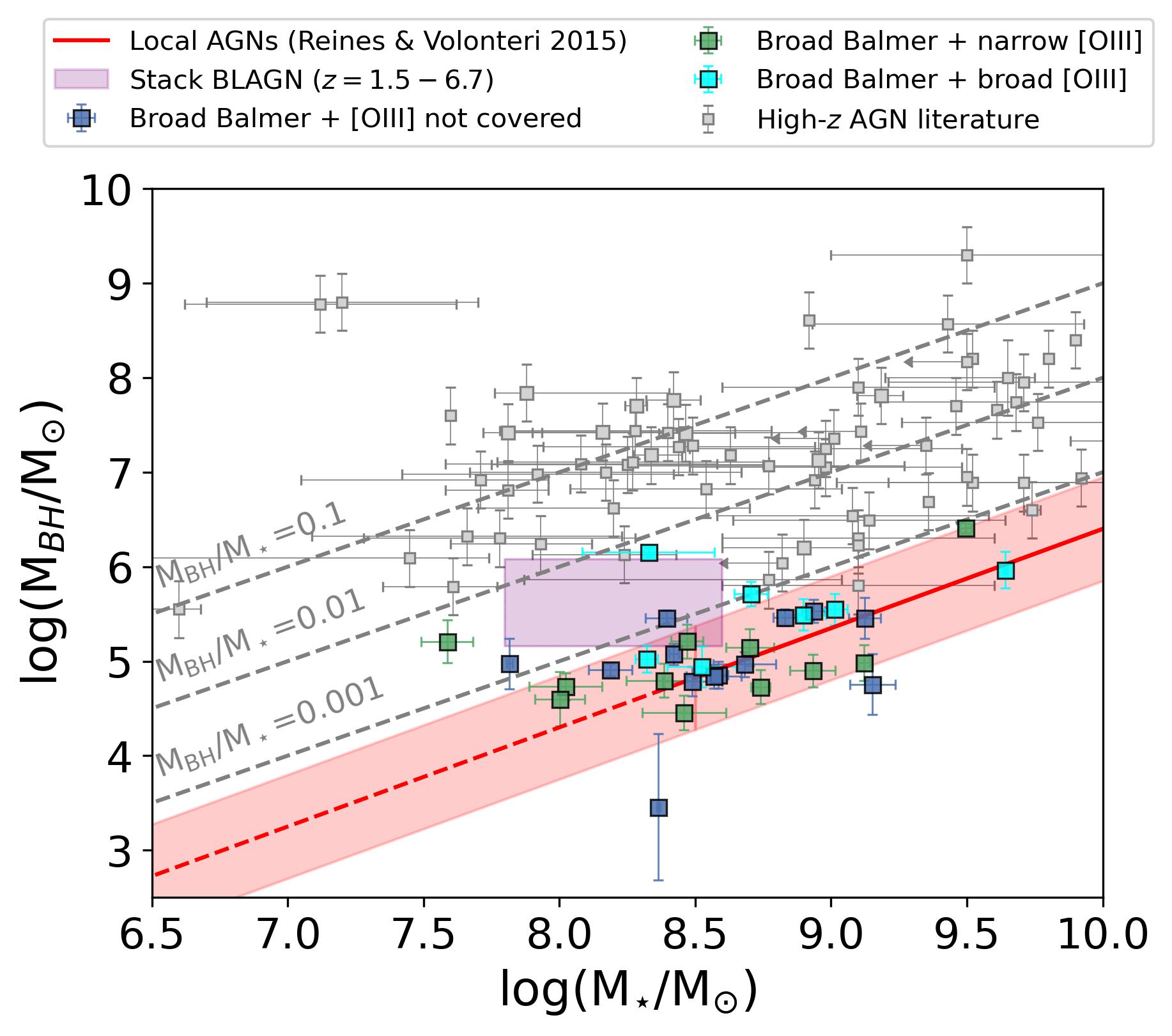}
    \caption{Black hole mass versus stellar mass relation for our sample. Sources with broad Balmer lines are divided into galaxies without covered \oiii~(in blue), galaxies with narrow \oiii~(in green), and galaxies showing both Balmer and \oiii~broad components (in cyan). Grey symbols represent literature measurements of high-$z$ AGNs \citep[][]{Harikane2023,Kocevski2023,Kokorev2023,Larson2023BH,Maiolino2024Nature, Wang2024,Ubler2024,Bogdan2024,Akins2025,Arevalo-Gonzalez2026,Juodvbalis2026}. The magenta shaded region represents the range of median values based on stacks of BLAGN at $z\sim1.5-6.7$ \citep{Brooks2026stack}. The red solid and dashed lines show the local black hole–stellar mass relation extrapolated to lower stellar masses \citep[][]{Reines2015}. The gray dashed lines represent lines of constant M$_{\rm BH}$/\Mstar~ratios.}
    \label{fig:faintagn}
\end{figure}

To investigate this possibility, we perform a stacking analysis of galaxies with broad Balmer components, separating those with and without individually detected broad \oiii~emission. The resulting stacked spectra are shown in Fig.~\ref{fig:stacks}. Interestingly, the stack of galaxies with broad \halpha~but narrow \oiii~emission reveals a broad component in \oiii, with $\mathrm{FWHM}_{\rm B}=171$ km s$^{-1}$ and $A_{\rm B}/A_{\rm N}=0.16$. Assuming an AGN origin for the broad \halpha~component, the corresponding estimated black hole mass is $\rm \log(M_{\rm BH}/M_\odot)=5.2$ ($\mathrm{FWHM}_{\rm B}=373$ km s$^{-1}$ in H$\alpha$). Similarly, the stack of galaxies with individually detected broad components in both \oiii~and the Balmer lines also shows a broad \oiii~component, with $\mathrm{FWHM}_{\rm B}=236$ km s$^{-1}$, $A_{\rm B}/A_{\rm N}=0.20$, and an estimated $\rm \log(M_{\rm BH}/M_\odot)=5.5$ ($\mathrm{FWHM}_{\rm B}=414$ km s$^{-1}$ in H$\alpha$). The detection of broad \oiii~emission in the former stack supports the possibility that, in at least some galaxies with broad \halpha~but narrow \oiii~components, the broad \oiii~emission falls below the detection limits of individual spectra, partly due to their lower S/N.

Overall, the emission-line diagnostics and kinematic properties favor a scenario in which the detected broad components predominantly trace ionized gas outflows driven by stellar feedback. Nevertheless, a contribution from faint AGNs, particularly in galaxies with broad Balmer emission, cannot be entirely excluded. Deeper spectroscopy with more uniform sensitivity and broader wavelength coverage, including both \oiii~and \halpha, will be essential to improve the detection of broad components and further distinguish between stellar- and AGN-driven emission.

\subsection{Outflow incidence and physical properties}\label{sec:inc_properties}
\begin{figure*}[t]
    \centering
\includegraphics[width=0.75\linewidth]{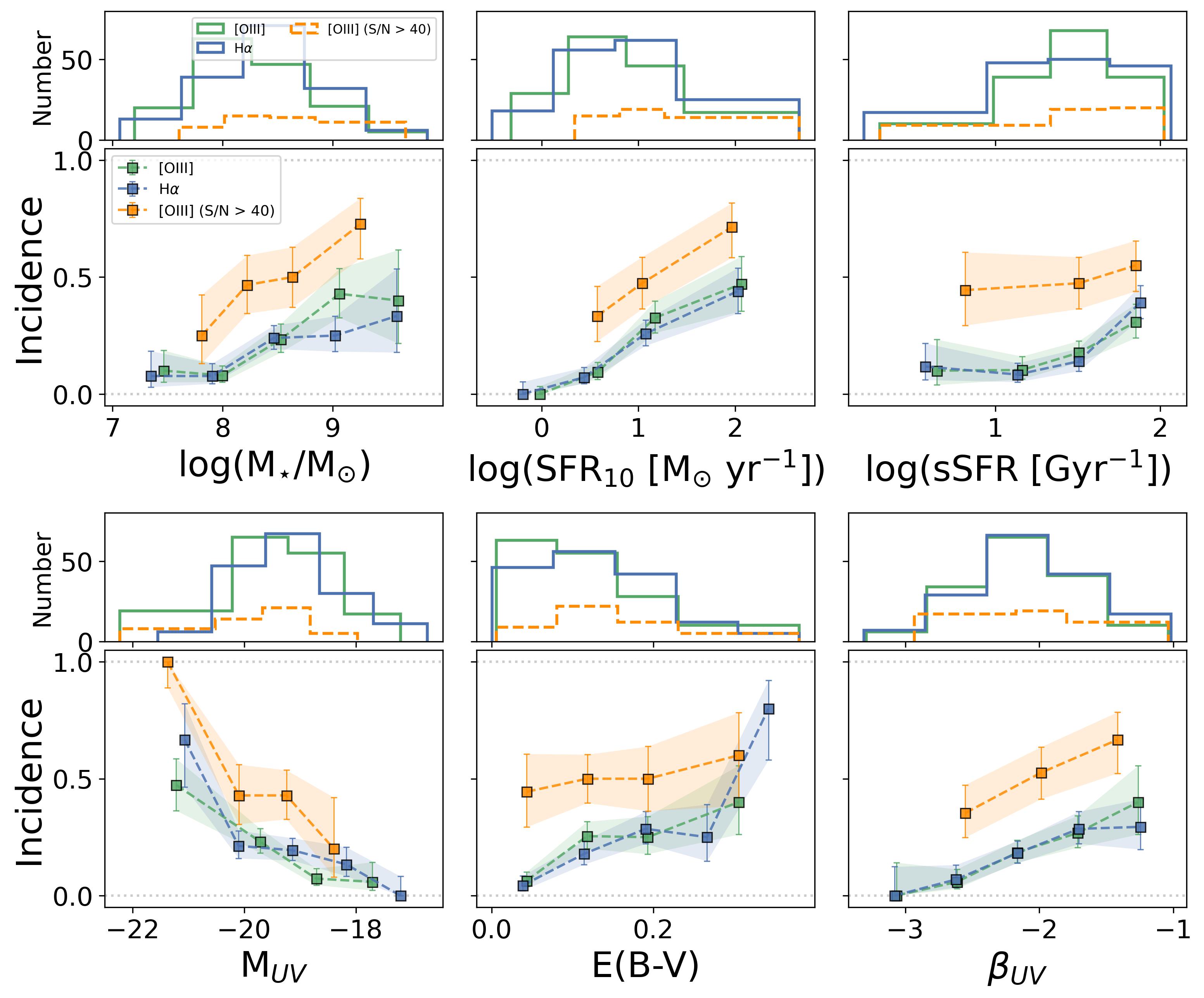}
    \caption{{Observed} outflow incidence as a function of the host-galaxy physical properties. From left to right, the panels show the dependence on stellar mass, SFR$_{10}$, sSFR, \muv, E(B-V) and \betauv. In each panel, the upper subpanel shows the distribution of the sample, while the lower subpanel shows the fraction of galaxies hosting an ionized-gas outflow identified from the \halpha~(blue) and \oiii~(green) emission lines. The orange curves show the outflow incidence in \oiii~restricted to galaxies with \oiii~S/N $>40$. Error bars {correspond to uncertainties as described} in Fig. \ref{fig:incidence}.}
    \label{fig:incidence_pp}
\end{figure*}
In the following sections, we characterize the physical properties of the broad components, which we interpret as outflows driven by stellar feedback. Figure~\ref{fig:incidence_pp} shows the dependence of the outflow incidence on several host-galaxy physical properties from SED fitting, namely stellar mass, SFR averaged over the last 10 Myr, sSFR, \muv, E(B-V), and \betauv. The incidence was computed in adaptive bins containing at least 5 galaxies. {We emphasize that these values correspond to the observed outflow incidences and may underestimate the intrinsic incidences due to incompleteness, as discussed in Sec.~\ref{sec:complete}}. For each parameter, the upper panel shows the distribution of the sample, while the lower panel presents the fraction of galaxies hosting an outflow as identified from the \halpha~and \oiii~emission lines. 

We find an increasing trend in the outflow incidence with SFR, as well as with stellar mass and sSFR, suggesting that the occurrence of outflows is related to the properties of the star-forming galaxies. The connection with star-formation activity is further explored through the SFR surface density in a complementary, spatially resolved analysis of ionized outflows, which will be presented in Starrs et al. \textit{(in prep.)}. We also find a higher incidence in galaxies with lower (i.e. brighter) \muv, with an incidence of $\lesssim5\%$ among galaxies with \muv$\gtrsim-18$. However, this trend may partly reflect differences in spectral sensitivity, as brighter galaxies tend to have higher S/N spectra, making broad components more readily detectable. We further observe an increasing incidence with E(B-V) and \betauv, suggesting that broad components are more frequently detected in galaxies with redder UV continua and higher dust reddening. A summary of the Spearman correlation coefficients ($\rho$) and the corresponding $p$-values is presented in Table~\ref{tab:incidence_correlations}.

To assess whether the observed trends in outflow incidence are partly driven by differences in spectral sensitivity, we repeated the analysis for galaxies with a line S/N $>40$. This threshold was adopted based on the simulations presented in Fig.~\ref{fig:completness}, for which the average detection completeness reaches $\sim$40\% at this S/N. The resulting high-S/N subsample comprises 48 galaxies for \oiii~and 25 for \halpha. Figure~\ref{fig:incidence_pp} shows the corresponding \oiii~incidence trends in orange; we omit the \halpha~results for clarity, as the smaller sample size leads to substantially larger scatter. As expected, the high-S/N subsample generally exhibits higher outflow incidences, reflecting the increased sensitivity to broad components. Nevertheless, some of the trends observed in the full sample persist. In particular, the \oiii~outflow incidence remains anticorrelated with \muv~($\rho=-0.89$, $p=0.019$), while positive correlations with SFR and \betauv~remain suggestive, although they are no longer formally significant ($p\simeq0.07$). The correlations with the remaining properties are weaker. The \halpha~high-S/N subsample shows similar qualitative trends for some properties, but its limited size and the resulting small number of bins prevent us from drawing robust conclusions. 

Overall, these results suggest that spectral sensitivity contributes to the observed incidence trends, as broad components may remain undetected in lower-S/N spectra, particularly in bins containing low-mass, faint-UV or low-SFR galaxies. However, the persistence of some correlations in the high-S/N \oiii~subsample also suggests that the underlying physical properties of galaxies play a role in regulating the incidence of ionized outflows, as proposed in previous studies \citep[e.g.][]{Carniani2024,Jensangjun2026}.

\begin{table}
\centering
\caption{Spearman correlation coefficients between outflow incidence and galaxy physical properties. Correlations are calculated using 15 initial bins, with a minimum of five galaxies per bin, for the full sample and for the subsample with spectral S/N > 40. Adjacent bins are merged when necessary to ensure the minimum number of galaxies per bin.}
\label{tab:incidence_correlations}

{\tiny
\begin{tabular}{llcccc}
\hline
Line & Parameter &
$\rho_{\rm all}$ & $p_{\rm all}$ &
$\rho_{\rm S/N>40}$ & $p_{\rm S/N>40}$ \\
\hline
\halpha& log(M$_{\star}$/M$_{\odot}$) & $0.88$ & $<0.05$ & $0.40$ & $0.600$ \\
 & log(SFR$_{10}$ [M$_{\odot}$ yr$^{-1}$]) & $0.99$ & $<0.05$ & $1.00$ & $<0.05$ \\
 & log(sSFR [Gyr$^{-1}$]) & $0.51$ & $0.087$ & $0.80$ & $0.200$ \\
 & M$_{UV}$ & $-0.63$ & $<0.05$ & $-1.00$ & $<0.05$ \\
& E(B-V) & $0.74$ & $<0.05$ & $0.40$ & $0.600$ \\
& $\beta_{UV}$ & $0.74$ & $<0.05$ & $1.00$ & $<0.05$ \\
\hline
\oiii & log(M$_{\star}$/M$_{\odot}$) & $0.87$ & $<0.05$ & $0.64$ & $0.173$ \\
 & log(SFR$_{10}$ [M$_{\odot}$ yr$^{-1}$]) & $0.95$ & $<0.05$ & $0.77$ & $0.072$ \\
 & log(sSFR [Gyr$^{-1}$]) & $0.88$ & $<0.05$ & $0.20$ & $0.747$ \\
 & M$_{UV}$ & $-0.92$ & $<0.05$ & $-0.89$ & $<0.05$ \\
 & E(B-V) & $0.53$ & $0.095$ & $0.04$ & $0.939$ \\
 & $\beta_{UV}$ & $0.95$ & $<0.05$ & $0.71$ & $0.071$ \\
\hline
\end{tabular}
}

\end{table}

\subsection{Outflow properties}\label{sec:out_prop}

In this section, we characterize the properties of the detected outflows. First, we estimate the outflow velocity, which is given by
\begin{equation}\label{eq:outvel}
    v_{out}=|v_{B}-v_{N}|+2\sigma_{B,i}
\end{equation}
where $|v_{B}-v_{N}|$ is the shift between the peak velocities
of the broad and narrow components, and $\sigma_{B,i}=\sqrt{\sigma_{B}^2-\sigma_{instrumental}^2}$ is the velocity dispersion of the broad component, deconvolved by the instrumental broadening \citep[e.g.][]{Carniani2024,Cooper2025}. We find that in 45\% of the \halpha~outflows, this component is blueshifted by a median value of -31 km s$^{-1}$, while the others are redshifted by a median value of 31 km s$^{-1}$. This yields a median $v_{out}$=279 km s$^{-1}$.  Regarding \oiii~outflows, we find that 38\% of the outflows are blueshifted with a median value of -26 km s$^{-1}$, and the others are redshifted by a median value of 41 km s$^{-1}$. This yields a median $v_{out}$=229 km s$^{-1}$. In Fig. \ref{fig:v_z} we show the evolution with redshift of outflow velocities in the sample, which is on average consistent with the predictions from the TNG50 simulation up to $z\sim7$ for a comparable range of stellar mass \citep{Nelson2019}. The median value is consistent with the predictions from hydrodynamical simulations of the warm phase of outflows \cite[][]{Chen2026}. The measured values in our sample are consistent with the range of outflow velocities measured in samples of EELGs at $z\sim3$ \citep{Llerena2023}. In most cases, the outflow velocities we measure are well below the high velocities predicted by simulations of AGN-driven outflows for black hole masses $>10^6$~\Msun~\citep[e.g.][]{Dave2019}. Only a few outflows reach velocities comparable to these predictions. However, we note that the predicted velocities are consistent with the high-velocity outflows reported by \citet{Cooper2025} based on medium-resolution spectroscopy.

\begin{figure}[t!]
    \centering
\includegraphics[width=\linewidth]{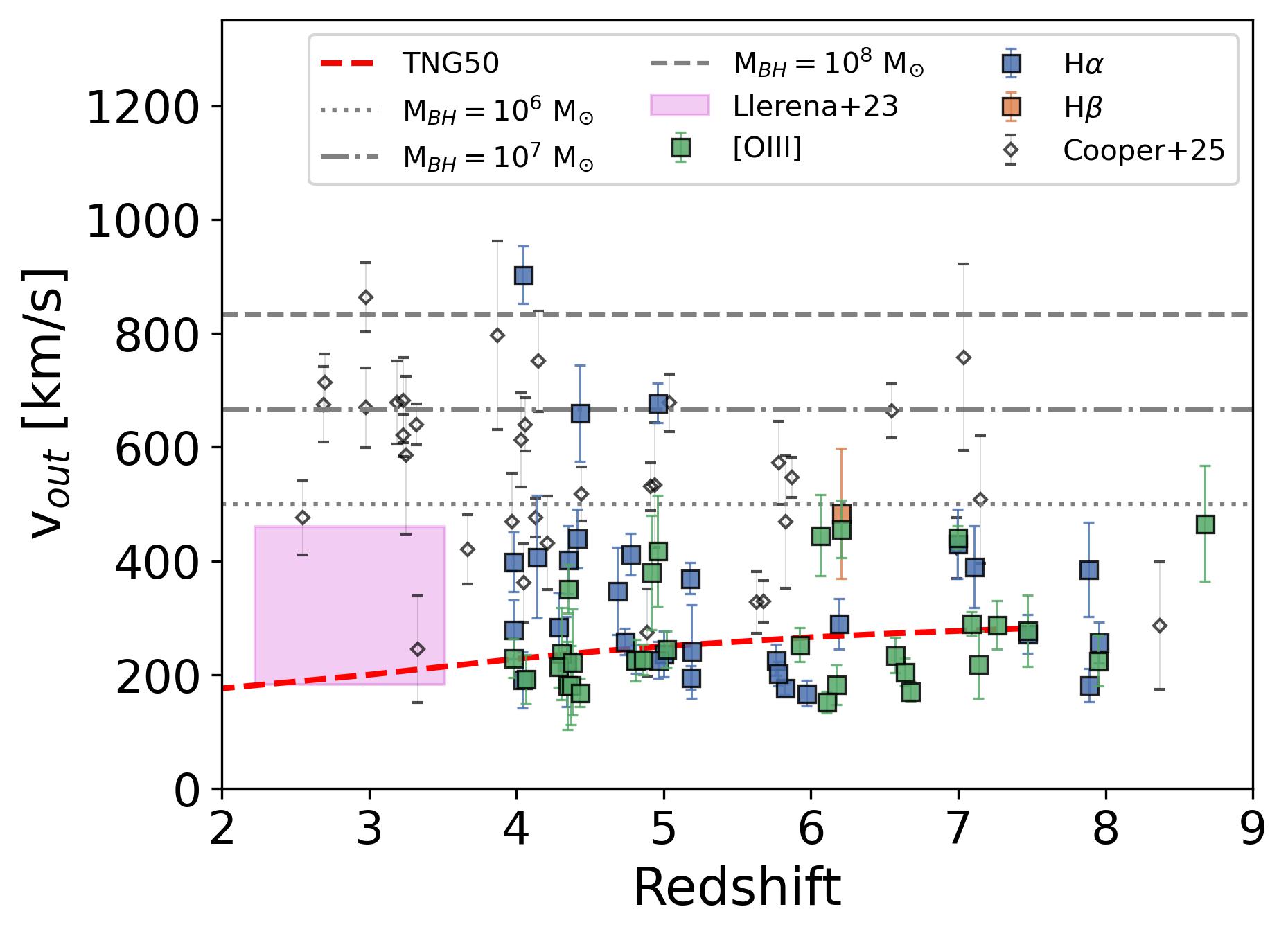}
    \caption{Outflow velocity as a function of redshift for galaxies with detected ionized outflows. Measurements derived from the \oiii~ (green), \halpha~ (blue), and \hbeta~ (orange) emission lines are shown separately. The dashed red curve shows the predicted evolution of the median outflow velocity from the TNG50 simulation for comparison \citep{Nelson2019}. Open diamonds are high-velocity outflows from \citet{Cooper2025}. The magenta shaded region represents the range of outflow velocities in EELGs at $z\sim3$ \citep{Llerena2023}. The gray lines correspond to outflow velocities of radiative AGN winds at a given BH mass based on cosmological simulations \citep[][]{Dave2019}.}
    \label{fig:v_z}
\end{figure}

\begin{figure*}
    \centering
\includegraphics[width=\linewidth]{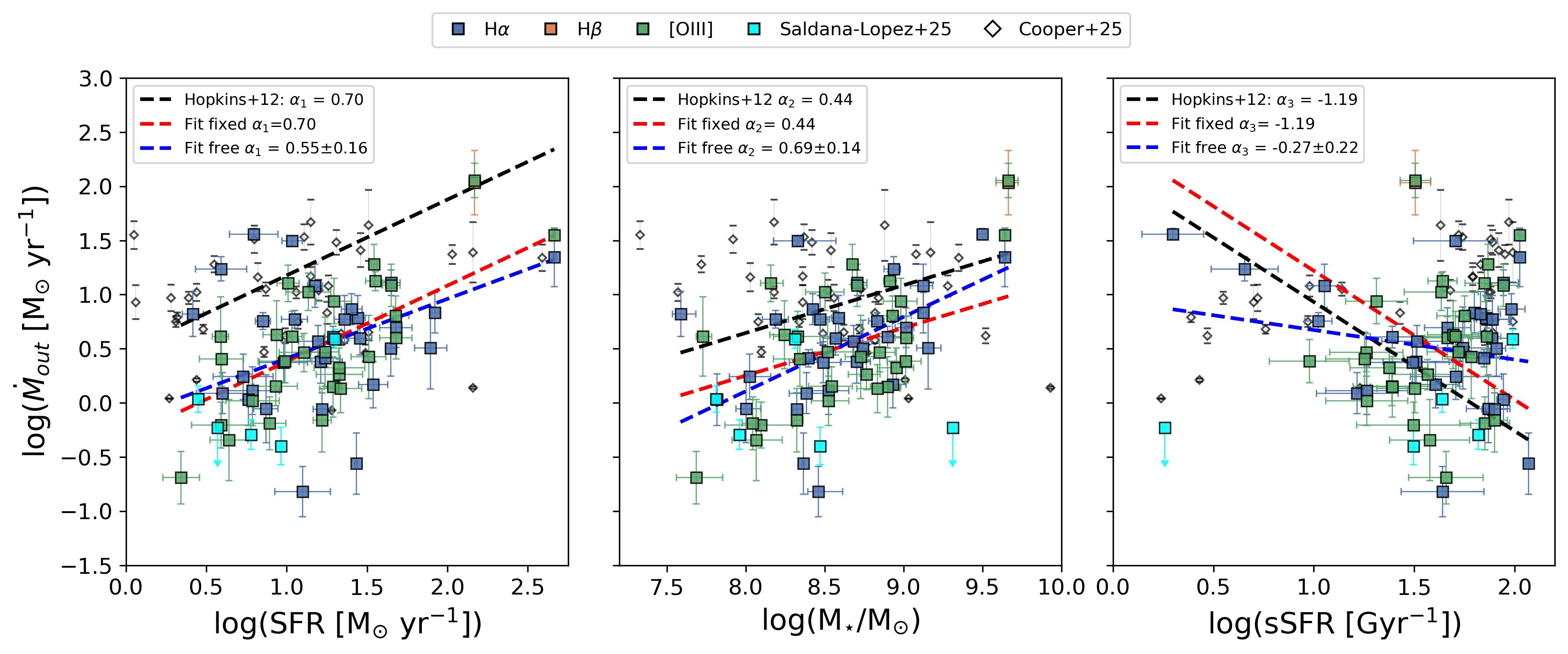}
    \caption{Ionized mass outflow rate as a function of the SFR, stellar mass, and sSFR. Measurements derived from \halpha~(blue), \hbeta~ (orange), and \oiii~(green) are shown separately. Cyan symbols indicate the measurements from \citet{Saldana-Lopez2025} for comparison, while open diamonds are from \citet{Cooper2025}. The black dotted line shows the scaling relation predicted by \citet{Hopkins2012}, normalized to their fiducial model, while the red dashed line shows the same relation with the normalization fitted to our data. The blue dashed lines are the best-fit with a free slope.}
    \label{fig:massrate}
\end{figure*}

We estimate the mass of the outflowing gas using the relations from \citet{Carniani2015} as
\begin{equation}    
M_{out}~[\rm M_{\odot}]=1.7\times10^9\left(\dfrac{500 ~{\rm cm}^{-3}}{n_e}\right)\left(\dfrac{L(H\alpha)_{B}}{2.79\times10^{44}~{\rm erg~s}^{-1}}\right)
\end{equation}
for \halpha~outflows, assuming \halpha/\hbeta = 2.79 under case B approximation for T$_e$ = 15 000 K \citep[][]{EPM2017}. For \oiii~outflows we use the relation 
\begin{equation}    M_{out}~[\rm M_{\odot}]=0.8\times10^8\left(\dfrac{500~{\rm cm}^{-3}}{n_e}\right)\left(\dfrac{L([O III])_{B}}{10^{44}~{\rm erg~s}^{-1}}\right)\left(\dfrac{Z_{\odot}}{Z_{out}}\right)
\end{equation}
For these estimations, we assumed an electron density $n_e$=380 cm$^{-3}$,
which is the typical value estimated from deep observations of
$z\sim2$ star formation-driven outflows \citep[][]{Forster2019} and has also been adopted by other works at higher redshifts \citep[e.g.][]{Carniani2024,Cooper2025}

We note that the mass of the outflowing gas depends on gas-phase metallicity in the case of \oiii~outflows. If the outflow components of both \halpha~and \oiii~emission lines originate from the same outflowing gas, we expect their estimated masses to be the same. In such a case, the fluxes of broad components are expected to follow $\rm F({\rm [O III]})_{B}=F({\rm H\beta})_{B}\times 21.25\times Z_{out}$ \citep[][]{Carniani2015,Zamora2025}, where $Z_{out}$ is the gas-phase metallicity relative to the
solar value. Based on the galaxies in our sample with both \halpha~and \oiii~outflows, and assuming \halpha/\hbeta = 2.79, we find a median $Z_{out}=0.25~Z_{\odot}$, with values ranging from $\sim$0.22-0.28~Z$_{\odot}$ (see Fig. \ref{fig:zmet}). Recent studies have shown that outflowing gas is more metal-enriched than the gas in the host
galaxies. On average, outflowing gas presents $\sim$0.13 dex higher metallicities \citep[e.g.][]{Hogarth2020,Rodriguezpino2026}. 

We estimate the gas-phase metallicity of the host galaxies from the observed emission-line fluxes from PRISM spectra using the strong-line calibration from \cite{Sanders2024}. Specifically, we use the \oiii, \oii, and \hbeta~emission-line fluxes. We adopt the PRISM measurements for these estimates because they provide broader \oii~coverage than the \gb~and \gr~gratings. In our sample, \oii~is covered by the PRISM spectra for 201 galaxies, compared to only 66 galaxies in the HR gratings. Among these, \oii~is detected in 94 galaxies in the PRISM spectra, compared to 23 in the HR spectra. To maximize the sample size and statistical significance, we therefore use the PRISM measurements to estimate the gas-phase metallicities. For the subsample of galaxies with \oii~detections in both PRISM and HR spectra, we find good agreement between \oii~integrated flux measurements, with a median difference of 0.03 dex.

We estimate 12+log(O/H) using the R23 ratio, defined as R23=(\oiii+\oii)/\hbeta}. Since the R23 calibration is double-valued \citep{Sanders2024}, we use the mass–metallicity relation (MZR) from \cite{Gimenez2026} as a reference to select the solution closest to the metallicity predicted from the stellar mass of each galaxy. This MZR was empirically derived using oxygen abundances determined through the direct electron-temperature method and covers the stellar-mass and redshift ranges probed by our sample. We account for uncertainties in the emission-line fluxes, stellar masses, and MZR parameters through a Monte Carlo approach, deriving the metallicity uncertainties from the 16th and 84th percentiles of the resulting distributions. In our sample hosting outflows, we estimate a median gas-phase metallicity 12+log(O/H)=7.64 ($\sigma=0.22$), which corresponds to $\sim$0.10~Z$_{\odot}$. We find that the gas-phase metallicity of the outflowing gas is higher than in the host galaxy, consistent with metal-enriched outflows. 

To estimate the mass of the outflowing gas, we assume an enriched outflow with a metallicity corresponding to the median value of $Z_{\rm out}=0.25~Z_{\odot}$, as estimated above. To correct for dust attenuation, we adopt the $A_V$ values derived from SED fitting, since the offset between nebular and stellar dust attenuation tends to decrease with increasing sSFR \citep[e.g.][]{Koyama2019}.  We find a median {outflowing mass} of log($M_{out}$/\Msun)=6.95, with values ranging from 5.9 to 8.1.

Based on these estimates, we calculate the mass outflow rate given by 
$\dot{M}_{out}=M_{out}\times \dfrac{v_{out}}{r_{out}}$,
where we assume $r_{out}$ is the rest-optical effective radius since measuring the true extent of the
outflows requires detailed analysis and modeling of the 2D
spectra. We find values ranging from log($\dot{M}_{out}$[\Msun~yr$^{-1}$])=-0.82 to 2.06, with a median value of 0.56 ($\sigma=0.59$). In Fig.~\ref{fig:massrate}, we compare the ionized mass outflow rates with the host-galaxy SFRs, stellar mass, and sSFR. Overall, galaxies with higher star formation rates and stellar mass tend to exhibit larger mass outflow rates. However, these trends should be interpreted with caution, as they may be affected by sensitivity limits. In particular, outflows with low mass outflow rates are more difficult to detect and are therefore underrepresented in our sample. Consequently, the observed correlations may be partly driven by this detection bias, rather than reflecting solely intrinsic physical scaling relations between outflow properties and host-galaxy parameters.

We compare our measurements with the scaling relation proposed by \citet{Hopkins2012} based on cosmological simulations, which predicts $\dot{M}_{\rm out} \propto {\rm SFR}^{\alpha_1}$, with $\alpha_1=0.7$. Assuming galaxies follow the MS ${\rm SFR} \propto {\rm M_{\star}}^{\alpha_{SFR-M_{\star}}}$, this implies $\dot{M}_{\rm out} \propto {\rm M_{\star}}^{\alpha_2}$, with $\alpha_{2}=
\alpha_{1}
\alpha_{\rm SFR-M_\star}$, and $\dot{M}_{\rm out} \propto {\rm sSFR}^{\alpha_3}$, where $\alpha_{3}=
\frac{
\alpha_{2}
}{
\alpha_{\rm SFR-M_\star}-1
}$. Assuming the MS from \citet[][]{Calabro2024sigmasfr}, this implies a predicted $\alpha_2=0.44$ and $\alpha_3=-1.19$. These predicted relations from \citet[][]{Hopkins2012}{, including their zeropoint,} are shown as black dashed lines in Fig. \ref{fig:massrate}. We notice that our sample {is offset from the  predicted values by the relations.} In order to quantify these differences, we performed a fit, fixing the slope of each relation (red dashed lines in Fig. \ref{fig:massrate}). The normalization is fitted to the combined sample of galaxies with outflow measurements from \halpha, \hbeta, and \oiii. The fit is performed in logarithmic space using \verb|curve_fit| from the \texttt{scipy} package. We compare the fitted normalization with the relation from \cite{Hopkins2012}, and quantify the difference as -0.79, -0.39, and 0.29 dex for a fixed SFR, stellar mass, and sSFR, respectively. This indicates that the observed outflows show ionized outflow rates that are factors of 0.16, 0.40, 1.9 at a fixed SFR, stellar mass, and sSFR, respectively, compared to the predictions from simulations. {In \citet{Hopkins2012}, the key physical processes implemented for stellar feedback include radiation pressure, supernovae (Type I and Type II), stellar
winds, and HII photoionization. These processes drive galactic winds with a complex multiphase
structure that depends on the interaction between multiple feedback mechanisms operating on different spatial and temporal scales. Any offsets in normalization may potentially be attributed to ionized gas only capturing a fraction of the total outflowing gas. Although direct comparisons of multiple outflow phases remain scarce at high-$z$, studies of nearby galaxies suggest that the ionized phase may represent only a minor contribution to the total outflowing mass, with neutral-phase mass outflow rates approximately 1.2-1.8 dex higher than those measured in the ionized phase \citep[e.g.][]{Avery2022}.}

{We also note that the assumed electron density represents an additional caveat in our outflow estimates. Recent rest-frame UV spectroscopic observations of a galaxy at $z\sim9$ have revealed a low electron density ($n_e\approx17\ {\rm cm}^{-3}$) in the cool outflowing gas \citep[e.g.][]{Wang2026}, more than an order of magnitude below the commonly adopted value of $380\ {\rm cm}^{-3}$. Since the inferred outflow mass scales inversely with the electron density, adopting higher values may underestimate the outflow mass. However, the cool phase traced by UV absorption and the hotter ionized phase traced by rest-optical emission lines do not necessarily share the same electron density. Therefore, although the low density measured by \citet{Wang2026} cannot be directly extrapolated to our emission-line estimates, it highlights the potential impact of electron density uncertainties and the need for better constraints on the physical conditions of the different outflow phases.}

\begin{figure*}[t!]
    \centering
\includegraphics[width=\linewidth]{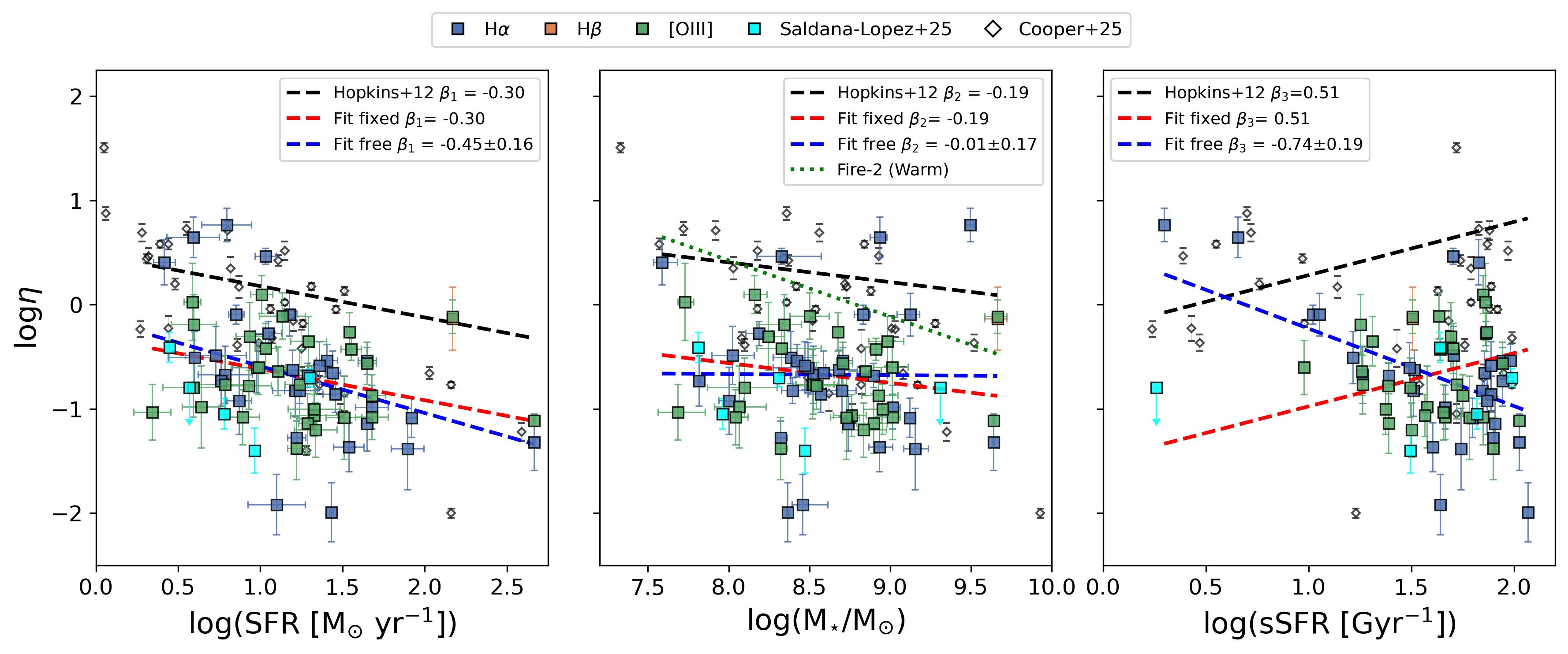}
    \caption{Mass loading factor as a function the SFR, stellar mass, and sSFR. Measurements derived from \halpha~(blue), \hbeta~ (orange), and \oiii~(green) are shown separately. Cyan symbols indicate the measurements from \citet{Saldana-Lopez2025} for comparison, while open diamonds are from \citet{Cooper2025}. The black dotted line shows the scaling relation predicted by \citet{Hopkins2012}, normalized to their fiducial model, while the red dashed line shows the same relation with the normalization fitted to our data. The blue dashed lines are the best-fit with a free slope. The green solid and dotted lines indicate the FIRE-2 predictions for warm outflow \citep[][]{Pandya2021}. }
    \label{fig:eta}
\end{figure*}

In order to probe whether the observed outflows follow the predicted relations with an offset, we performed a fit with the slopes as free parameters (blue dashed lines in Fig. \ref{fig:massrate}). We find values of $\alpha_1=0.55\pm 0.16$, $\alpha_2=0.69\pm0.14$, and $\alpha_3=-0.27\pm0.22$. Although the best-fitting slopes differ from the predicted values, the outflow rates exhibit increasing trends with both SFR and stellar mass. In the case of $\alpha_1$, the slope is shallower than predicted, but remains consistent within $1\sigma$. For $\alpha_2$, we find a steeper relation, which may be related to the fact that our galaxies do not necessarily follow the star-forming MS, as discussed in Section \ref{sec:sed}. Regarding sSFR, we find a decreasing trend, although shallower than predicted. We note that our sample predominantly probes the high-sSFR regime, with a median $\mathrm{sSFR}\sim31~\mathrm{Gyr}^{-1}$, while the observed incidence of outflows in galaxies with lower sSFR is low. 

Our measurements broadly overlap with those reported by \citet{Saldana-Lopez2025} and \citet{Cooper2025}, supporting a common scaling between ionized outflow rate and star formation activity over the redshift range explored.

\subsection{Mass-loading factor}\label{sec:mass_loading}

We estimate the mass-loading factor given by
$\eta=\dfrac{\dot{M}_{out}}{\rm SFR}$.
This quantity determines whether the amount of gas ejected from the host galaxy is greater or smaller than the amount of gas converted into stars through the star-formation process. A value of $\eta > 1$ indicates that the gas outflow rate exceeds the SFR, implying that the galaxy is losing gas faster than it is being converted into stars. Such an outflow can therefore contribute to, or potentially induce, a net quenching of star formation in the host galaxy. In our sample, we find values ranging from log$~\eta=-1.97$ to 0.76, with a median of $-0.67$ ($\sigma=0.54$). Similarly low values of $\eta$ have been reported in a large statistical sample of low-mass star-forming galaxies at $z<0.45$, with a median value of $\log\eta\sim-2$ \citep{Romano2026}. These results suggest that star formation-driven outflows primarily redistribute ionized gas into the CGM, rather than efficiently removing gas from the galaxies.

{We show our results in Fig. \ref{fig:eta} and similarly compare them with} the scaling relation proposed by \citet{Hopkins2012}. In this case, $\eta \propto {\rm SFR}^{\beta_1}$, with $\beta_1=\alpha_1-1=-0.3$. Assuming galaxies follow the MS, then  $\eta \propto {\rm M_{\star}}^{\beta_2}$, with $\beta_{2}=
\beta_{1}
\alpha_{\rm SFR-M_\star}$, and $\eta \propto {\rm sSFR}^{\beta_3}$, where $\beta_{3}=
\frac{
\beta_{2}
}{
\beta_{\rm SFR-M_\star}-1
}$. Assuming the MS from \citet[][]{Calabro2024sigmasfr}, this implies a predicted $\beta_2=-0.19$ and $\alpha_3=0.51$. These predicted relation from \citet[][]{Hopkins2012} are shown as black dashed lines in Fig. \ref{fig:massrate}. We notice that our sample 
{shows values offset from those predicted} by the relations. In order to quantify these differences, we performed a fit, fixing the slope of each relation (red dashed lines in Fig. \ref{fig:eta}). We quantify the difference as -0.79, -0.96, and -1.26 dex toward lower $\eta$ for a fixed SFR, stellar mass, and sSFR, respectively. The offsets for stellar mass and sSFR are larger in the $\eta$ relations compared to $\dot{M}_{out}$, which is consistent with the starburst nature of the galaxies. This indicates that the observed outflows show mass-loading factors that are $\lesssim16\%$ at a fixed SFR, stellar mass, and sSFR, compared to the predictions from simulations. A similar discrepancy is also found when comparing our results with simulations of the ionized warm phase, particularly for the $\eta$-\Mstar~relation \citep{Pandya2021}.

To investigate whether the observed outflows follow the predicted relations with an offset, we fit the slopes as free parameters (blue dashed lines in Fig. \ref{fig:eta}). We find values of $\beta_1=-0.45\pm0.16$, $\beta_2=-0.01 \pm 0.17$, and $\alpha_3=-0.74\pm0.19$. Compared with the predictions from \citet{Hopkins2012}, our free fit of the $\eta$–SFR relation yields a slightly steeper slope, although it remains consistent within $1\sigma$. The $\eta$–\Mstar~relation is nearly flat, in contrast to the mild negative slope predicted by the simulations. The largest discrepancy is found for the $\eta$–sSFR relation, for which we found a negative slope, opposite to the predicted positive trend. As we discussed in Sec. \ref{sec:out_prop}, our sample predominantly probes the high-sSFR regime. Therefore, this trend may be biased by the small number of outflows detected in host galaxies with sSFR$<$10~Gyr$^{-1}$, which limits our ability to constrain the relation at lower sSFR.

Our measurements also overlap with the ionized outflow samples of \citet{Saldana-Lopez2025,Cooper2025}, showing a broadly consistent distribution of mass-loading factors across the three parameter spaces. However, the large scatter in the observed relations highlights the diversity of outflow properties and contrasts with the predicted trends.

\section{Discussion}

\subsection{Dusty onset of outflows}\label{sec:dusty_onset}

In recent studies it has been shown that dust attenuation is generally higher in the outflowing gas. On average, the dust attenuation $A_V$ in the outflowing gas is $\sim$0.59 mag higher than in the host galaxy \citep[e.g.][]{Avery2021,Rodriguezpino2026, Crespo2025, Marques-Chaves2026}. Additionally, super-Eddington galaxies able to launch stellar outflows are predicted to accumulate dust before the onset of the outflow, followed by the dust and gas clearing \citep{Ferrara2026}.

{We estimate the critical sSFR, ${\rm sSFR}^{\star}~[{\rm Gyr}^{-1}]\simeq25\left(\dfrac{100}{A}\right)\left(\dfrac{2}{f_{bol}}\right)$, required to enter a Super-Eddington regime following \cite{Ferrara2024}, where $A$ is the boost factor and $f_{bol}$ is the bolometric correction. We follow \cite{Nakazato2025} to estimate the boost factors in our sample, which depend on metallicity, dust opacity, and gas column density. To estimate gas column densities $N_H\propto A_V Z^{-1}$, we considered the $A_V$ values from the SED fitting and the gas-phase metallicities obtained in Sec. \ref{sec:out_prop} from the strong line calibrations. To propagate the uncertainties, we performed 1000 Monte Carlo realizations with the uncertainties of the parameters and adopted the median value of $N_H$ for each galaxy. For galaxies without a gas-phase metallicity estimate, owing to the lack of the required emission lines, we adopt the median metallicity of the sample. In the sample, we obtained a median value of $N_H=9.1\times10^{21}$cm$^{-2}$. This approach yields a median $A=158$ ($\sigma=85$) for the sample. By assuming $f_{bol}=2$ \citep{Fiore2023}, we find a median sSFR$^{\star}=15.5$~Gyr$^{-1}$.}

In Fig.~\ref{fig:AFM_dust}, we compare the color excess, E(B-V), with the sSFR {normalized to the critical sSFR$^{\star}$ for each galaxy}, separating galaxies with and without detected ionized outflows. The vertical dashed line marks the {threshold for super-Eddington star formation activity} \citep{Ferrara2024}, while the horizontal dashed line indicates the characteristic reddening predicted by \citet{Ferrara2026} for the onset of efficient outflows.

Galaxies hosting ionized outflows exhibit systematically larger dust attenuation than galaxies without outflow detections. Additionally, the median color excess of the outflow population lies above the threshold proposed by \citet{Ferrara2026}, whereas the median of the non-outflow population remains below it. Furthermore, galaxies hosting outflows show a median sSFR above the super-Eddington star formation activity, while the median sSFR of non-outflow galaxies is consistent with this limit within $1\sigma$ uncertainties. This result is consistent with the scenario in which dust accumulates in the ISM prior to the onset of large-scale outflows, providing the opacity required for radiation pressure and stellar feedback to efficiently accelerate the gas. 

{An alternative, although not mutually exclusive, possibility is that the enhanced reddening is partly associated with the multiphase nature of the outflows themselves. Hydrodynamical simulations have shown that radiative cooling of gas mixed at the interface between cold clouds and the surrounding hot wind can promote the formation and growth of cold clouds within the outflow \citep{Gronke2018}. Furthermore, simulations of dusty galactic winds suggest that dust grains can survive entrainment within cold gas and may even grow through accretion under suitable conditions \citep{Chen2024}. The development of a cold, dusty phase within the outflow could therefore contribute to the enhanced attenuation observed in galaxies hosting ionized outflows. In this picture, the higher E(B-V) may reflect not only the initial accumulation of dust preceding the onset of the outflow, as predicted by the AFM, but also the subsequent redistribution and possible incorporation of dusty material into the multiphase wind.}

\begin{figure}
    \centering
\includegraphics[width=\linewidth]{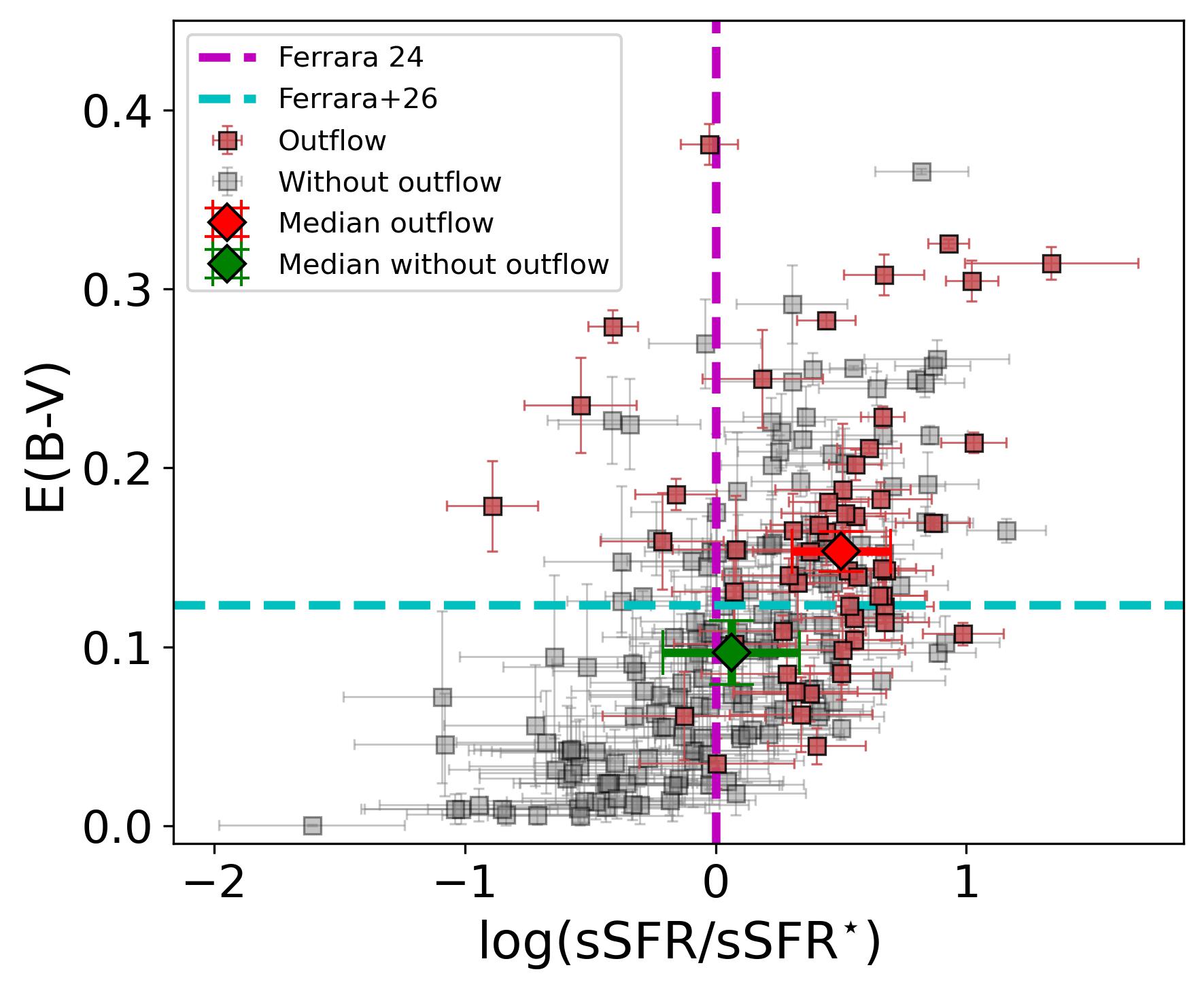}
    \caption{Color excess, E(B-V), as a function of the specific star formation rate {normalized by the critical sSFR$^{\star}$ for each galaxy}. Galaxies with detected ionized outflows are shown in red, while galaxies without outflow detections are shown in gray. The red and green diamonds are the median values of the galaxies with and without detected outflows, respectively. The vertical dashed line marks {the threshold for super-Eddington star formation activity} \citep[][]{Ferrara2024}. The horizontal dashed line indicates the characteristic value of E(B-V) predicted by \citet{Ferrara2026} for the onset of efficient dust-driven outflows.}
    \label{fig:AFM_dust}
\end{figure}

\subsection{Escape velocity}\label{sec:escape}

\begin{figure}[t!]
    \centering
\includegraphics[width=\linewidth]{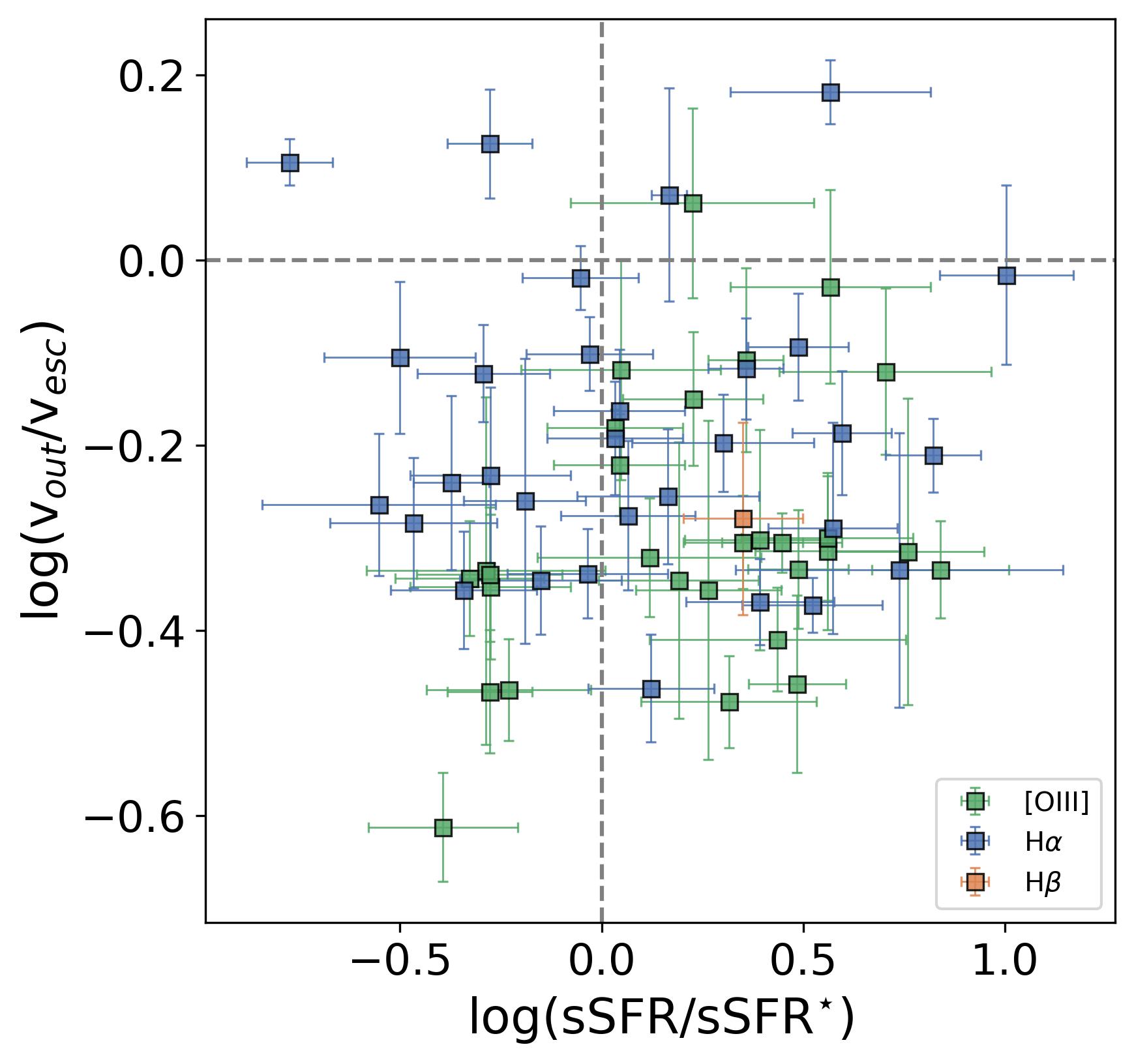}
    \caption{Ratio between the outflow velocity and the escape velocity, $v_{\rm out}/v_{\rm esc}$, as a function of the sSFR {normalized by the critical sSFR$^{\star}$ for each galaxy}. Measurements derived from \oiii~(green), \halpha~(blue), and \hbeta~(orange) are shown separately. The horizontal dashed line marks $v_{\rm out}/v_{\rm esc}=1$, while the vertical dashed line indicates {the threshold for super-Eddington star formation activity.} Values with $v_{\rm out}/v_{\rm esc}>1$ correspond to outflows with sufficient velocity to escape the host galaxy under the adopted assumptions.}
    \label{fig:escape_vel}
\end{figure}

To gain insight into the fate of the outflowing gas in our sample, we determine the ratio of the outflow velocity to
the escape velocity ($v_{\mathrm{esc}}$) of each galaxy. The quantity $v_{\rm out}/v_{\rm esc}$ provides a measure of whether the ionized gas has sufficient velocity to overcome the gravitational potential of its host galaxy. Values with $v_{\rm out}/v_{\rm esc}<1$ correspond to the gas that is likely to remain gravitationally bound. We adopt the method used in \cite{Cooper2025} and estimate the escape velocity of each galaxy using the prescription from \cite{Heckman2000} where
$v_{\mathrm{esc}} =
v_{200}
\sqrt{
2\left(1+\ln\left(\frac{r_{200}}{r_e}\right)\right)
}$,
where $r_{200}$ is the radius within which the mean density is 200
times that of the critical density of the Universe at the galaxy
redshift and $v_{200}$ is the circular velocity of the dark matter halo
at this point. To estimate $v_{esc}$, we retrieve the effective radius as described in Sec. \ref{sec:radius}. We calculate the circular velocity and halo radius following \cite{Williams2023} as
$r_{200} =
\frac{1}{1+z}
\left(
\frac{G M_h}{100\,\Omega_m H_0^2}
\right)^{1/3}$ and
$
v_{200} =
\sqrt{\frac{G M_h}{r_{200}}}$, where we determine $M_h$ by following the \Mstar-$M_h$ relation
detailed in \citet[][]{Girelli2020}, assuming minimal evolution in redshift, as 
$\left(\dfrac{M_{\star}}{M_{h}}\right)=2 A \left[\left(\frac{M_{h}}{10^{m_A}}\right)^{-\beta}
+
\left(\frac{M_{h}}{10^{m_A}}\right)^{\gamma}
\right]^{-1}$,
where
$A = 0.0335$, $m_A = 12.55$, $\beta = 1.05$, and $\gamma = 0.605$. In Fig.~\ref{fig:escape_vel}, we compare the ratio $v_{\rm out}/v_{\rm esc}$ as a function of the sSFR {normalized by the critical sSFR$^{\star}$ for each galaxy}. We find that most of the outflow remain gravitationally bound to the host galaxy, with only a few cases able to escape the host galaxy. This is consistent with the AFM scenario, as reducing attenuation requires displacing dust from the central stellar distribution, not necessarily ejecting it from the halo.

\subsection{LyC escape}\label{sec:lyc}

Outflows are a possible physical mechanism that may facilitate the escape of LyC radiation \citep[][]{Ferrara2025}. To investigate the potential connection between outflows and LyC escape in our sample, we analyze two indirect tracers commonly used to infer \flyc, namely \betauv~and O32 \citep[e.g.][]{Flury2022I,Flury2022,Chisholm2022}. These two diagnostics, however, probe different aspects of the LyC escape process. O32 traces the ionization conditions and the structure of the ionized nebular gas. High O32 values can indicate density-bounded HII regions or a highly ionized ISM with low-column-density channels that may facilitate LyC escape \citep[][]{Jaskot2013,Nakajima2014,Izotov2018}. However, because LyC escape can be highly anisotropic, O32 does not necessarily provide a direct measure of the escape fraction along our line of sight \citep[][]{Barrow2020,Nakajima2020}. In contrast, \betauv~is sensitive to the dust attenuation of the observed stellar continuum and therefore provides information about the attenuation along our line of sight, which is also the direction along which LyC escape would be observed \citep[][]{Chisholm2022}.

In Fig.~\ref{fig:lyc_escape}, we show the relation between \betauv~and O32 for our sample. In local LyC leakers, these parameters have been found to broadly correlate \citep[][]{Chisholm2022}, with high O32 values ($\gtrsim5$) and blue \betauv~being indicative of conditions favorable for LyC leakage \citep[][]{Flury2022I,Flury2022}. In our sample, galaxies hosting outflows tend to occupy the high-O32 regime but exhibit redder \betauv~values, whereas galaxies without detected outflows have lower O32 and bluer \betauv. This difference is reflected in the median values of the two populations. The comparison with the LzLCS sample further illustrates this trend. Although the distributions of LzLCS galaxies with high and low \flyc~partly overlap, their 50\% contours occupy different regions of the diagram, with the high-\flyc~population extending towards higher O32 values.

The LyC escape fractions inferred solely from \betauv~using the calibration of \citet{Chisholm2022} are relatively low for both populations, with median values of \flyc$=2.80\%$ for galaxies hosting outflows and $4.97\%$ for galaxies without detected outflows. Thus, despite their higher O32 values, galaxies hosting outflows have lower \betauv-inferred escape fractions than their counterparts without detected outflows. This apparent discrepancy can be understood, at least qualitatively, in terms of the different physical scales and viewing-angle dependencies probed by the two diagnostics. The higher O32 values may indicate enhanced ionization or the presence of low-column-density channels in the ISM, potentially associated with outflow activity. However, these channels need not be aligned with our line of sight. Consequently, a galaxy may exhibit high O32 while retaining substantial dust and neutral-gas attenuation along the direction from which its UV continuum is observed. In this scenario, the redder \betauv~values of galaxies hosting outflows would indicate that the conditions for LyC escape along our line of sight are less favorable, despite their highly ionized nebular conditions.

One possible explanation for the redder UV slopes is the higher dust content of these galaxies, as discussed in Section~\ref{sec:dusty_onset}. Although outflows can redistribute dust away from the central stellar regions and create low-column-density channels, dust entrained in the outflow may still attenuate LyC radiation along particular sightlines. Moreover, if our galaxies are observed during an early evolutionary phase, as suggested by the AFM framework, the redistribution of dust may not yet have produced sufficiently transparent channels for efficient LyC escape. Alternatively, the enhanced dust attenuation may partly arise from cold, dusty material embedded in the multiphase outflow, as discussed above.

More generally, this comparison highlights the limitations of using either O32 or \betauv~alone to infer LyC escape. Neither diagnostic alone fully constrains the distribution and covering fraction of neutral hydrogen and dust, which ultimately regulate the direction-dependent LyC escape. Furthermore, empirical calibrations between these observables and \flyc, derived primarily from low-redshift samples, may not be directly applicable to high-redshift galaxies. Therefore, the inferred escape fractions should be interpreted with caution, particularly when comparing populations with potentially different ISM geometries and evolutionary stages.

\begin{figure}
    \centering
    \includegraphics[width=\linewidth]{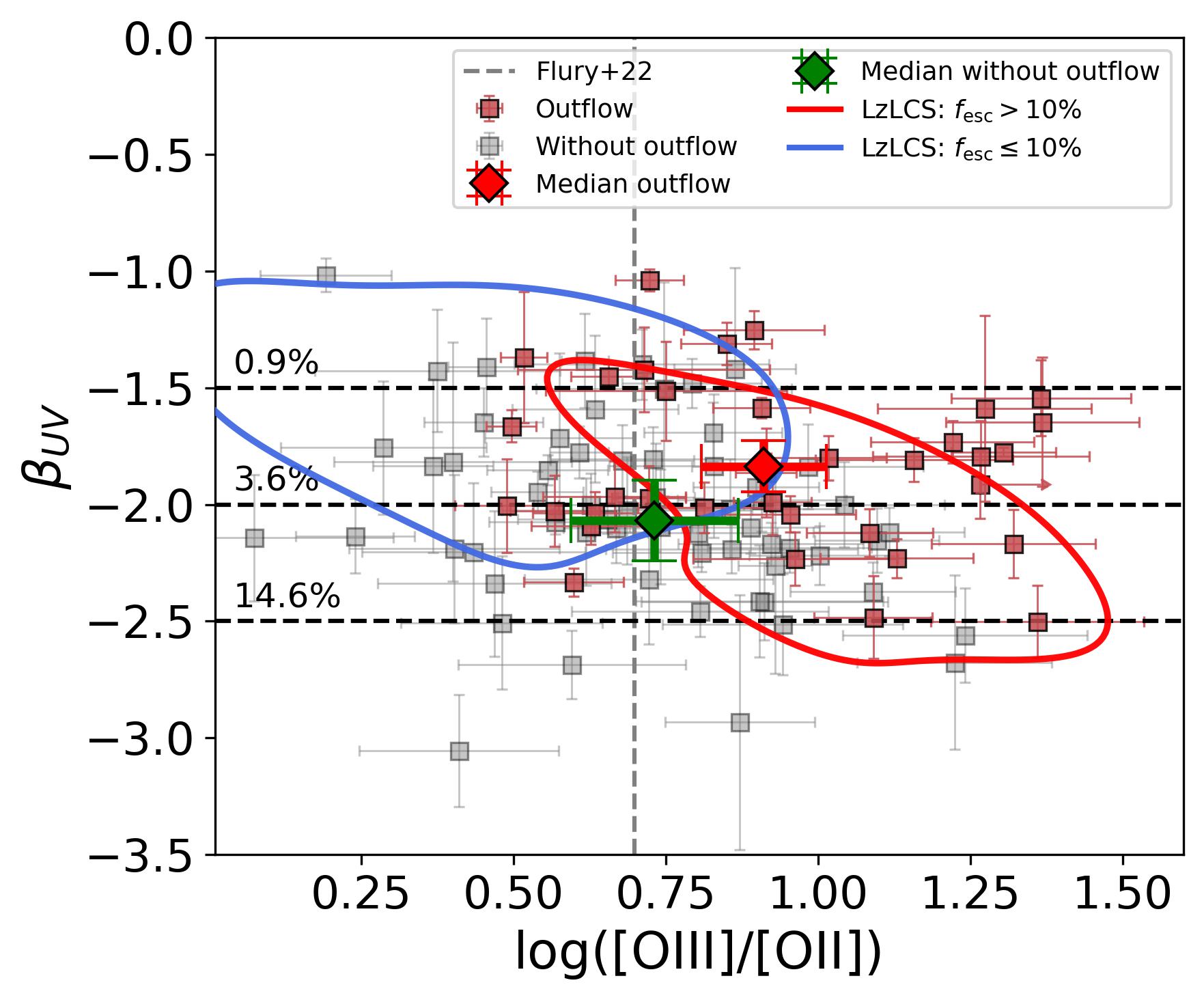}
    \caption{Relation between \betauv~and O32 in the sample, separated by galaxies {hosting or not hosting an outflow}. The red and blue contours enclose 50\% of the estimated density distribution of LzLCS galaxies with \flyc$>10\%$ and \flyc$\leq10\%$, respectively \citep{Jaskot2024a,Jaskot2024b}. The vertical line is the threshold O32=5 to find higher fractions of strong LyC leakers \citep[][]{Flury2022}. The cyan line is the best fit from \citet{Chisholm2022}. The horizontal lines represent different inferred LyC escape fractions based on \betauv~\citep[][]{Chisholm2022}.}
    \label{fig:lyc_escape}
\end{figure}

\section{Summary and conclusions}\label{sec:conclusions}

We investigated the incidence and physical properties of ionized-gas outflows in a sample of 228 EELGs at $z\sim4-9$, using high-resolution (R$\sim2700$) JWST/NIRSpec spectroscopy in the EGS, \gn, and \gs~fields. By resolving narrow and broad emission-line components, we characterized outflows traced by \oiii, \halpha, and \hbeta. A summary of the properties of galaxies hosting outflows is provided in Appendix \ref{ap:tables}. Our main results are:

\begin{enumerate}
  \renewcommand{\labelenumi}{\roman{enumi})}
\item We identify broad components in 29 \oiii~and 31 \halpha~emission-line profiles, corresponding to observed incidences of 18.5\% and 19.2\%, respectively. Broad \hbeta~is detected in only one galaxy. The incidence increases with spectral S/N, reaching values above 20\% for sufficiently high-quality spectra (S/N$\gtrsim20-40$). Our simulations show that the detectability of broad components depends strongly on their relative amplitude, velocity dispersion, and spectral S/N. In particular, low-amplitude components remain difficult to recover even at relatively high S/N. The observed incidences should therefore be regarded as lower limits to the intrinsic fraction of galaxies hosting outflows.

\item The BPT diagram and the kinematic properties of the broad components favor a stellar-feedback origin for the ionized outflows. All galaxies hosting broad components in the analyzed BPT sample lie within the SF region, and their median position is consistent with that of galaxies without detected outflows. The broad components have a median velocity offset of 32 km s$^{-1}$ and a median FWHM=257 km s$^{-1}$, well below the typical widths associated with classical BLAGNs. Nevertheless, a contribution from faint AGNs cannot be completely excluded, particularly in galaxies showing broad Balmer emission. Stacking analyses reveal broad \oiii~emission even in galaxies where this component is not individually detected, indicating that sensitivity limitations and incomplete spectral coverage may partly explain the different combinations of broad-line detections.

\item Outflow incidence increases with stellar mass and SFR, while higher incidences are also found in galaxies with brighter UV magnitudes, higher dust reddening, and redder UV slopes. The strength and statistical significance of these trends vary between \halpha~and \oiii. The high-S/N analysis shows that spectral sensitivity contributes to the observed relations, as the incidence generally increases when restricting the sample to higher-S/N spectra. However, the anticorrelation between \oiii~outflow incidence and \muv~persists in the S/N $>40$ subsample, while the correlations with SFR and \betauv~remain suggestive. These results indicate that both detection sensitivity and the physical properties of the host galaxies contribute to the observed incidence trends.

\item The detected outflows have moderate velocities, with median values of 279 km s$^{-1}$ for \halpha~and 229 km s$^{-1}$ for \oiii, consistent with predictions for stellar-feedback-driven outflows in high-redshift galaxies. Assuming an outflow metallicity of $Z_{\rm out}=0.25\,Z_\odot$, an electron density of $n_e=380$ cm$^{-3}$, and adopting the rest-frame optical effective radius as the characteristic outflow radius, we estimate a median ionized outflow mass of $\log(M_{\rm out}$/\Msun)$=6.95$ and a median mass outflow rate of $\log(\dot{M}_{\rm out}$[\Msun\,${\rm yr}^{-1}])=0.56$. The inferred mass outflow rates increase with SFR and stellar mass, although these relations may be affected by sensitivity limits. The median mass-loading factor is $\log\eta=-0.67$, and the observed mass-loading relations lie below the normalizations predicted by cosmological simulations. This suggests that the ionized phase alone accounts for a relatively modest fraction of the gas expelled by stellar feedback. 

\item Galaxies hosting ionized outflows exhibit systematically higher dust attenuation and elevated sSFRs compared with galaxies without detected outflows. Their median values lie above the characteristic thresholds associated with the onset of super-Eddington star formation and efficient dust-driven outflows. These results are consistent with a scenario in which dust accumulates in the ISM before the onset of large-scale outflows, providing the opacity required for radiation pressure to accelerate the gas. Most of the measured outflows have velocities below the estimated escape velocities of their host galaxies, suggesting that the ionized gas generally remains gravitationally bound and may redistribute material into the CGM rather than escape the halo.

\item Galaxies hosting outflows tend to exhibit higher O32 ratios, potentially indicating highly ionized gas or low-column-density channels in the ISM. However, they also show redder UV slopes and lower median LyC escape fractions inferred from the $\beta_{\rm UV}$ calibration (2.80\%, compared with 4.97\% for galaxies without detected outflows). This apparent discrepancy may reflect the anisotropic nature of LyC escape, whereby outflows create channels that facilitate photon escape along certain directions, while dust attenuation persists along our line of sight. These results highlight the complementary nature of O32 and $\beta_{\rm UV}$ and the importance of ISM geometry and viewing angle when interpreting LyC escape in high-redshift galaxies.
\end{enumerate}

Overall, our results provide evidence that ionized outflows are present in a significant fraction of EELGs at $z\gtrsim4$, and that stellar feedback likely plays a major role in driving them. Their incidence and inferred properties are shaped by both the physical conditions of their host galaxies and the limitations of detecting faint broad components. The higher dust attenuation and elevated sSFRs of galaxies hosting outflows are consistent with an early, dust-rich phase of feedback, in which gas and dust are redistributed within the host galaxy without necessarily escaping its gravitational potential. Although the enhanced ionization conditions may favor the formation of channels through which LyC photons can escape, the UV attenuation indicates that efficient escape along the observed line of sight is not guaranteed. Deeper spectroscopy with more uniform sensitivity, broader wavelength coverage, and spatially resolved observations will be essential to establish the incidence and multiphase nature of outflows in EELGs and to determine their role in galaxy evolution and cosmic reionization.

\begin{acknowledgements}   
     MLl acknowledges support from the Large Grant RF 2023 F.O. 1.05.23.01.11 "The MOONS Extragalactic Survey", the INAF Mini-grant 2024 "Galaxies in the epoch of Reionization and their analogs at lower redshift" (PI M. Llerena) and the INAF Curiosity Science Grant AF 2025 "Faint but fierce: stellar outflows driving ionizing photon escape in the early Universe" (PI M. Llerena). AA acknowledges support from the INAF Large Grant 2022 “Extragalactic Surveys with JWST” (PI L. Pentericci) and from the European Union – NextGenerationEU RFF M4C2 1.1 PRIN 2022 project 2022ZSL4BL INSIGHT. RA acknowledges support of grant PID2023-147386NB-I00 funded by MICIU/AEI/10.13039/501100011033 and by ERDF/EU, and the Severo Ochoa grant CEX2021-001131-S. LP, AA-P, and LN acknowledge support from the ERC synergy grant 101166930 - RECAP. This work has made extensive use of Python packages astropy \citep{astropy:2018}, numpy \citep{harris2020}, Matplotlib \citep{Hunter:2007}, scipy \citep{SciPy2020SciPy-NMeth} and \lime~\citep{Fernandez2024Lime}.
\end{acknowledgements}

% WARNING
%-------------------------------------------------------------------
% Please note that we have included the references to the file aa. dem in
% order to compile it, but we ask you to:
%
% - use BibTeX with the regular commands:
%   \bibliographystyle{aa} % style aa.bst
%   \bibliography{Yourfile} % your references Yourfile.bib
%
% - join the .bib files when you upload your source files
%-------------------------------------------------------------------
\bibliographystyle{aa}
\bibliography{main}

\begin{appendix}
\onecolumn
\section{Fitting of emission line profiles}\label{app:fits}
Figures~\ref{fig:o3_outflows} and~\ref{fig:ha_outflows} show the best-fitting emission-line profiles of \oiii~and \halpha, respectively, for the galaxies in which a broad component was identified. Each panel shows the corresponding RGB NIRCam image (F444W--F356W--F277W), with the NIRSpec MSA slits indicated by white rectangles, alongside the observed spectrum and the best-fitting model, including the narrow and broad components. The lower panels show the corresponding residuals, allowing the quality of the fits to be assessed. 
\begin{figure*}[h!]
    \centering
    \includegraphics[width=\linewidth]{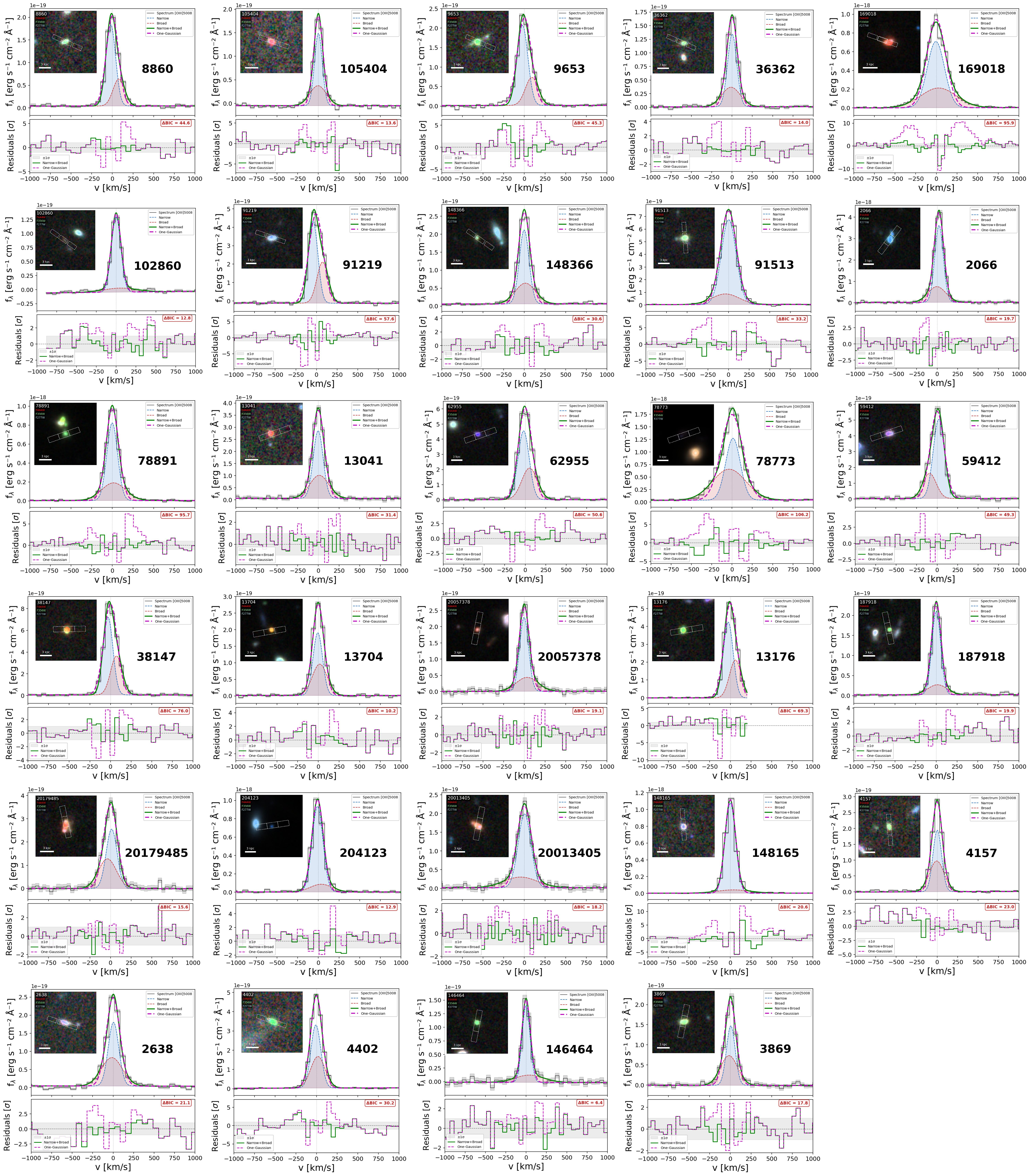}
    \caption{Sample of galaxies with broad \oiii~components. Each panel shows the corresponding RGB NIRCam image (F444W–F356W–F277W) and the best-fitting spectral model. The spectral fit is presented in the same format as in Fig. \ref{fig:example_fit}.}
    \label{fig:o3_outflows}
\end{figure*}

\begin{figure*}
    \centering
    \includegraphics[width=0.95\linewidth]{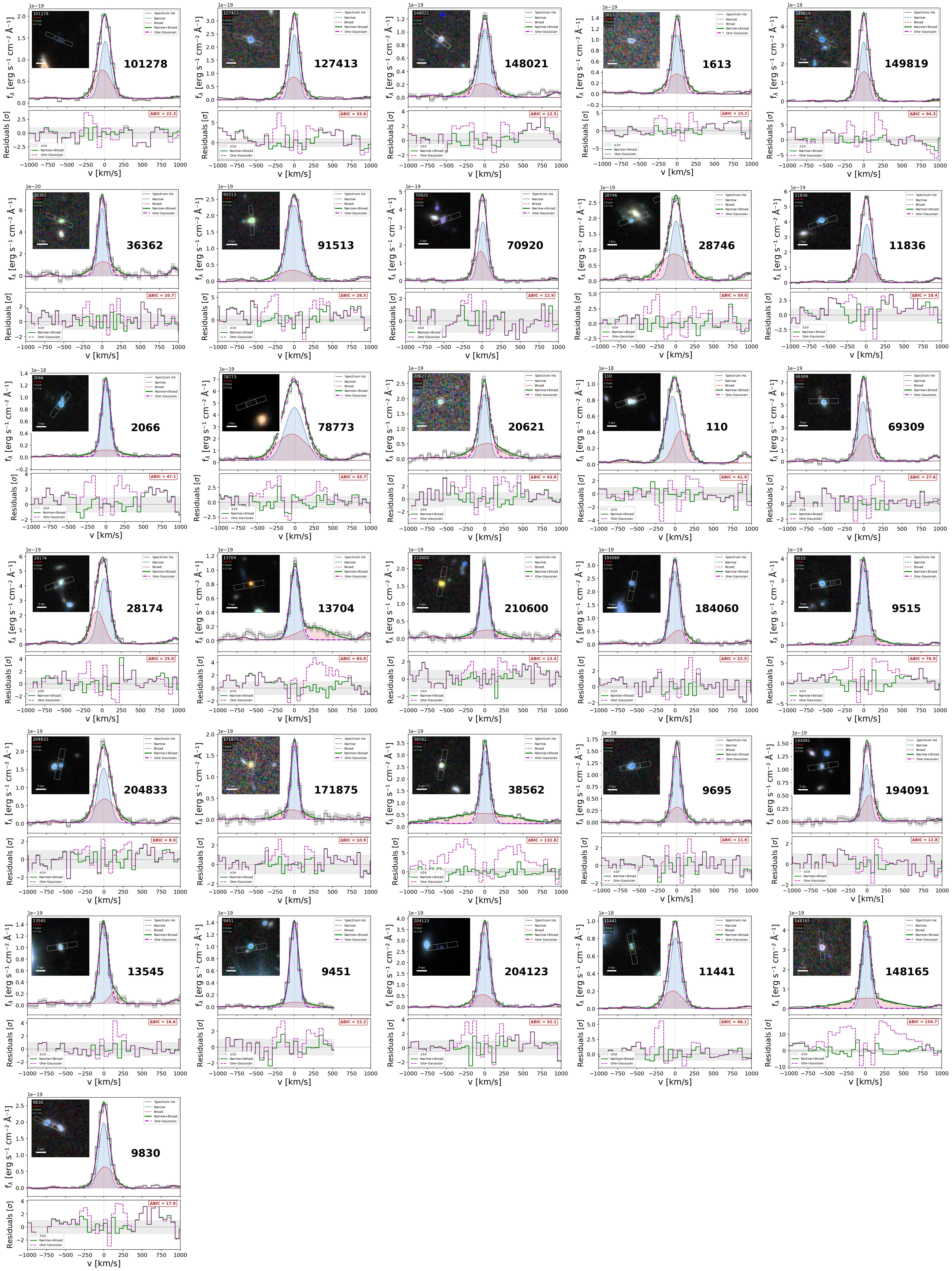}
    \caption{Sample of galaxies with broad \halpha~components. Each panel shows the corresponding RGB NIRCam image (F444W–F356W–F277W) and the best-fitting spectral model. The spectral fit is presented in the same format as in Fig. \ref{fig:example_fit}.}
    \label{fig:ha_outflows}
\end{figure*}
\twocolumn
\section{Potential merger-related broad emission}

Figure~\ref{fig:o3_merger} shows the \oiii~emission-line fits for sources excluded from the sample of galaxies with detected broad components, as the broad emission may be associated with galaxy mergers rather than outflowing gas. In these systems, the spatial morphology and the presence of nearby components suggest that the broad emission may arise from complex kinematics associated with merging activity. Therefore, although a broad component is detected, these sources are excluded from the final sample of broad-component hosts.

\begin{figure}
    \centering
    \includegraphics[width=\linewidth]{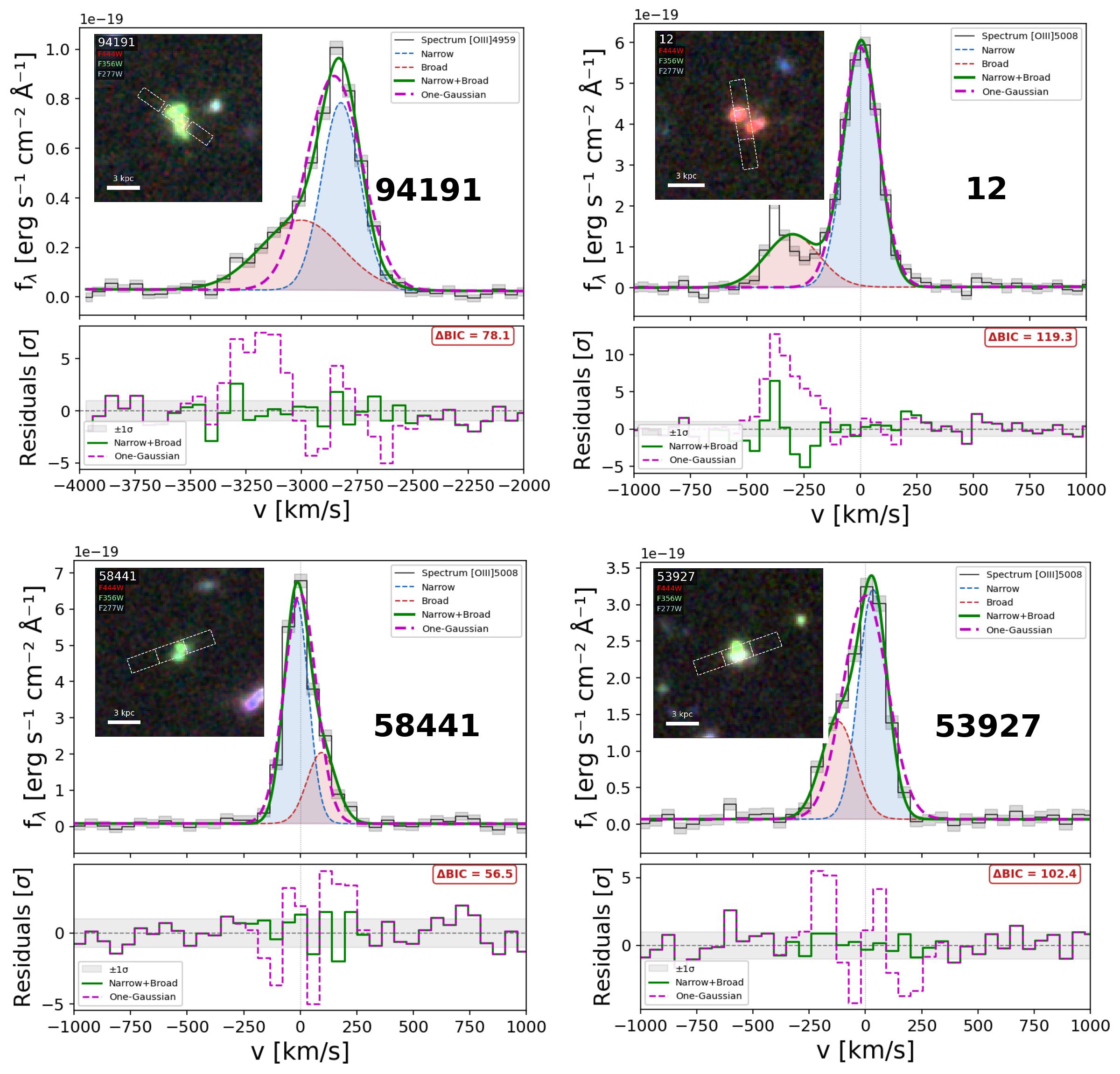}
    \caption{Galaxies in which the detected broad \oiii~component may be associated with a merger rather than an outflow. These galaxies were excluded from the broad component samples. Each panel is presented in the same format as in Fig. \ref{fig:o3_outflows}.}
    \label{fig:o3_merger}
\end{figure}

\section{FWHM of broad components}
In Fig. \ref{fig:fwhm} we show the FWHM of the broad emission-line components ($\mathrm{FWHM}_{\rm B}$) versus their velocity offset ($|\Delta v|$) for the galaxies in our sample. Blue, green, and orange squares represent broad components detected in \halpha, \oiii, and \hbeta, respectively. Magenta diamonds highlight galaxies with broad \halpha~and narrow \oiii~emission, while cyan diamonds indicate galaxies with broad components detected in both \halpha~and \oiii. 
\begin{figure}
    \centering
    \includegraphics[width=\linewidth]{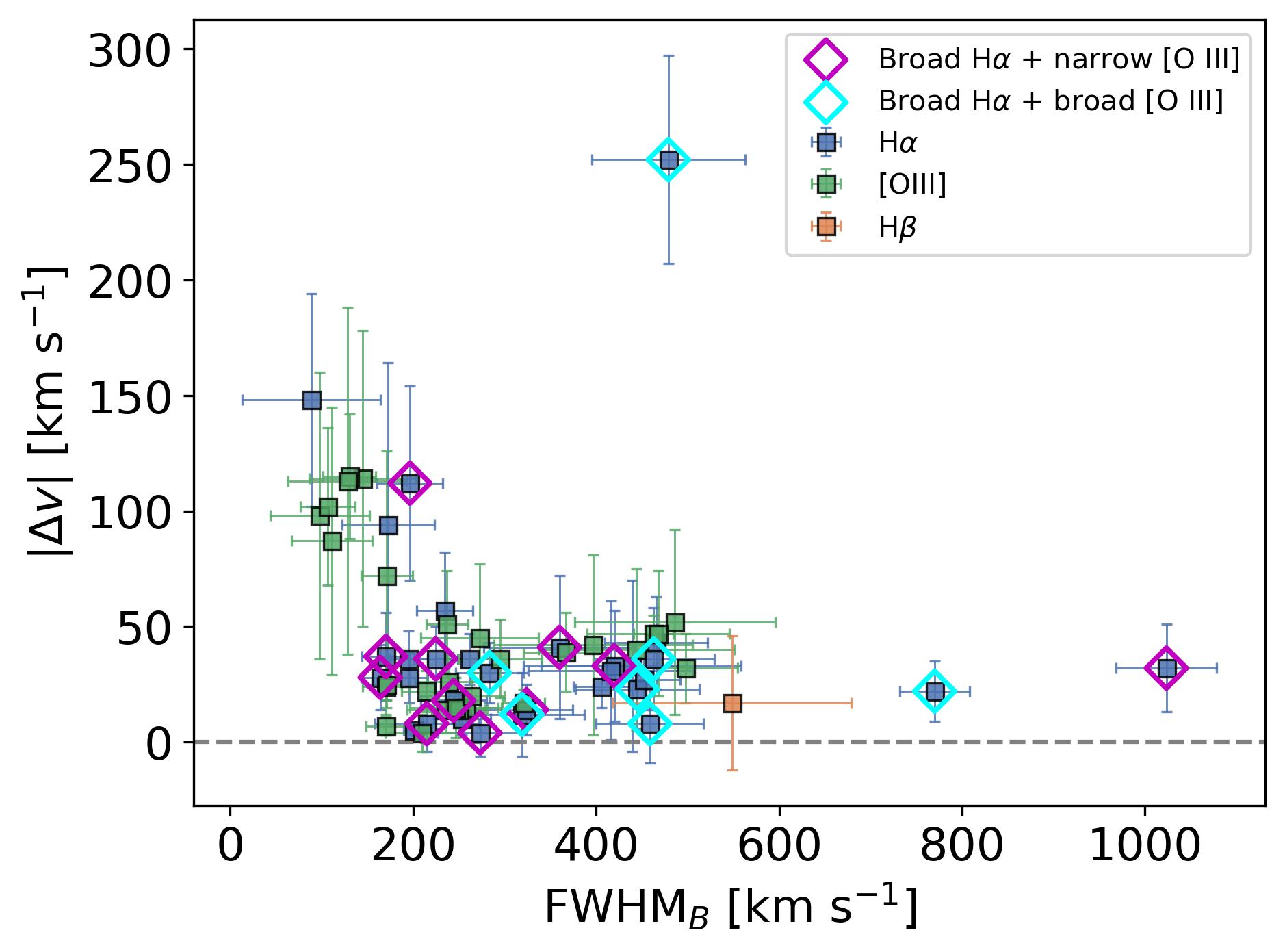}
    \caption{FWHM of the broad emission-line components ($\mathrm{FWHM}_{\rm B}$) versus their velocity offset ($|\Delta v|$) for the galaxies in our sample. Blue, green, and orange squares represent broad components detected in \halpha, \oiii, and \hbeta, respectively. Magenta and cyan diamonds highlight galaxies as described in Fig. \ref{fig:bpt}. The dashed horizontal line marks zero velocity offset. Error bars indicate the corresponding uncertainties.
}
    \label{fig:fwhm}
\end{figure}

\section{Stacks of galaxies with broad \halpha}

To investigate the presence of broad \oiii~emission in galaxies with broad Balmer components, we constructed two median-stacked spectra: one for galaxies showing broad components in both \halpha~and \oiii, and another for galaxies showing broad \halpha~but narrow \oiii. For each galaxy, the \gb~and \gr~spectra were shifted to the rest frame using the adopted systemic redshift and interpolated onto a common wavelength grid, whose sampling was determined by the median spectral pixel size of the individual spectra. Each spectrum was normalized by the peak flux of the \oiii~emission line, measured within a 30\r{A}-wide window around the line. The normalized spectra were then combined using the median flux at each wavelength to obtain the stacked spectra. We also computed the 16th and 84th percentiles of the flux distribution to characterize the spread among individual spectra. The stack of the seven galaxies with broad components in both \halpha~and \oiii is shown in the top panels of Fig. \ref{fig:stacks}, while the stack of the 11 galaxies with broad \halpha~but narrow \oiii~is shown in the bottom panels. We subsequently fitted the stacked spectra using the narrow+broad component model described in Sec. \ref{sec:doublegau}. Broad components are detected in both \halpha~and \oiii~in both stacks, with $\Delta$BIC values supporting the inclusion of the broad components.

\begin{figure}
    \centering
    \includegraphics[width=\linewidth]{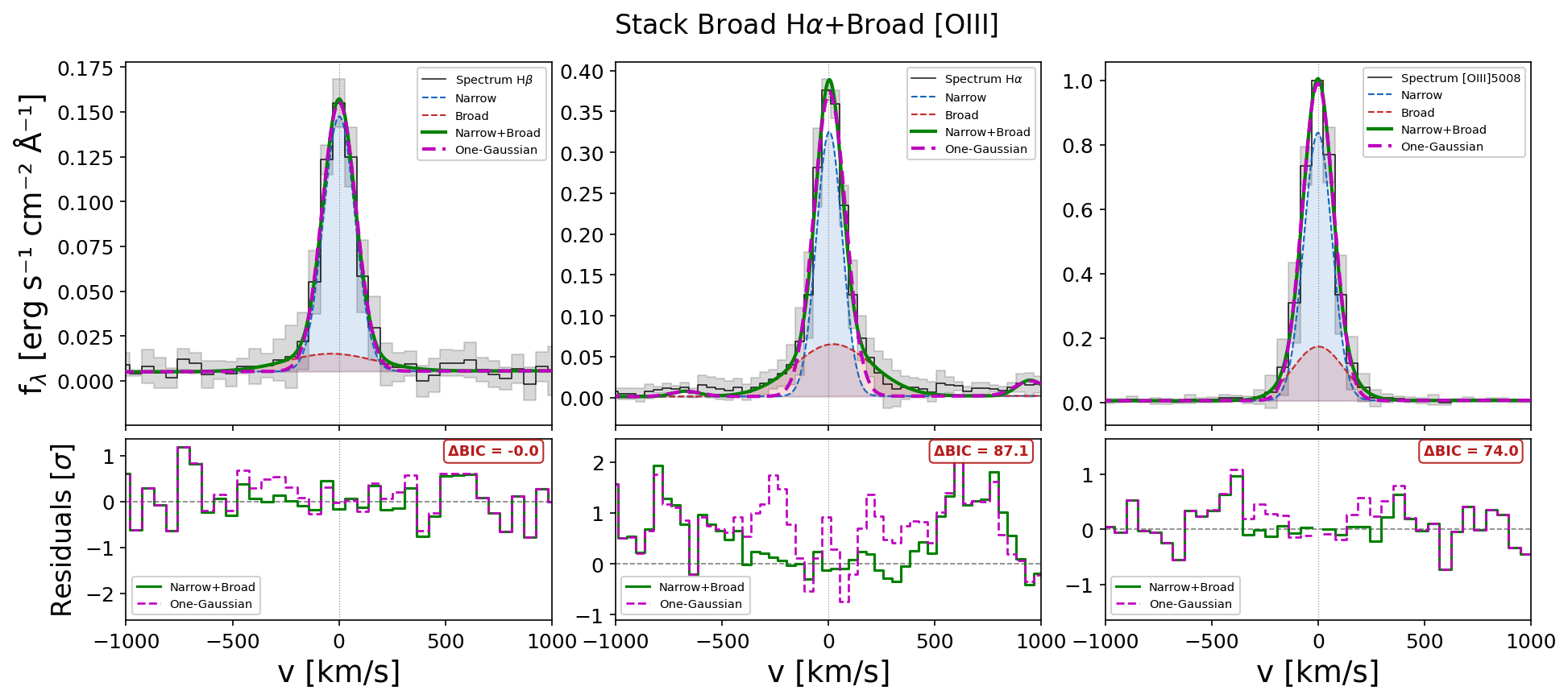}\\
    \includegraphics[width=\linewidth]{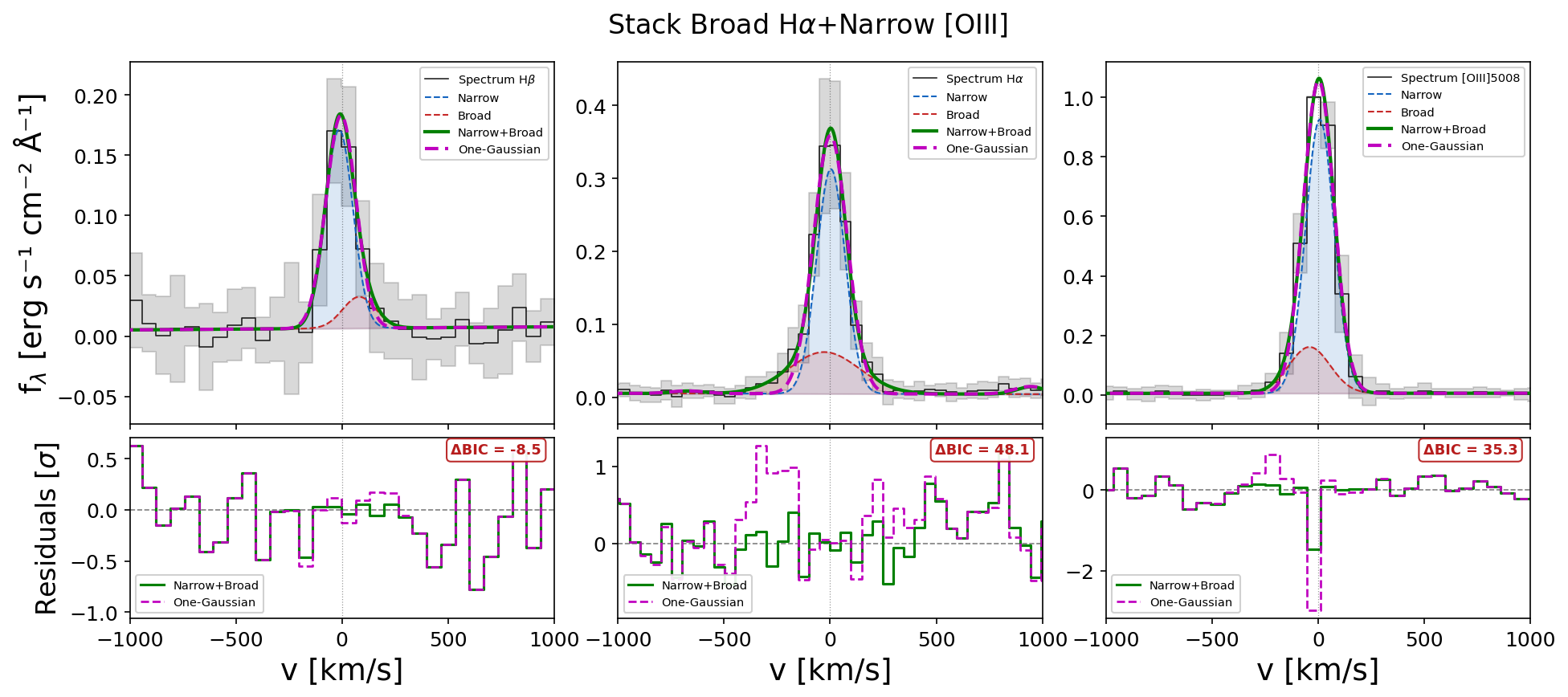}
    \caption{Stack of galaxies with broad \halpha~and: broad \oiii~(top panel) and narrow \oiii~(bottom panel). From left to right, the lines correspond to \hbeta, \halpha, and \oiii. Each panel is presented in the same format as in Fig. \ref{fig:o3_outflows}.}
    \label{fig:stacks}
\end{figure}

\section{Outflowing gas mass from different lines}

The inferred mass of the ionized outflowing gas from \oiii~emission depends explicitly on the assumed gas-phase metallicity. We use the relation from \citet[][]{Carniani2015,Zamora2025} to estimate $Z_{\rm out}$ for the galaxies in our sample with broad components detected in both \oiii~and \halpha~or \hbeta. Figure~\ref{fig:zmet} compares the broad \oiii~fluxes with the corresponding Balmer fluxes. For the latter, we consider both the measured broad \hbeta~fluxes and the broad \halpha~fluxes divided by 2.79, assuming an intrinsic \halpha/\hbeta~ratio of 2.79. The diagonal lines indicate the expected flux ratios for outflow metallicities of 0.1, 0.2, and 0.3~$Z_\odot$. Under the assumption that both emission lines trace the same outflowing gas, we obtain a median metallicity of $Z_{\rm out}=0.25\,Z_\odot$. Our estimate provides a constraint on the metallicity of the outflowing material.

\begin{figure}
    \centering
    \includegraphics[width=\linewidth]{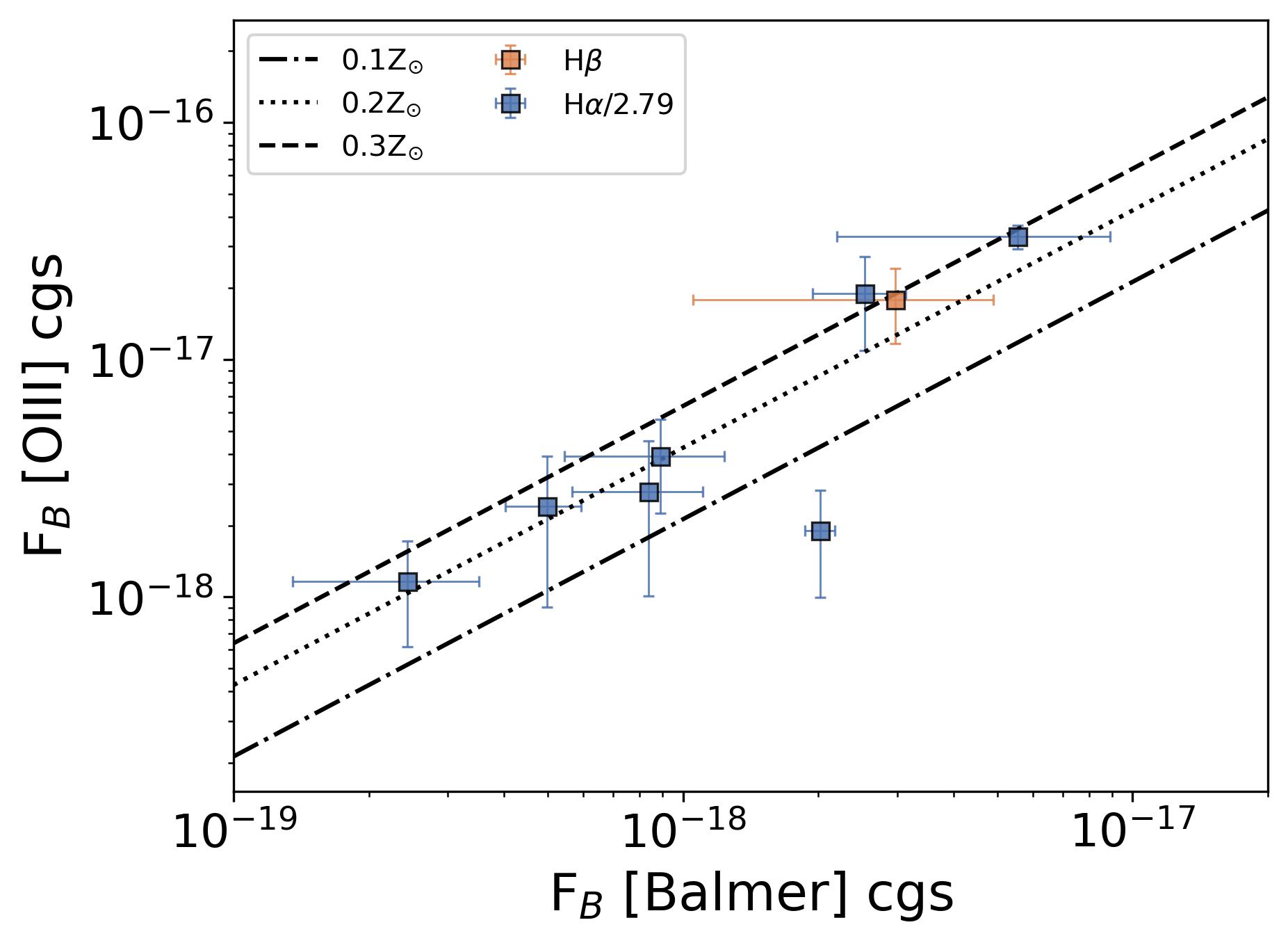}
    \caption{Fluxes of the outflowing components for galaxies with {both \oiii~and Balmer line outflows.} The black lines are their relations at a fixed outflow metallicity \citep[][]{Carniani2015,Zamora2025}.}
    \label{fig:zmet}
\end{figure}

\section{Summary of properties in the sample}\label{ap:tables}
In Tables \ref{lt_ewo3_err} and \ref{lt_ewha_err}, we provide information about the galaxies in the sample hosting an \oiii~and \halpha~outflow, respectively. We report their identification spec ID in each survey. We report their coordinates, the corresponding spectroscopic survey, spectroscopic redshifts, stellar masses, sSFRs ({from SED fitting}), E(B–V), \betauv, \muv, rest-frame optical effective radius, outflow velocities, outflow masses, and mass-loading factors. The galaxies marked with a ($^{a}$) in Table \ref{lt_ewo3_err}, show a broad component also in \halpha~or \hbeta, while those marked with a ($^{a}$) in Table \ref{lt_ewha_err} show also a broad component in \oiii.
\onecolumn
{\tiny
\renewcommand{\arraystretch}{0.97}
\setlength{\tabcolsep}{2pt}
\begin{longtable}{cccccccccccccc}
\caption{Properties of the sample with [OIII] outflow}\\[-2em]
\label{lt_ewo3_err}\\
\hline
ID &RA&DEC&Sample&$z_{spec}$&log(M$_{\star}$/M$_{\odot}$)&log(sSFR/Gyr$^{-1}$)&E(B-V)&$\beta_{UV}$&M$_{UV}$&r$_{\rm{opt}}$&$v_{out}$&log(M$_{out}$/M$_{\odot}$)&$\log\eta$ \\

&deg&deg&  &&& &&&&kpc&km s$^{-1}$&&\\
\hline
\endfirsthead
\caption{continued.}\\
\hline
ID &RA&DEC&Sample&$z_{spec}$&log(M$_{\star}$/M$_{\odot}$)&log(sSFR/Gyr$^{-1}$)&E(B-V)&$\beta_{UV}$&M$_{UV}$&r$_{\rm{opt}}$&$v_{out}$&log(M$_{out}$/M$_{\odot}$)&$\log\eta$ \\

&deg&deg&  &&& &&&&kpc&km s$^{-1}$&&\\
\hline
\endhead
\hline
\endfoot
169018$^{a}$  & 215.03539 & 52.89067 & OCEANS & 8.677 & 9.66 $\pm$ 0.07 &1.50 $\pm$ 0.08 &0.17&-1.78$\pm$ 0.02&-22.23&0.59 $\pm$ 0.00&456 $\pm$ 50&8.16 $\pm$ 0.15&-0.11 $\pm$ 0.16\\
20013405  & 53.10394 & -27.89059 & GOODS-S & 7.956 & 8.93 $\pm$ 0.11 &1.75 $\pm$ 0.14 &0.13&-1.31$\pm$ 0.09&-21.11&0.84 $\pm$ 0.01&445 $\pm$ 71&7.07 $\pm$ 0.17&-0.87 $\pm$ 0.20\\
20179485  & 53.08738 & -27.86034 & GOODS-S & 7.952 & 8.98 $\pm$ 0.11 &1.31 $\pm$ 0.15 &0.11&-1.45$\pm$ 0.05&-20.63&0.78 $\pm$ 0.04&253 $\pm$ 30&7.42 $\pm$ 0.20&-0.35 $\pm$ 0.24\\
20057378  & 53.08650 & -27.85920 & GOODS-S & 7.949 & 8.50 $\pm$ 0.12 &1.63 $\pm$ 0.18 &0.16&-1.25$\pm$ 0.08&-19.69&0.38 $\pm$ 0.02&287 $\pm$ 42&7.13 $\pm$ 0.16&-0.11 $\pm$ 0.22\\
105404  & 215.03971 & 52.90159 & OCEANS & 7.192 & 8.04 $\pm$ 0.07 &1.85 $\pm$ 0.12 &0.12&-1.88$\pm$ 0.12&-19.55&1.80 $\pm$ 0.08&182 $\pm$ 35&6.80 $\pm$ 0.23&-1.08 $\pm$ 0.26\\
102860  & 214.98850 & 52.89180 & OCEANS & 7.091 & 8.10 $\pm$ 0.22 &1.50 $\pm$ 0.28 &0.08&-1.99$\pm$ 0.38&-19.11&1.36 $\pm$ 0.03&466 $\pm$ 101&6.25 $\pm$ 0.19&-0.79 $\pm$ 0.28\\
13041  & 189.20376 & 62.26842 & GOODS-N & 7.090 & 8.16 $\pm$ 0.07 &1.85 $\pm$ 0.10 &0.13&-2.02$\pm$ 0.24&-19.77&0.28 $\pm$ 0.00&227 $\pm$ 27&7.19 $\pm$ 0.16&0.10 $\pm$ 0.18\\
4402  & 214.98903 & 52.91965 & OCEANS & 6.677 & 8.83 $\pm$ 0.14 &1.50 $\pm$ 0.19 &0.10&-2.12$\pm$ 0.10&-20.86&1.89 $\pm$ 0.17&171 $\pm$ 17&7.17 $\pm$ 0.22&-1.20 $\pm$ 0.26\\
146464  & 53.17142 & -27.75516 & GOODS-S & 6.627 & 8.34 $\pm$ 0.14 &1.25 $\pm$ 0.19 &0.13&-1.97$\pm$ 0.15&-18.75&0.41 $\pm$ 0.00&380 $\pm$ 100&6.43 $\pm$ 0.22&-0.19 $\pm$ 0.29\\
9653  & 214.86302 & 52.88943 & OCEANS & 6.572 & 8.52 $\pm$ 0.13 &1.72 $\pm$ 0.16 &0.12&-1.85$\pm$ 0.10&-20.54&0.48 $\pm$ 0.01&237 $\pm$ 81&6.77 $\pm$ 0.28&-0.76 $\pm$ 0.33\\
3869  & 53.10331 & -27.90577 & GOODS-S & 6.568 & 8.85 $\pm$ 0.10 &1.26 $\pm$ 0.18 &0.10&-2.04$\pm$ 0.09&-20.20&0.55 $\pm$ 0.04&205 $\pm$ 25&6.88 $\pm$ 0.17&-0.64 $\pm$ 0.23\\
78891  & 189.22583 & 62.20421 & GOODS-N & 6.548 & 8.91 $\pm$ 0.04 &1.64 $\pm$ 0.07 &0.18&-1.59$\pm$ 0.04&-20.68&0.82 $\pm$ 0.02&290 $\pm$ 21&7.57 $\pm$ 0.08&-0.43 $\pm$ 0.11\\
4157  & 214.80494 & 52.78494 & OCEANS & 6.106 & 9.01 $\pm$ 0.11 &0.98 $\pm$ 0.20 &0.16&-1.66$\pm$ 0.19&-19.40&0.54 $\pm$ 0.05&152 $\pm$ 19&6.93 $\pm$ 0.19&-0.60 $\pm$ 0.26\\
187918  & 53.07281 & -27.84584 & GOODS-S & 5.990 & 7.69 $\pm$ 0.15 &1.66 $\pm$ 0.19 &0.06&-2.26$\pm$ 0.22&-18.82&2.14 $\pm$ 0.07&225 $\pm$ 45&6.28 $\pm$ 0.23&-1.03 $\pm$ 0.27\\
13176  & 53.12176 & -27.79764 & GOODS-S & 5.935 & 7.73 $\pm$ 0.05 &1.86 $\pm$ 0.07 &0.04&-2.43$\pm$ 0.05&-19.64&0.39 $\pm$ 0.00&181 $\pm$ 69&6.94 $\pm$ 0.33&0.03 $\pm$ 0.37\\
13704$^{a}$  & 53.12654 & -27.81809 & GOODS-S & 5.919 & 8.90 $\pm$ 0.10 &1.39 $\pm$ 0.11 &0.38&-2.17$\pm$ 0.15&-17.97&2.30 $\pm$ 0.03&169 $\pm$ 25&7.27 $\pm$ 0.27&-1.14 $\pm$ 0.28\\
38147  & 189.27070 & 62.14842 & GOODS-N & 5.869 & 8.67 $\pm$ 0.01 &1.87 $\pm$ 0.02 &0.28&-1.73$\pm$ 0.09&-19.70&0.38 $\pm$ 0.00&193 $\pm$ 42&7.57 $\pm$ 0.16&-0.26 $\pm$ 0.19\\
148366  & 214.91916 & 52.89350 & OCEANS & 5.763 & 8.54 $\pm$ 0.14 &1.39 $\pm$ 0.19 &0.07&-2.23$\pm$ 0.11&-20.11&0.70 $\pm$ 0.08&234 $\pm$ 31&6.62 $\pm$ 0.16&-0.78 $\pm$ 0.23\\
36362$^{a}$  & 214.90427 & 52.87898 & OCEANS & 5.763 & 8.52 $\pm$ 0.12 &1.26 $\pm$ 0.20 &0.15&-1.51$\pm$ 0.21&-18.85&0.71 $\pm$ 0.05&215 $\pm$ 37&6.53 $\pm$ 0.21&-0.77 $\pm$ 0.28\\
91513$^{a}$  & 214.84574 & 52.78033 & OCEANS & 5.745 & 9.01 $\pm$ 0.06 &1.66 $\pm$ 0.11 &0.10&-1.74$\pm$ 0.04&-21.55&0.82 $\pm$ 0.07&351 $\pm$ 43&6.96 $\pm$ 0.18&-1.08 $\pm$ 0.22\\
8860  & 214.82100 & 52.85540 & OCEANS & 5.615 & 8.07 $\pm$ 0.16 &1.58 $\pm$ 0.20 &0.03&-2.23$\pm$ 0.12&-19.67&0.76 $\pm$ 0.11&181 $\pm$ 77&6.27 $\pm$ 0.32&-0.98 $\pm$ 0.39\\
78773$^{a}$  & 189.20295 & 62.20466 & GOODS-N & 5.188 & 9.64 $\pm$ 0.01 &2.02 $\pm$ 0.01 &0.33&-1.04$\pm$ 0.05&-21.37&1.90 $\pm$ 0.05&441 $\pm$ 20&8.18 $\pm$ 0.05&-1.11 $\pm$ 0.06\\
62955  & 189.23546 & 62.22043 & GOODS-N & 5.185 & 8.24 $\pm$ 0.10 &1.69 $\pm$ 0.13 &0.09&-2.50$\pm$ 0.15&-20.04&0.45 $\pm$ 0.01&218 $\pm$ 59&6.94 $\pm$ 0.29&-0.30 $\pm$ 0.33\\
59412  & 189.15633 & 62.21000 & GOODS-N & 5.182 & 8.73 $\pm$ 0.09 &1.78 $\pm$ 0.14 &0.18&-1.97$\pm$ 0.14&-20.12&0.76 $\pm$ 0.01&222 $\pm$ 93&6.95 $\pm$ 0.34&-1.08 $\pm$ 0.40\\
2638  & 215.02313 & 52.91268 & OCEANS & 5.019 & 8.95 $\pm$ 0.11 &1.37 $\pm$ 0.19 &0.25&-1.59$\pm$ 0.29&-19.24&0.93 $\pm$ 0.03&244 $\pm$ 32&6.90 $\pm$ 0.18&-1.00 $\pm$ 0.24\\
148165$^{a}$  & 214.80564 & 52.80951 & OCEANS & 4.964 & 8.33 $\pm$ 0.20 &1.70 $\pm$ 0.21 &0.17&-1.91$\pm$ 0.24&-19.48&0.44 $\pm$ 0.00&418 $\pm$ 97&6.62 $\pm$ 0.21&-0.42 $\pm$ 0.24\\
204123$^{a}$  & 53.16104 & -27.79298 & GOODS-S & 4.747 & 8.32 $\pm$ 0.03 &1.90 $\pm$ 0.06 &0.20&-1.81$\pm$ 0.09&-19.51&2.53 $\pm$ 0.00&277 $\pm$ 63&6.79 $\pm$ 0.28&-1.38 $\pm$ 0.30\\
2066$^{a}$  & 189.23817 & 62.13697 & GOODS-N & 4.702 & 8.71 $\pm$ 0.05 &1.94 $\pm$ 0.07 &0.14&-2.23$\pm$ 0.08&-20.89&0.63 $\pm$ 0.00&229 $\pm$ 34&7.51 $\pm$ 0.19&-0.56 $\pm$ 0.20\\
91219  & 215.02691 & 52.90720 & OCEANS & 4.306 & 8.76 $\pm$ 0.10 &1.56 $\pm$ 0.18 &0.15&-2.05$\pm$ 0.13&-20.03&0.63 $\pm$ 0.01&226 $\pm$ 36&6.70 $\pm$ 0.12&-1.06 $\pm$ 0.20\\
\end{longtable}
\begin{flushleft}
{\footnotesize
\textbf{Notes:}~$^{a}$ Outflow in Balmer line 
}
\end{flushleft}}
\FloatBarrier %\usepackage{placeins}

{\tiny
\renewcommand{\arraystretch}{0.97}
\setlength{\tabcolsep}{2pt}
\begin{longtable}{cccccccccccccc}
\caption{Properties of the sample with H$\alpha$ outflow}\\[-2em]
\label{lt_ewha_err}\\
\hline
ID &RA&DEC&Sample&$z_{spec}$&log(M$_{\star}$/M$_{\odot}$)&log(sSFR/Gyr$^{-1}$)&E(B-V)&$\beta_{UV}$&M$_{UV}$&r$_{\rm{opt}}$&$v_{out}$&log(M$_{out}$/M$_{\odot}$)&$\log\eta$ \\

&deg&deg&  &&& &&&&kpc&km s$^{-1}$&&\\
\hline
\endfirsthead
\caption{continued.}\\
\hline
ID &RA&DEC&Sample&$z_{spec}$&log(M$_{\star}$/M$_{\odot}$)&log(sSFR/Gyr$^{-1}$)&E(B-V)&$\beta_{UV}$&M$_{UV}$&r$_{\rm{opt}}$&$v_{out}$&log(M$_{out}$/M$_{\odot}$)&$\log\eta$ \\

&deg&deg&  &&& &&&&kpc&km s$^{-1}$&&\\
\hline
\endhead
\hline
\endfoot
210600  & 53.16611 & -27.77204 & GOODS-S & 6.306 & 9.12 $\pm$ 0.07 &1.05 $\pm$ 0.08 &0.28&-1.79$\pm$ 0.15&-18.74&0.48 $\pm$ 0.00&385 $\pm$ 82&7.17 $\pm$ 0.18&-0.09 $\pm$ 0.20\\
13704$^{a}$  & 53.12654 & -27.81809 & GOODS-S & 5.919 & 8.90 $\pm$ 0.10 &1.39 $\pm$ 0.11 &0.38&-2.17$\pm$ 0.15&-17.97&2.30 $\pm$ 0.03&660 $\pm$ 84&7.14 $\pm$ 0.09&-0.68 $\pm$ 0.12\\
36362$^{a}$  & 214.90427 & 52.87898 & OCEANS & 5.763 & 8.52 $\pm$ 0.12 &1.26 $\pm$ 0.20 &0.15&-1.51$\pm$ 0.21&-18.85&0.71 $\pm$ 0.05&283 $\pm$ 61&6.50 $\pm$ 0.20&-0.67 $\pm$ 0.28\\
91513$^{a}$  & 214.84574 & 52.78033 & OCEANS & 5.745 & 9.01 $\pm$ 0.06 &1.66 $\pm$ 0.11 &0.10&-1.74$\pm$ 0.04&-21.55&0.82 $\pm$ 0.07&402 $\pm$ 60&6.99 $\pm$ 0.17&-0.98 $\pm$ 0.21\\
171875  & 53.06316 & -27.87341 & GOODS-S & 5.739 & 7.59 $\pm$ 0.07 &1.83 $\pm$ 0.10 &0.11&-2.21$\pm$ 0.19&-18.63&0.29 $\pm$ 0.03&347 $\pm$ 77&6.73 $\pm$ 0.18&0.41 $\pm$ 0.22\\
78773$^{a}$  & 189.20295 & 62.20466 & GOODS-N & 5.188 & 9.64 $\pm$ 0.01 &2.02 $\pm$ 0.01 &0.33&-1.04$\pm$ 0.05&-21.37&1.90 $\pm$ 0.05&430 $\pm$ 60&7.98 $\pm$ 0.26&-1.32 $\pm$ 0.27\\
70920  & 189.25099 & 62.16038 & GOODS-N & 5.035 & 8.74 $\pm$ 0.03 &1.91 $\pm$ 0.05 &0.23&-1.80$\pm$ 0.10&-20.21&1.04 $\pm$ 0.03&168 $\pm$ 22&7.29 $\pm$ 0.25&-1.14 $\pm$ 0.26\\
148165$^{a}$  & 214.80564 & 52.80951 & OCEANS & 4.964 & 8.33 $\pm$ 0.20 &1.70 $\pm$ 0.21 &0.17&-1.91$\pm$ 0.24&-19.48&0.44 $\pm$ 0.00&677 $\pm$ 35&7.30 $\pm$ 0.04&0.47 $\pm$ 0.08\\
194091  & 53.17784 & -27.82775 & GOODS-S & 4.836 & 8.46 $\pm$ 0.11 &1.64 $\pm$ 0.21 &0.08&-2.33$\pm$ 0.06&-20.21&4.14 $\pm$ 0.03&182 $\pm$ 29&6.53 $\pm$ 0.22&-1.92 $\pm$ 0.29\\
38562  & 53.13586 & -27.87164 & GOODS-S & 4.821 & 9.50 $\pm$ 0.03 &0.30 $\pm$ 0.15 &0.18&-1.59$\pm$ 0.40&-18.98&0.50 $\pm$ 0.00&903 $\pm$ 50&7.30 $\pm$ 0.05&0.77 $\pm$ 0.16\\
149819  & 214.83062 & 52.85577 & OCEANS & 4.814 & 8.19 $\pm$ 0.08 &1.86 $\pm$ 0.12 &0.14&-2.03$\pm$ 0.28&-19.74&0.45 $\pm$ 0.01&176 $\pm$ 10&7.17 $\pm$ 0.08&-0.27 $\pm$ 0.12\\
9695  & 53.16269 & -27.80237 & GOODS-S & 4.805 & 8.00 $\pm$ 0.08 &1.87 $\pm$ 0.11 &0.11&-2.48$\pm$ 0.18&-19.43&0.63 $\pm$ 0.00&191 $\pm$ 50&6.46 $\pm$ 0.29&-0.92 $\pm$ 0.32\\
9830  & 214.85954 & 52.88795 & OCEANS & 4.798 & 8.93 $\pm$ 0.07 &1.60 $\pm$ 0.12 &0.17&-1.96$\pm$ 0.19&-20.44&1.17 $\pm$ 0.04&226 $\pm$ 32&6.87 $\pm$ 0.20&-1.37 $\pm$ 0.23\\
204833  & 53.19077 & -27.79042 & GOODS-S & 4.788 & 8.47 $\pm$ 0.05 &1.89 $\pm$ 0.08 &0.30&-1.42$\pm$ 0.18&-18.72&0.73 $\pm$ 0.06&290 $\pm$ 44&7.16 $\pm$ 0.21&-0.58 $\pm$ 0.23\\
204123$^{a}$  & 53.16104 & -27.79298 & GOODS-S & 4.747 & 8.32 $\pm$ 0.03 &1.90 $\pm$ 0.06 &0.20&-1.81$\pm$ 0.09&-19.51&2.53 $\pm$ 0.00&271 $\pm$ 34&6.90 $\pm$ 0.14&-1.28 $\pm$ 0.16\\
184060  & 53.08575 & -27.85356 & GOODS-S & 4.736 & 8.49 $\pm$ 0.16 &1.49 $\pm$ 0.22 &0.14&-2.04$\pm$ 0.08&-19.52&0.55 $\pm$ 0.00&257 $\pm$ 36&6.70 $\pm$ 0.18&-0.60 $\pm$ 0.24\\
2066$^{a}$  & 189.23817 & 62.13697 & GOODS-N & 4.702 & 8.71 $\pm$ 0.05 &1.94 $\pm$ 0.07 &0.14&-2.23$\pm$ 0.08&-20.89&0.63 $\pm$ 0.00&398 $\pm$ 53&7.30 $\pm$ 0.10&-0.54 $\pm$ 0.13\\
20621  & 189.12250 & 62.29284 & GOODS-N & 4.680 & 8.94 $\pm$ 0.05 &0.65 $\pm$ 0.17 &0.24&-1.40$\pm$ 0.50&-17.77&0.30 $\pm$ 0.00&439 $\pm$ 52&7.06 $\pm$ 0.10&0.65 $\pm$ 0.19\\
9515  & 53.13285 & -27.80186 & GOODS-S & 4.648 & 8.83 $\pm$ 0.05 &1.02 $\pm$ 0.07 &0.19&-1.54$\pm$ 0.16&-18.86&0.61 $\pm$ 0.00&412 $\pm$ 36&6.92 $\pm$ 0.07&-0.09 $\pm$ 0.09\\
127413  & 214.95402 & 52.90786 & OCEANS & 4.556 & 8.68 $\pm$ 0.13 &1.51 $\pm$ 0.18 &0.14&-2.56$\pm$ 0.20&-20.12&0.49 $\pm$ 0.01&226 $\pm$ 27&6.89 $\pm$ 0.14&-0.62 $\pm$ 0.19\\
28746  & 189.17606 & 62.25632 & GOODS-N & 4.413 & 8.39 $\pm$ 0.07 &1.84 $\pm$ 0.12 &0.12&-2.03$\pm$ 0.15&-20.04&1.48 $\pm$ 0.03&369 $\pm$ 27&7.01 $\pm$ 0.07&-0.82 $\pm$ 0.12\\
11836  & 189.22059 & 62.26367 & GOODS-N & 4.409 & 8.59 $\pm$ 0.04 &1.85 $\pm$ 0.06 &0.31&-1.65$\pm$ 0.28&-19.05&0.71 $\pm$ 0.00&195 $\pm$ 21&7.34 $\pm$ 0.20&-0.65 $\pm$ 0.21\\
28174  & 189.22770 & 62.25176 & GOODS-N & 4.401 & 9.15 $\pm$ 0.08 &1.74 $\pm$ 0.13 &0.31&-1.37$\pm$ 0.28&-19.75&1.78 $\pm$ 0.05&241 $\pm$ 82&7.37 $\pm$ 0.35&-1.38 $\pm$ 0.39\\
148021  & 214.97600 & 52.92787 & OCEANS & 4.288 & 8.70 $\pm$ 0.09 &1.51 $\pm$ 0.16 &0.17&-2.00$\pm$ 0.20&-19.65&0.44 $\pm$ 0.01&390 $\pm$ 72&6.43 $\pm$ 0.18&-0.83 $\pm$ 0.24\\
1613  & 215.04086 & 52.90623 & OCEANS & 4.279 & 8.38 $\pm$ 0.12 &1.21 $\pm$ 0.20 &0.06&-1.84$\pm$ 0.42&-19.38&0.45 $\pm$ 0.03&236 $\pm$ 40&6.36 $\pm$ 0.17&-0.51 $\pm$ 0.25\\
101278  & 214.89741 & 52.84918 & OCEANS & 4.279 & 8.02 $\pm$ 0.13 &1.71 $\pm$ 0.23 &0.19&-1.47$\pm$ 0.44&-18.41&0.72 $\pm$ 0.06&227 $\pm$ 25&6.73 $\pm$ 0.20&-0.48 $\pm$ 0.28\\
9451  & 53.15002 & -27.80250 & GOODS-S & 4.228 & 7.82 $\pm$ 0.01 &1.94 $\pm$ 0.03 &0.14&-1.99$\pm$ 0.14&-18.78&0.40 $\pm$ 0.00&407 $\pm$ 108&6.02 $\pm$ 0.21&-0.73 $\pm$ 0.24\\
110  & 189.14638 & 62.21551 & GOODS-N & 4.063 & 9.12 $\pm$ 0.02 &1.80 $\pm$ 0.04 &0.21&-1.66$\pm$ 0.07&-20.72&1.15 $\pm$ 0.01&279 $\pm$ 52&7.44 $\pm$ 0.17&-1.08 $\pm$ 0.19\\
13545  & 53.12413 & -27.79913 & GOODS-S & 4.035 & 8.36 $\pm$ 0.01 &2.07 $\pm$ 0.01 &0.17&-2.09$\pm$ 0.08&-19.72&0.66 $\pm$ 0.01&223 $\pm$ 79&5.90 $\pm$ 0.24&-1.99 $\pm$ 0.28\\
69309  & 189.31033 & 62.15022 & GOODS-N & 3.980 & 8.57 $\pm$ 0.09 &1.89 $\pm$ 0.12 &0.14&-2.01$\pm$ 0.11&-20.28&0.65 $\pm$ 0.00&202 $\pm$ 21&7.10 $\pm$ 0.15&-0.86 $\pm$ 0.17\\
11441  & 53.12061 & -27.89298 & GOODS-S & 3.799 & 8.42 $\pm$ 0.02 &1.98 $\pm$ 0.07 &0.21&-1.86$\pm$ 0.19&-19.46&0.50 $\pm$ 0.00&258 $\pm$ 24&7.14 $\pm$ 0.14&-0.54 $\pm$ 0.16\\
\end{longtable}
\begin{flushleft}
{\footnotesize
\textbf{Notes:}~$^{a}$ Outflow in [OIII] line 
}
\end{flushleft}}
\FloatBarrier %\usepackage{placeins}
\twocolumn

%\section{MR}
%\begin{figure}
%    \centering
%    \includegraphics[width=\linewidth]{plots_paper/MR_narrow.jpg}
    %\includegraphics[width=\linewidth]{plots_paper/MR_broad.jpg}
    %\caption{Caption}
    %\label{fig:placeholder}
%\end{figure}

\end{appendix}
\end{document}